%% file: main.tex
\documentclass[showkeys,floatfix,noshowpacs, preprintnumbers, aps,superscriptaddress,pra,10pt,twocolumn,longbibliography,nofootinbib]{revtex4-2}

\input{preamble}

\makeatletter
\renewcommand{\p@paragraph}{%
    \thesection\,\thesubsection\,%
}
\makeatother

\usepackage{xcolor}
 \usepackage{todonotes}
 \usepackage{todonotes}

\usepackage{xcolor}

\begin{document}

\title{Towards a definition of an observer in quantum physics
}
\author{Laurens Walleghem}\thanks{\newline Email: \href{mailto:walleghem@thphys.uni-heidelberg.de}{walleghem@thphys.uni-heidelberg.de}}
\affiliation{Institute for Theoretical Physics, Heidelberg University, Philosophenweg 16, 69120 Heidelberg, Germany}

\begin{abstract} 
We investigate how to define an observer from a dynamical point of view, starting from algebras assigned to finite-dimensional systems. 
We propose that an ideal observer holding facts must be able to (i) read those facts from their memory for communication, processing or subsequent actions, while (ii) retaining them in their memory for subsequent use. 
These requirements give rise to a commutative knowledge algebra and a preferred decomposition of the observer's memory. 
Writing information into an observer's memory induces POVMs on the systems being probed. 
Under suitable operational equivalence and consistency requirements on the observer's empirical probabilities, we recover the density-operator representation of states, the Born-rule form of probabilities and the instrument-based state-update rule as an observer updating their knowledge.
Additionally, we consider intersubjective agreement between different observers, including when they read out an apparatus displaying an outcome.
Upon using our results to reconsider Wigner's friend and the measurement problem, we show how facts can be relative to the observer and how wavefunction collapse can be understood as knowledge updating.
We do not, however, solve the problem of why a particular outcome is instantiated in a measurement.
Furthermore, we also identify a potential regress in the certification of whether preparations succeed. 
Finally, we question the necessity of requirement (ii), providing potential arguments concerning facts, logic and consciousness in favor of (ii) while acknowledging their limitations. We do not rule out observers without requirement (ii), but it remains unclear if, and how, such observers would observe the world.

\end{abstract}

\date{\today}

\maketitle

\tableofcontents

\section{Introduction}

What constitutes or defines an observer? Which physical systems would qualify as an observer? Is a simple qubit an observer?
A stone, for the water level? An atom, for electromagnetic waves? 
Although such systems can carry information about their environment, as evidenced by our ability to extract information from them, this alone does not establish that they themselves can use that information. 
We propose that suitable dynamics is a crucial additional ingredient in defining an observer, and we formulate necessary conditions on such dynamics for an (ideal) observer; we do not claim that they are sufficient.
In particular, we propose that an observer holding `facts' should be able to read those facts from their memory for information processing or communication, while retaining their facts for subsequent use. 
Our aim is to identify physical structures and motivation underlying such capabilities within quantum theory, our most fundamental established theory of nature thus far, and from this investigate how such observers perceive the world.

\vspace{0.5cm}

In this work, we propose necessary requirements that an (ideal) observer should satisfy, as a step towards a definition of an observer. Our main proposal makes precise the idea that an observer should have a memory, and be able to (i) read information from their memory, while (ii) not losing that information in their memory, until a potential reset. These simple requirements already lead to a decomposition of the observer's memory Hilbert space. Given this `knowledge decomposition', we further analyze an observer's writing operations including measurements, giving the structure of a POVM on the system from which the observer writes into their memory.
Requiring, as part of what makes a writing interaction a good measurement, that the observer's statistics depend only on the induced POVM, we then recover the density-operator representation of states from operational equivalence classes of preparations and consistency requirements; the state-update rule then arises from knowledge updating by the observer. 

We also provide a more careful discussion of the requirement (ii) that an ideal observer cannot lose their facts. In particular, we provide motivation for this from distinguishing facts from information as a pure resource from a logical point of view, and from consciousness or awareness. We also discuss the possibility of observers failing requirement (ii); whether such candidate-observers should be viewed as genuine observers remains unclear.

Our aim is not to provide complete sufficient conditions for a physical system to qualify as an observer. Rather, we investigate the physical structure that an observer's memory must possess if the observer can acquire and repeatedly use facts, and how this structure allows the observer to process information and construct descriptions of other systems available to the observer.

\vspace{0.5cm}

We further analyze measurements by the observer, and consider the measurement problem. 
We show that the state update upon measurement (`wavefunction collapse') can be understood as an observer updating their knowledge, given that the observer's facts are determined by the knowledge decomposition of their memory. (This does not explain \emph{why} a particular, single outcome occurs.)
Within this same setup, we consider different observers communicating and reading out outcomes from measurement apparatuses, and we study the requirement of intersubjective agreement, which imposes nontrivial requirements on an apparatus. 
Our work towards defining an observer in quantum theory suggests that Wigner's thought experiment involving a friend and their superobserver Wigner could be implemented, at least in principle, and thus should be taken seriously. 
We also briefly consider extended Wigner's friend paradoxes, where our analysis can be used to define a form of relative facts to replace the Absoluteness of Observed Events.
Within this context, Ref.~\cite{wiseman2022thoughtful} takes having thoughts to be sufficient for being an observer, and proposes as the friend in an extended Wigner's friend experiment a human-level artificial intelligence running on a quantum computer. 
Our requirements (i)--(ii) can be read as minimal necessary conditions that such friend must meet.

Having discussed until now mainly topics that concern dynamics, we next turn to boundary conditions in the form of an observer's preparations and initial states.
We identify a potential regress in the certification of whether preparations succeed, suggesting connections with thermodynamics and the initial or boundary conditions under which observers can arise.

Finally, we turn to a brief list of remarks and questions regarding observers, and connect with related topics. This list of questions and remarks includes `what makes an observer different from a regular quantum system', the epistemic vs. ontic nature of the quantum state, (the arrow of) time, defining specific observers (`who is Alice, and who is Bob?') and free choice.

Within this whole work, at several important points we touch upon the topic of quantum reference frames (QRFs). We only briefly discuss the interplay of QRFs with observers, and leave a more detailed treatment for future work. We also only consider finite-dimensional systems, unless stated otherwise.

\vspace{0.5cm}

The remainder of this manuscript is organized as follows. We first define a general notion of an observer in \Cref{sec:general_def_observer}, and consider how notions of measurements, states and state updates can be derived from it. Next, we think more critically about our definition of an observer in \Cref{sec:challenging}. We consider the measurement problem, quantum reference frames, Wigner's friend and intersubjective agreement in \Cref{sec:measurements}, after which we consider how an observer can perform preparations in \Cref{sec:prep_preset_initial_states}. Finally, we present some remarks on our notion of an observer and connect to literature in \Cref{sec:remarks_questions_observers_literature}, to conclude in \Cref{sec:outlook}.

\section{Towards defining an observer: reading and writing}  \label{sec:general_def_observer}

In this first section, we propose a general notion of an observer (without specifying yet how different \textit{specific} observers are represented, related and defined, see \Cref{sec:remarks_questions_observers}). 
We base ourselves on the idea\footnote{I thank Raman Choudhary for discussions on this idea.} that an observer has a memory and is able to (i) read information from their memory (to be used for output or computations), while at the same time (ii) leaving that information in their memory readable for future computations and output after such reading operation, until a potential reset. 
As we will see, these requirements define a commutative structure on the observer's memory, which we refer to as the knowledge algebra. This algebra characterizes the information that can be held as facts by the observer.
The observer could also hold information satisfying only (i), but this could be viewed rather as a resource than a fact (see also \Cref{sec:arguments_for_ii}).
For the mathematical requirements, we rely heavily on concepts introduced in Ref.~\cite{ormrod2026decoherencestatecausalquantum}.

We first introduce the idea of the core requirements of our notion of an observer in \Cref{sec:idea_observer}, concerning reading operations acting on the memory. Next, after briefly outlining mathematical preliminaries in \Cref{sec:math_prelim}, we make these requirements precise in \Cref{sec:observer_reading}. Given the structure imposed by an observer's reading operations, we consider an observer's writing operations, including measurements, in \Cref{sec:writing}.

\subsection{Defining an observer: idea} \label{sec:idea_observer}

\paragraph{Dynamics of an observer.} First, we ask what properties a general observer should have to define what makes a system into an observer, i.e. `what is an observer?'. 
An observer is defined not only by their initial state, but also by their \textit{dynamics} (or in a Wheeler--DeWitt viewpoint, in the relation of their operations to some clock encoded in the state).

\paragraph{Two dynamical requirements for an observer.} Arguably, an observer needs a memory system $\mathbf{S}$ to store information.\footnote{Following Ref.~\cite{ormrod2026decoherencestatecausalquantum}, we denote a system in bold $\mathbf{S}$, as well as its algebra of operators $\mathbf{S}$, with Hilbert space $\mathcal{H}_{\mathbf{S}}$. We consider only finite-dimensional systems. We will often omit the tensor product, $\mathbf{ST}=\mathbf{S}\otimes \mathbf{T}$.}  
The observer needs (i) to be able to read information from the memory $\mathbf{S}$ into another system $\mathbf{W}$ for computations and communication etc. (given by unitary operations $U_\mathbf{SWE}$ for some environment $\mathbf{E}$), and (ii) not exhibit `information memory loss', i.e. this information from the memory $\mathbf{S}$ must remain potentially accessible after an operation $U$ by the observer, for example for later communicating this knowledge to another observer, or for a subsequent new computation involving this information, until a deliberate reset operation (by the observer). We discuss this second requirement (ii) in more detail in \Cref{sec:challenging}, where we propose to see (ii) as defining facts as opposed to information as a computational resource. 
We thus assume that we can model this reading interaction $U_\mathbf{SWE}$ as a unitary with environment $\mathbf{E}$. 
Often, we will take $\mathbf{W}$ to be some processor or working memory for the observer, or an external system.\footnote{Requirements (i)--(ii) are proposed as necessary, not sufficient, conditions for an (ideal) observer.  Candidate-observers that fail (ii) are discussed in \Cref{sec:candidate_observers}. The requirements hold for any system with decohered records. 
What they leave out is that the observer itself uses what it reads, which could perhaps be captured by taking $\mathbf{W}$ to belong to the observer, with the record read into $\mathbf{W}$ influencing the observer's subsequent operations, such as processing, output or action; see also \Cref{sec:challenging}. We do not attempt to formalize this here.}

We make these intuitive requirements more precise in the next sections.

\begin{figure*}[t]
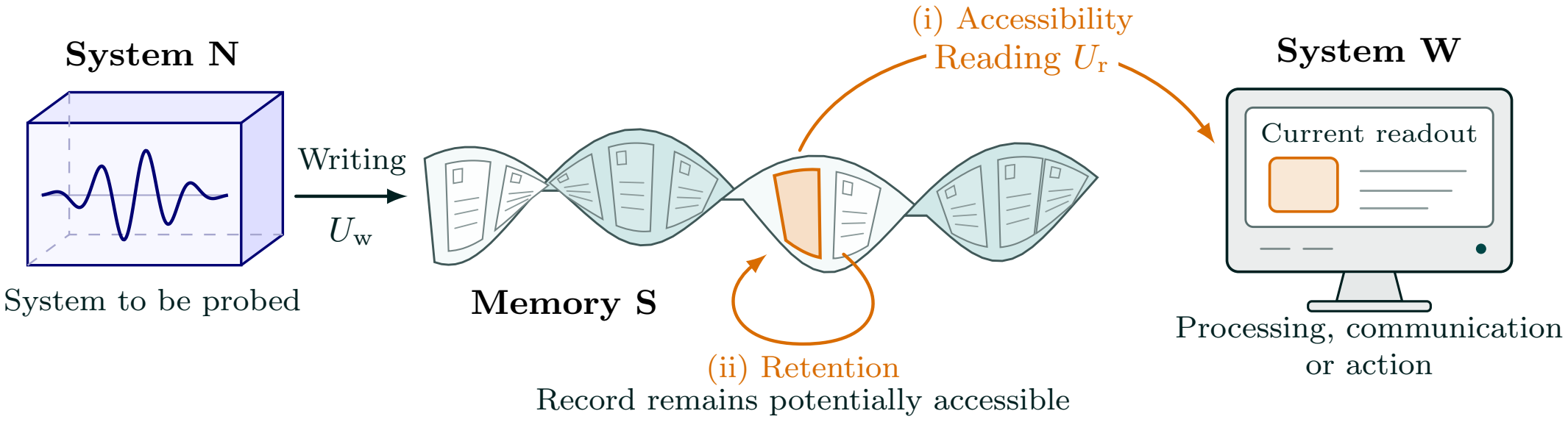

         {\centering \includestandalone[width=0.8\textwidth]{figs/observer2}}
         \caption{
         Schematic representation of an observer's writing and reading operations. Facts stored in the observer's
    memory $\mathbf{S}$ can (i) be made accessible to another
    system $\mathbf{W}$ for processing, communication or action, while (ii) remaining potentially
    accessible in $\mathbf{S}$ for subsequent use; this gives rise to a commutative structure of knowledge operators on $\mathbf{S}$.
    Information about a physical system $\mathbf{N}$ may be written into these knowledge operators of the observer's memory $\mathbf{S}$. 
         The ribbon and display are schematic representations, not assumptions about the physical structure of the systems.
    Arrows depict information flow.}
         \label{fig:observer}
\end{figure*}

\subsection{Defining an observer: mathematical preliminaries} \label{sec:math_prelim}

\paragraph{Causal influence, accessibility and potential accessibility.} To define our observer requirements of reading information and no memory loss, we will use concepts of Ref.~\cite{ormrod2026decoherencestatecausalquantum}, which uses notions of causal models. We start by defining the notion of causal influence by noncommutation in the Heisenberg picture.

\begin{definition}[Causal influence---operators~\cite{ormrod2026decoherencestatecausalquantum}]
    Let $M$ be an operator in $\mathbf{SF}$ and $N$ an operator on $\mathbf{TG}$, and $U$ a unitary from $\mathbf{SF}$ to $\mathbf{TG}$. $M$ \textbf{influences} $N$ through $U$, written $M \overset{U}{\rightarrow} N$ if $[U^{-1}(N),M] \neq 0$.
\end{definition}
Here and below, $U(M):=UMU^\dagger=\operatorname{Ad}_U(M)$ and $U^{-1}(N):=U^\dagger N U=\operatorname{Ad}_U^{-1}(N)$ denote the Heisenberg-picture action of $U$ on operators.

\begin{definition}[Causal influence---systems~\cite{ormrod2026decoherencestatecausalquantum}]
   We write $M \xrightarrow{U} \mathbf{G}$  if  $M \notin {U}^{-1}(\mathbf{G})^{\prime}$, i.e. if some $N_{\mathbf{G}} \in \mathbf{G}$ is influenced by  $M$.
\end{definition}

Using the notion of causal influence, one can define \textit{accessibility}~\cite[Def.~3.3]{ormrod2026decoherencestatecausalquantum}, i.e. what causal influences are required for $U$ to make information about an operator $M_\mathbf{S}$ flow into $\mathbf{G}$? Accessibility can be seen as a mathematical requirement of the `reading' operation by an observer. 

\begin{definition}[Accessibility~\cite{ormrod2026decoherencestatecausalquantum}] \label{def:access}
    Let $M_\mathbf{S} \in \mathbf{S}$. $M_\mathbf{S}$ is \textbf{made accessible} to $\mathbf{G}$ through $U$ if for all $G_\mathbf{S} \in \mathbf{S}$ such that $[G_\mathbf{S},M_\mathbf{S}]\neq 0$, we have $G_\mathbf{S} \xrightarrow{U} \mathbf{G}$. The set of all such accessible operators through $U$ is denoted by $\mathbf{S}^U_{\mathrm{acc}\,\mathbf{G}}$.
\end{definition}

One intuition behind this definition is that $M_\mathbf{S}$ is made accessible to $\mathbf{G}$ through $U$ if `$\mathbf{G}$ notices any local change made to $M_{\mathbf{S}}$'~\cite{ormrod2026decoherencestatecausalquantum}.
Whether this information is truly accessible in $\mathbf{G}$ depends on the initial state of $\mathbf{F}$, see also \Cref{sec:prep_preset_initial_states,sec:arguments_for_ii}.

Our second requirement is that the observer cannot exhibit information loss, and will be determined by \textit{potential accessibility} of Ref.~\cite[Def.~3.4]{ormrod2026decoherencestatecausalquantum}, also referred to there as `survival or proliferation of information about an observable'. 

\begin{definition}[Potential accessibility~\cite{ormrod2026decoherencestatecausalquantum}] \label{def:pot_access} Let $M_\mathbf{S} \in \mathbf{S}$. $\mathbf{G}$ leaves $M_\mathbf{S}$ \textbf{potentially accessible} after $U$ if there exist systems $\mathbf{H},\mathbf{I}$ and a unitary $V: \mathbf{TH}\rightarrow\mathbf{RI}$ such that $M_\mathbf{S} \in \mathbf{SF}_{\mathrm{acc}\,\mathbf{I}}^{V \circ U}$.
\end{definition}

Potential accessibility is equivalent to non-influence and to not leaking into the environment~\cite[Theorem 3.1]{ormrod2026decoherencestatecausalquantum}.

\begin{theorem}[Equivalent characterizations of potential accessibility~\cite{ormrod2026decoherencestatecausalquantum}] \label{th:equivalents_of_potential_accessibility}
    For any unitary channel $U: \mathbf{SF}\rightarrow \mathbf{TG}$ and operator\footnote{Ref.~\cite{ormrod2026decoherencestatecausalquantum} uses `observable' $M_\mathbf{S}$ instead of `operator', but these equivalences hold for operators as well, whereas the use of `observable' is for pedagogical reasons as Ref.~\cite{ormrod2026decoherencestatecausalquantum} explains in its Appendix A.} $M_\mathbf{S} \in \mathbf{S}$, the following are equivalent: \begin{itemize}
        \item $M_\mathbf{S} \in \mathbf{S}_{\mathrm{pacc}\,\mathbf{G}}^U$
        \item $M_\mathbf{S}$ does not influence $\mathbf{G}$, i.e. $M_\mathbf{S} \overset{U}{\not\to} \mathbf{G}$, 
        \item $M_\mathbf{S}$ does not leak into the environment, i.e. $U(M_\mathbf{S}) \in \mathbf{T}$. 
    \end{itemize} 
    \end{theorem}

The combination of accessibility and potential accessibility is called \textit{decoherence} in Ref.~\cite{ormrod2026decoherencestatecausalquantum}, capturing the intuition of decoherence as quantum causal Darwinism, involving reproduction (accessibility) and survival (potential accessibility). We will, however, need it for another purpose. Namely, our definition of an observer requires reading $U$ of information from the memory system $\mathbf{S}$ (accessibility) and no information/memory loss in $\mathbf{S}$ (potential accessibility), as we lay out in more detail in the next section.

\begin{definition}[Decoherence~\cite{ormrod2026decoherencestatecausalquantum}] \label{def:decoh}
Let $M_{\mathbf{S}} \in \mathbf{S}$. $M_{\mathbf{S}}$ is \textbf{decohered} by $U$ relative to $\mathbf{G}$ if it is both accessible to $\mathbf{G}$ and left potentially accessible by $\mathbf{G}$ through $U$. The set of decohered operators is thus given by \begin{equation}
    \mathbf{S}_{\mathrm{dec}\,\mathbf{G}}^U := \mathbf{S}_{\mathrm{acc}\,\mathbf{G}}^U \cap \mathbf{S}_{\mathrm{pacc}\,\mathbf{G}}^U.
\end{equation}
Moreover, $U$ is said to be \textbf{decohering} if at least one nontrivial observable is decohered, i.e., if $\mathbf{S}_{\mathrm{dec}\,\mathbf{G}}^U  \neq \mathbb{C} \mathbb{1}_\mathbf{S}$.
\end{definition}

\subsection{An observer's reading operations} \label{sec:observer_reading}

Recall our two requirements from \Cref{sec:idea_observer}, that the observer has a memory system $\mathbf{S}$ to store information, with (i) unitaries to read information from $\mathbf{S}$ into another system $\mathbf{W}$, and (ii) the requirement of `no information loss' for facts: that factive information from $\mathbf{S}$ must remain potentially accessible after subsequent operations by the observer (until a potential reset). 
We now make these intuitive requirements more precise.

\paragraph{Mathematics of the two observer requirements for a single reading operation.}
We start by considering a specific example, a single reading unitary $U$ reading from the memory $\mathbf{S}$ into $\mathbf{W}$. The information of $\textbf{S}$ must now (i) be accessible in $\mathbf{W}$, given by `knowledge operators' on $\mathbf{S}$ to be made \textit{accessible} to $\mathbf{W}$ by $U$, i.e. in $\mathbf{S}_{\mathrm{acc}\,\mathbf{W}}^{U}$ as defined in \Cref{def:access}.\footnote{We will consider the systems $\mathbf{S},\mathbf{W}$ before and after the unitary operation to be the same, but the bipartition of \Cref{def:access,def:pot_access,def:decoh} of inputs and outputs to define causal influence and (potential) accessibility may be chosen to include different systems (for instance if an additional system $\mathbf{E}$ is considered).} 
We define the observer's facts or knowledge as the information that the observer can read from their memory while not losing that information, in the sense that it can be re-read by a subsequent reading operation; we do not want the observer to suffer a loss of memory. 
For this, we need (ii) the `knowledge operator' $M_\mathbf{S}$ on $\mathbf{S}$ to also remain potentially accessible, for example for outputting this knowledge to another observer, or for a subsequent new computation involving this information. Thus, we want that $\mathbf{W}$ leaves $M_\mathbf{S}$ potentially accessible after $U$, $M_\mathbf{S} \in \textbf{S}_{\mathrm{pacc}\,\mathbf{W}}^U$, per \Cref{def:pot_access}~\cite{ormrod2026decoherencestatecausalquantum}.
Note that these are state-independent requirements; the concept of a state of a system will be derived in \Cref{sec:writing}.\footnote{\label{fn:state_dependent_reading} One could question such a state-independent requirement, and argue that often, real-world memories are only read out and retained for an isometry defined on a certain initial ready subspace of the system the information is written into. In such case, one could use the definition of accessibility and faithful recovery (replacing potential accessibility) for isometries of \Cref{sec:arguments_for_ii}, i.e. \Cref{def:access_isometry,def:faithful_recovery} and \Cref{th:commutativity_isometries}. We do not go into more detail here.}

As a result, when considering a single reading operation $U$, we see that the knowledge operators $M_\mathbf{S}$ corresponding to the observer's facts in $\textbf{S}$ must be the ones that are made accessible to $\mathbf{W}$ and left potentially accessible by $\mathbf{W}$ through $U$, i.e. the ones decohered by $U$ per \Cref{def:decoh}~\cite{ormrod2026decoherencestatecausalquantum}: \begin{equation}
    M_\mathbf{S} \in \mathbf{S}^U_{\mathrm{acc}\,\mathbf{W}} \cap \mathbf{S}^U_{\mathrm{pacc}\,\mathbf{W}}.
\end{equation} This algebra of decohered operators forms a commutative von Neumann algebra~\cite{ormrod2026decoherencestatecausalquantum}, and splits the Hilbert space $\mathcal{H}_{\mathbf{S}}$ into preferred subspaces, namely the joint eigenspaces of the decohered projectors, as we explain below \cref{def:info_operators_compositions_general_no_reset}.

We should make sure that the information that can be read from the memory is nontrivial; it might be that the commutative algebra is trivial, i.e. $\mathbb{C} \mathbb{1}$, which would also make the Hilbert space decomposition trivial: $\mathcal{H}_{\mathbf{S}}=\mathcal{H}_{\mathbf{S}}$.

\vspace{0.5cm}

\paragraph{Mathematics of the two observer requirements for compositions of operations.} 
In the previous paragraph we saw that a single reading operation $U_1: \mathbf{SW} \rightarrow \mathbf{SW}$ of the observer singles out an observer's facts defined by `knowledge operators' that form a commutative von Neumann algebra under the requirements (i)-(ii) of $U_1$.
If there is a subsequent operation $U_2$ by the observer, we must make sure the knowledge operators $M_\mathbf{S}^{U_1}$ of the reading operation $U_1$ remain potentially accessible for the observer to not exhibit memory loss. Note that here we exclude a potential operation by the observer that would reset this information on $\mathbf{S}$. We come back to this point later in \Cref{sec:prep_preset_initial_states}.
Therefore, the knowledge operators $M_\mathbf{S}$ in $\mathbf{S}$ must now in addition be left potentially accessible by $U_2 \circ U_1$, i.e. 
\begin{equation}
    M_\mathbf{S} \in \mathbf{S}^{U_2 \circ U_1}_{\mathrm{pacc}\,\mathbf{W}}.
\end{equation}
In other words, after $U_1$, we have that $U_1(M_\mathbf{S})$ must be left potentially accessible by $U_2$.
Thus, after the reading operation $U_1$ and subsequent operation $U_2$ that should not erase the observer's memory, the knowledge operators $M_\mathbf{S}$ on $\mathbf{S}$ are the ones satisfying \begin{equation}
    M_\mathbf{S} \in  \mathbf{S}^{U_1}_{\mathrm{acc}\,\mathbf{W}} \cap \mathbf{S}^{U_1}_{\mathrm{pacc}\,\mathbf{W}} \cap \mathbf{S}^{U_2 \circ U_1}_{\mathrm{pacc}\,\mathbf{W}},
\end{equation} as identified before the interaction $U_1$; they can be identified with those after the interaction $U_1$ by acting with $\text{Ad}_{U_1}$, for instance.

We have left the function of the operation $U_2$ unspecified on purpose. If $U_2$ acts as the identity on $\mathbf{S}$, for instance a computation only acting on $\mathbf{W}$, the additional requirement of potential accessibility of the knowledge operators under $U_2 \circ U_1$ is trivially satisfied. 
On the other hand, if $U_2$ acts nontrivially on $\mathbf{S}$, for instance an operation reading from $\mathbf{S}$ or writing into $\mathbf{S}$, this requirement is nontrivial. 

If $U_2$ is another operation reading out facts, we must again apply our requirements (i)-(ii) to the reading $U_2$ as well, namely that (i) $U_2$ reads information from $\mathbf{S}$ into $\mathbf{W}$ (making the knowledge operators on $\mathbf{S}$ associated with this reading operation $U_2$ accessible to $\mathbf{W}$), while (ii) not exhibiting memory loss, i.e., these knowledge operators should be left potentially accessible by $U_2$. 
A reading operation $U_2$ thus gives new knowledge operators, in addition to those associated with $U_1$: 
\begin{equation}
     M_\mathbf{S} \in  \mathbf{S}_{\mathrm{dec}\,\mathbf{W}}^{U_2} = \mathbf{S}^{U_2}_{\mathrm{acc}\,\mathbf{W}} \cap \mathbf{S}^{U_2}_{\mathrm{pacc}\,\mathbf{W}}.
\end{equation}
With two subsequent reading operations $U_1,U_2$, we thus get a set of knowledge operators forming the knowledge algebra generated by 
\begin{equation}
    \text{Ad}_{U_1} \big( \mathbf{S}^{U_1}_{\mathrm{dec}\,\mathbf{W}} \cap \mathbf{S}^{U_2 \circ U_1}_{\mathrm{pacc}\,\mathbf{W}} \big) \cup \mathbf{S}^{U_2}_{\mathrm{dec}\,\mathbf{W}} .
\end{equation} 
The $\text{Ad}_{U_1}$ makes sure the operators are compared at the time after $U_1$ has been applied; the unitary $U_1$ maps knowledge operators $M_\mathbf{S}$ on the in-system $\mathbf{S}$ that can be read by $U_1$ to operators $U_1(M_\mathbf{S})$ on the system $\mathbf{S}$ after $U_1$ has been applied, at which point the knowledge operators for $U_2$ are defined.

We can now generalize this as follows. 
Consider a sequence of operations \(U_1,\ldots,U_n\) on the composite system \(\mathbf{SWE}\), with $\mathbf{E}$ the environment system and $\mathbf{W}$ the system into which information from the observer's memory $\mathbf{S}$ is read. Define
\begin{equation}
V_{j:i}:=U_j\cdots U_i,\qquad j\geq i.
\end{equation} and let \(\mathcal R\subseteq\{1,\ldots,n\}\) denote the indices of reading operations (other operations could include computations on $\mathbf{W}$, for instance).
For each reading operation \(i\in\mathcal R\), we define
\begin{equation}
\mathcal I_i^{(n)}
:=
\mathbf S_{\mathrm{acc}\,\mathbf{W}}^{U_i}
\cap
\bigcap_{j=i}^{n}
\mathbf S_{\mathrm{pacc}\,\mathbf{WE}}^{V_{j:i}},
\end{equation} giving the information that is accessible to $\mathbf{W}$ through \(U_i\) while keeping that information potentially accessible in the memory after that operation and every subsequent operation, up to the final operation \(U_n\).

We then define the knowledge operators as follows.

\begin{definition} [Knowledge operators from compositions of general operations without reset] \label{def:info_operators_compositions_general_no_reset}
    Given a sequence of operations \(U_1,\ldots,U_n\), including reading operations indexed by \(\mathcal R\), the observer's \emph{knowledge algebra} at the end of this sequence is defined as
\begin{equation}
\mathcal A^{\mathrm{know}}_{\mathbf S}
[U_1,\ldots,U_n]
:=
C^*\left[
\bigcup_{i\in\mathcal R}
\operatorname{Ad}_{V_{n:i}}
\left(\mathcal I_i^{(n)}\right)
\right].
\end{equation}

The elements of this algebra are called the observer's \emph{knowledge operators}.
\end{definition}

Note that to define $\mathbf{S}_{\mathrm{acc}\,\mathbf{W}}^{U_i}$, we choose a different input and output bipartition, i.e. $\mathbf S|\mathbf{WE}$ for the input and $\mathbf{SE}|\mathbf W$ for the output.
In the rest of this work, when considering reading from $\mathbf{S}$ to $\mathbf{W}$, we will consider a trivial environment or reading operations acting trivially on the environment.

The algebra $ \mathcal{A}_\mathbf{S}^\text{know}$ on $\mathbf{S}$ can thus change over time as new reading operations read from $\mathbf{S}$ (or as resets happen), and is commutative as we prove now. 

\begin{prop} \label{prop:commutative_vN}
    The algebra $\mathcal{A}^\mathrm{know}_\mathbf{S}$ is a commutative von Neumann algebra.
\end{prop}
\begin{proof} First of all, note that $\mathcal{A}_\mathbf{S}^\text{know} \subset \mathbf{S}$, because potential accessibility under $V_{n:i}$ means that $V_{n:i}$ sends an operator in $\mathbf{S}$ to an operator on $\mathbf{S}$ by \cref{th:equivalents_of_potential_accessibility}.
Let $M_\mathbf{S}, N_\mathbf{S} \in \bigcup_{i=1,i \in \mathcal{R}}^n \operatorname{Ad}_{V_{n:i}}\left(\mathcal{I}_i^{(n)}\right)$. Then there exist $i,j$ with $\operatorname{Ad}^{-1}_{V_{n:i}}(M_\mathbf{S}) \in \mathcal{I}_i^{(n)}$ and $\operatorname{Ad}^{-1}_{V_{n:j}}(N_\mathbf{S}) \in \mathcal{I}_j^{(n)}$. Without loss of generality, suppose that $i \leq j$.  Suppose that $[M_\mathbf{S},N_\mathbf{S}]\neq 0$, so that also $$[\operatorname{Ad}^{-1}_{V_{n:j}}(M_\mathbf{S}),\operatorname{Ad}^{-1}_{V_{n:j}}(N_\mathbf{S})]\neq 0.$$ 
As $\operatorname{Ad}^{-1}_{V_{n:j}}(N_\mathbf{S}) \in \mathbf{S}_{\mathrm{acc}\,\mathbf{W}}^{U_j}$, we must have that $\operatorname{Ad}^{-1}_{V_{n:j}} (M_\mathbf{S}) \overset{U_j}{\rightarrow} \mathbf{W}$, and so there exists an $X \in \mathbf{W}$ such that $$[\operatorname{Ad}^{-1}_{V_{n:j}}(M_\mathbf{S}),U_j^{-1}(X)] \neq 0.$$ Conjugating by \(V_{j-1:i}^{-1}\), we obtain $[\operatorname{Ad}^{-1}_{V_{n:i}}(M_\mathbf{S}),(U_j \circ \ldots \circ U_i)^{-1}(X)] \neq 0$, and so $\operatorname{Ad}^{-1}_{V_{n:i}}(M_\mathbf{S}) \overset{V_{j:i}}{\rightarrow} \mathbf{W}$, which implies that also  $$\operatorname{Ad}^{-1}_{V_{n:i}}(M_\mathbf{S}) \overset{V_{j:i}}{\rightarrow} \mathbf{WE}.$$ However, using \cref{th:equivalents_of_potential_accessibility}, this would imply that $\operatorname{Ad}^{-1}_{V_{n:i}}(M_\mathbf{S}) \notin \mathbf{S}_{\mathrm{pacc}\,\mathbf{WE}}^{V_{j:i}}$, and thus that $\operatorname{Ad}^{-1}_{V_{n:i}}(M_\mathbf{S}) \notin \mathcal{I}_i^{(n)}$. We thus obtain a contradiction, and conclude that $M_\mathbf{S}$ and $N_\mathbf{S}$ must commute. As moreover this generating set $\bigcup_{i=1,i \in \mathcal{R}}^n \operatorname{Ad}_{V_{n:i}}\left(\mathcal{I}_i^{(n)}\right)$ is closed under adjoints (since accessibility and potential accessibility both are), the algebra generated by this set of pairwise commutative elements is a commutative von Neumann algebra, ending our proof.
\end{proof}

As a result of this algebra being a commutative von Neumann algebra, we obtain a decomposition \begin{equation}
    \mathcal{H}_\mathbf{S} = \bigoplus_{i=1}^m \mathcal{H}_i^\mathbf{S},
\end{equation} which we will also refer to as the observer's `knowledge decomposition',\footnote{If this decomposition of the Hilbert space consists of only one-dimensional subspaces, which occurs iff the knowledge algebra $\mathcal A_\mathbf{S}^\text{know}$ is maximal abelian, one obtains a preferred basis for the observer's memory. This preferred basis or preferred Hilbert space decomposition of the observer's memory was referred to as a personal preferred orthogonal `knowledge' basis for the observer to interpret information in their memory in Ref.~\cite{walleghem_refined_2024}. Here we give a dynamical explanation of how such basis or decomposition arises, namely from the physical requirements that an observer needs to be able to read information from their memory, while not losing that information from their memory.} with \begin{equation}
    \mathcal{A}_\mathbf{S}^\text{know} = \text{span}_\mathbb{C} \{ \Pi_i^\mathbf{S} | i \in \{1, \ldots, m\}\}
\end{equation} where $\Pi_i^\mathbf{S}: \mathcal{H}_\mathbf{S} \rightarrow \mathcal{H}_\mathbf{S}$ projects onto the subspace $\mathcal{H}^\mathbf{S}_i$. 

The knowledge algebra identifies the possible facts of the observer, rather than specifying which of these facts are actually instantiated or successfully read out. Such successful readout additionally depends on the state of the memory and the relevant initial conditions for the reading operations.

\begin{remark}[Successful reading and writing and `ready'-state preparations] \label{remark:successful_reading_ready}
    The above definition defines `knowledge operators' as those that can be read from the observer's memory into $\mathbf{W}$ while not losing that information from the memory. This merely considers the possibility of reading, and does not necessarily mean that the reading operations were successful. For this, system $\mathbf{W}$ needs to be in an appropriate ready state, or subsets of ready states. 
Similarly, for writing operations, for information to be successfully written into the observer's memory, their memory needs to be appropriately initialized into a ready sector.
We consider writing operations in more detail in \Cref{sec:writing}, and the questions of state preparations, initialization into ready states, and resets in \Cref{sec:prep_preset_initial_states}.
(While we consider ideal observers with pure state or subsector preparations, preparing exact ready states is an idealization by the third law of thermodynamics~\cite{Masanes_2017,taranto2023landauer}.)
\end{remark}

\begin{remark}[Relation to no-broadcasting] \label{remark:no_broadcasting_reading}
 The formulation of decoherence as the combination of accessibility and potential accessibility~\cite{ormrod2026decoherencestatecausalquantum}, and our corresponding requirements of reading information from a memory while not exhibiting information loss in that memory, can be seen as an algebraic counterpart of the no-broadcasting restriction on perfectly reusable information~\cite{Barnum_1996,busch2009noinformation,Heinosaari_2010}.
\end{remark}

\begin{remark}[Avoiding high computational complexity and practically potentially accessible information] \label{remark:observer_reading_comp_complexity} 
Practically, we also need that information in an observer's memory as determined by the reading operations through accessibility and potential accessibility can actually be read by the observer in a feasible physical time. For instance, if the observer's memory consists of $n$ qubits, with certain information only accessible through a reading operation of high computational complexity (a circuit of size exponential in $n$, for instance), such information may practically be unrecoverable for the observer.
Potential accessibility does not in itself guarantee that the operation through which the information can subsequently be accessed belongs to the  set of operations the observer can actually implement. 
A stronger characterization of an observer could additionally include a repertoire of operations the observer can implement. 
\end{remark}

\begin{remark}[Noise and approximate (potential) accessibility]
    If the observer's systems are subject to noise or to limited accuracy control, the observer might require a certain robustness for the information made accessible in $\mathbf{W}$, for instance, to be accessible by their limited accuracy or noisy operations. We leave such treatment for future work.
\end{remark}

\begin{remark}[Knowledge algebra is relative to history of operations]
    Suppose Alice has two possible reading operations on a qubit of her memory, $U_Z=\operatorname{CNOT}_{\mathbf{S}\to \mathbf{W}}$ and $U_X=(H_\text{Had}^\mathbf{S}\otimes\mathbb{1}_\mathbf{W})
U_Z
(H^\mathbf{S}_\text{Had}\otimes\mathbb{1}_\mathbf{W}),$ with $H_\text{Had}^\mathbf{S}$ the Hadamard gate on the qubit of $\mathbf{S}$. Here, $U_Z$ induces a knowledge algebra generated by $Z_\mathbf{S}$ and $U_X$ induces a knowledge algebra generated by $X_\mathbf{S}$. While $U_Z,U_X$ might both be possible reading operations for Alice, their knowledge operators do not commute; reading through $U_X$ might erase information that would be read by $U_Z$. This is why our definition of an observer's knowledge algebra is relative to a specified history and why we should require the knowledge operators to survive subsequent operations. If we wanted to define the knowledge algebra by \emph{all} possible reading operations of an observer, we would require an additional compatibility assumption.
\end{remark}

\begin{remark}[Actual retention of memory records]
In our current definition (\Cref{def:info_operators_compositions_general_no_reset}), a knowledge operator that is read at time \(i\) but destroyed at time \(j\) simply ceases to contribute to the knowledge algebra at time \(j\).
Thus, mathematically, our definition tells us which previously read knowledge has survived, but it does not itself enforce the requirement that an observer never loses that information.
To additionally require that an ideal observer retains their acquired knowledge, we impose that, between deliberate resets,
\begin{equation}
\operatorname{Ad}_{U_{n+1}}
\left(\mathcal A^{\mathrm{know}}_{\mathbf S}(n)\right)
\subseteq
\mathcal A^{\mathrm{know}}_{\mathbf S}(n+1).
\end{equation}
Thus, new knowledge may be acquired, but previously acquired knowledge is not lost except through a reset.    
\end{remark}

\begin{remark}[Terminology] 
    Table~\ref{tab:observer_terminology} summarizes our
terminology. We distinguish between information in general and facts (which we also refer to as `knowledge'), given by information that the observer can read from their memory while retaining it for subsequent reuse.
The knowledge algebra thus determines the structure of the possible facts of the observer.
\end{remark}

\begin{table*}[t]
    \caption{Terminology used to distinguish general physical
    information from an observer's knowledge structure and facts.}
    \label{tab:observer_terminology}

    \centering
    \small
    \renewcommand{\arraystretch}{1.3}
    \setlength{\tabcolsep}{6pt}

    \begin{tabular}{
        @{}
        p{0.22\textwidth}
        p{0.13\textwidth}
        p{0.56\textwidth}
        @{}
    }
    \toprule
    \textbf{Term} & \textbf{Notation} & \textbf{Meaning} \\
    \midrule

    Information
    & ---
    & Information encoded in a physical system, not
    necessarily satisfying requirements (i) and (ii). \\

    \addlinespace[2pt]

    Knowledge operators
    & ---
    & Elements of the observer's knowledge algebra,
    associated with information that can be read and
    retained. \\

    \addlinespace[2pt]

    Knowledge algebra
    & $\mathcal{A}_\mathbf{S}^{\mathrm{know}}$
    & The commutative algebra determined by the
    observer's reading operations and retention
    requirements (i)-(ii). \\

    \addlinespace[2pt]

    Knowledge projectors
    & $\Pi_i^\mathbf{S}$
    & Minimal nonzero projections in the knowledge
    algebra. \\

    \addlinespace[2pt]

    Knowledge sectors
    & $\mathcal{H}_i^\mathbf{S}$
    & Mutually orthogonal subspaces of the memory
    Hilbert space associated with the knowledge
    projectors. \\

    \midrule

    Facts
    & ---
    & Particular information records instantiated in
    the observer's memory that can be read and retained
    for subsequent use. \\

    \addlinespace[2pt]

    Information resources
    & ---
    & Information available for processing or action,
    but not necessarily retained after use. \\

    \bottomrule
    \end{tabular}
\end{table*}

\subsection{An observer's writing operations} \label{sec:writing}

\paragraph{Writing operations yield POVMs.}  Now suppose the observer has some information that they want to write into the memory $\mathbf{S}$. This may be some measurement outcome, the result of a computation in a working memory, etc.; we denote the system holding the information by $\mathbf{N}$. 
The observer must thus perform an operation $U$ on $\mathbf{SN}$ that makes that information from $\mathbf{N}$ accessible to $\mathbf{S}$ through $U$. 
Moreover, if the observer's writing operation $U$ should not reset information in its memory (no information loss in their memory), then all knowledge operators in the observer's memory $\mathbf{S}$ that the observer can read out that are not associated with this newly written information should be left potentially accessible by $U$; this thus leads to an extra requirement on $U$ or the knowledge operators as we saw in \Cref{def:info_operators_compositions_general_no_reset}. 
If we take the reading operations to be determined already, this thus places constraints on this writing operation. The knowledge operators it disturbs are then exactly how the writing operation actually writes information into the observer's memory, which can then be used by the observer.

Now for this information to be made part of the observer's information, it must be part of the observer's knowledge operators, i.e. the information from $\mathbf{N}$ that can be written into $\mathbf{S}$ is determined by the operators $M_\mathbf{N} \in \mathbf{N}_{\mathrm{acc}\,\mathcal{A}_\mathbf{S}^\text{know}}^{U_\text{w}}$, with $\mathcal{A}_\mathbf{S}^\text{know}$ the commutative von Neumann algebra generated by the knowledge projectors $\Pi_i^\mathbf{S}$. 
This thus imposes a certain structure on the system $\mathbf{N}$ whose information is written into the observer's memory $\mathbf{S}$: pulling back the projectors $\Pi_i^\mathbf{S}$ to $\mathbf{N}$ through the writing unitary $U_\text{w}$ gives a POVM.

Namely, let $\Pi_i^\mathbf{S}$ be the projectors associated with the decomposition of the Hilbert space of $\mathbf{S}$ imposed by the knowledge operators per \Cref{def:info_operators_compositions_general_no_reset}.\footnote{Here, the knowledge projectors are understood relative to the subsequent reading operations available to the observer, and are considered at the time immediately after the writing operation.} The writing unitary $U_{\text {w}}$ induces a channel from $\mathbf{N}$ into the memory and looking backwards in the Heisenberg picture, each possible `outcome record' per $\Pi_i^\mathbf{S}$ defines an effect on $\mathbf{N}$:
\begin{equation} \label{eq:POVM_writing}
\Phi^*(\Pi_i^\mathbf{S}) := E_i^\mathbf{N}:=\operatorname{Tr}_\mathbf{S}\left[\left(\sigma_\mathbf{S}^0 \otimes \mathbb{1}_\mathbf{N}\right) U_{\text{w}}^{\dagger}\left(\Pi_i^\mathbf{S} \otimes \mathbb{1}_\mathbf{N}\right) U_{\text{w}}\right]
\end{equation}
Then empirical probabilities are determined by
\begin{equation}
p\left(i \mid \rho_\mathbf{N}\right)=\operatorname{Tr}\left(\rho_\mathbf{N} E_i^\mathbf{N}\right) ,
\end{equation} as we will derive in \ref{par:density_operators},
and
\begin{equation}
\left\{E_i^\mathbf{N}\right\}_i
\end{equation}
is a POVM on $\mathbf{N}$.
Here the index $i$ may also denote a coarser indexing than the finest knowledge decomposition of $\mathbf{S}$, corresponding to the indexing that can be read out by a subset of reading operations, i.e., the ones for which one wants to write this information into $\mathbf{S}$. 
Here $\sigma^0_\mathbf{S}$ is an appropriately chosen initial state for $\mathbf{S}$. 

\vspace{0.5cm}

In fact, we can also derive such POVMs without already specifying the state $\sigma^0_\mathbf{S}$ for the observer's memory $\mathbf{S}$. 
Let $\Pi_0^\mathbf{S}$ be the knowledge projector in the observer's initial knowledge algebra, projecting onto the ready sector of the observer's memory for the writing operation $U_\text{w}$.
We next require that the writing unitary $U_\text{w}$ is such that the outcome projectors, pulled back to the initial ready sector, act trivially on the degrees of freedom of $\mathbf{S}$ within this ready sector, i.e.,
\begin{equation} 
(\Pi_0^\mathbf{S}\otimes \mathbb{1}_\mathbf{N}) U_\text{w}^\dagger(\Pi_i^\mathbf{S}\otimes \mathbb{1}_\mathbf{N})U_\text{w} (\Pi_0^\mathbf{S}\otimes \mathbb{1}_\mathbf{N})
 = \Pi_0^\mathbf{S}\otimes E_i^\mathbf{N}
\label{eq:ready_sector_effects}
\end{equation}
for some operators $E_i^\mathbf{N}$ on $\mathbf{N}$. 
(This condition is automatically satisfied if the ready sector is
one-dimensional.) 
Positivity and completeness of the projectors $\Pi_i^\mathbf{S}$ imply that $E_i^\mathbf{N}\geq 0$ and $\sum_i E_i^\mathbf{N}= \mathbb{1}_\mathbf{N}$, respectively. 
We conclude that the operators $\{E_i^\mathbf{N}\}_i$ constitute a POVM on $\mathbf{N}$, obtained from the observer's writing dynamics and knowledge
decomposition without using the notion of a state.
This derivation of the POVM $E_i^\mathbf{N}$ without making use of a state will ensure that our derivation of states as density matrices in \ref{par:density_operators} will not be circular.

\vspace{0.5cm}

Moreover, every observable of knowledge operators in the observer's memory pulled back to $\mathbf{N}$ through the writing unitary $U_\text{w}$ is a classical post-processing of this one parent POVM $E_i^\mathbf{N}$.
As a result, pulling back any two observables $A,B$ in $\mathcal{A}_\mathbf{S}^\text{know}$ to $\mathbf{N}$ through $U_\text{w}$, the measurements corresponding to \(A\) and \(B\) are both post-processings of $E_i^\mathbf{N}$ and thus are jointly measurable. Namely, as $ \mathcal{A}_\mathbf{S}^\text{know}$ is a commutative von Neumann algebra, every element $A \in \mathcal{A}_\mathbf{S}^\text{know}$ can be written as
\begin{equation}
A = \sum_i a_i \Pi_i^\mathbf{S}.
\end{equation}
The pullback of \(A\) to \(\mathbf{N}\) through the writing operation $U_\text{w}$ is thus given by 
\begin{equation} 
\Phi^*(A) = \sum_i a_i E_i^\mathbf{N}.
\end{equation}
The POVM associated with the observable \(A\) is obtained by coarse-graining the parent POVM according to the eigenvalues \(a_i\).
Also POVMs on $\mathbf{S}$ with effects being knowledge operators are classical post-processings of the projectors $\Pi_j$.

\begin{remark}[Reliable measurements] \label{remark:reliable_measurements}
The independence of the induced POVM from degrees of freedom of the observer's memory within the ready sector per \cref{eq:ready_sector_effects} can perhaps be seen as part of a definition of a good `measurement' (in unitary representation) on $\mathbf{N}$ for the observer (and as a good apparatus if measuring through an apparatus, see also Ref.~\cite{beck2025povm} for a similar argument that meaningful experiments require outcome probabilities to be largely insensitive to microscopic variations in the apparatus initialization). 
We also take as part of this definition that the observer's statistics depend on the writing operation only through the POVM it induces, i.e., writing operations, including sequential ones, that induce the same POVM element are operationally equivalent, i.e.\ $E_{a|x}=E_{a'|x'}$ implies $p(a|x,P)=p(a'|x',P)$ for all preparations $P$. This is an operationally testable property of the measurement interaction, and in quantum theory it holds automatically for writing operations satisfying the ready-sector condition. We state it here, however, because we do not presuppose the Born rule. It plays the role of the assumption, in Gleason-type derivations~\cite{busch2003quantum,Caves_2004}, that probabilities depend only on the effect and not on the measurement in which it occurs.
The stronger condition for the associated instrument to be independent of these degrees of freedom is given in \cref{eq:instrument_ready_sector}.
Moreover, \cref{eq:condition-state_update-rule} ensures that the reduced state assigned by the observer to the system $\mathbf{N}$ after state updating is sufficient to determine the statistics of future measurements, despite possible correlations between $\mathbf{N}$ and the observer's memory. 
Without such conditions, the observer may need to account for additional degrees of freedom of their own memory or correlations with the system they are probing, in order to make predictions. 
These conditions thus relate the physical organization and dynamics of an observer to the possibility of describing the world separately from themselves, and suggest an interesting
connection with the study of quantum processes (with memory)~\cite{chiribella2009theoretical,oreshkov2012quantum}.
\end{remark}

\vspace{0.5cm}

\paragraph{Writing operations yield instruments.}
We have described the POVM elements associated with a unitary writing information into the observer's memory, but we can in fact be more precise and outline the instrument from which the POVM elements are obtained. Namely, the instrument $\{\mathcal{J}_i^\mathbf{N}\}_i$ for this measurement by the observer is given by \begin{equation} \label{eq:instrument_writing}
\mathcal{J}_i^\mathbf{N}(\rho_\mathbf{N}) = \Tr_\mathbf{S} \left[(\Pi_i^\mathbf{S} \otimes \mathbb{1}_\mathbf{N}) U_\text{w}(\sigma_\mathbf{S}^0 \otimes \rho_\mathbf{N})U_\text{w}^\dagger (\Pi_i^\mathbf{S} \otimes \mathbb{1}_\mathbf{N})\right].
\end{equation}
The POVM is then obtained from this instrument by
\begin{equation}
E_i^\mathbf{N} = (\mathcal{J}_i^\mathbf{N})^*( \mathbb{1}_\mathbf{N}) = \Tr_\mathbf{S} \left[(\sigma_\mathbf{S}^0 \otimes \mathbb{1}_\mathbf{N})U_\text{w}^\dagger(\Pi_i^\mathbf{S} \otimes \mathbb{1}_\mathbf{N})U_\text{w}\right].
\end{equation}
The outcome probabilities are then given by
\begin{equation}
p(i|\rho_\mathbf{N}) =\operatorname{Tr}\left(\rho_\mathbf{N} E_i^\mathbf{N}\right) 
= \Tr \mathcal{J}_i^\mathbf{N}(\rho_\mathbf{N}),
\end{equation}
and the updated state after the observer obtaining $i$ is then (as we will derive in par.~\ref{par:state_update} below)
\begin{equation}
\rho_{\mathbf{N}|i}' = \frac{\mathcal{J}_i^\mathbf{N}(\rho_\mathbf{N})}{\Tr \mathcal{J}_i^\mathbf{N}(\rho_\mathbf{N})}. \label{eq:updated_state_writing}
\end{equation}

While \cref{eq:ready_sector_effects} ensures that the induced POVM is independent of the degrees of freedom of the observer's memory within the ready sector, it does not imply such independence for the instrument.
Independence for the instrument can be obtained by requiring that
\begin{align}
&(\Pi_0^\mathbf{S}\otimes \mathbb{1}_\mathbf{N})
U_\text{w}^\dagger(\Pi_i^\mathbf{S}\otimes A)U_\text{w}
(\Pi_0^\mathbf{S}\otimes \mathbb{1}_\mathbf{N}) =
\Pi_0^\mathbf{S}\otimes\mathcal{J}_i^*(A)
\label{eq:instrument_ready_sector}
\end{align}
for all operators $A$ on $\mathbf{N}$. 

\vspace{0.5cm}

\paragraph{States on an observer's knowledge algebra.} Before considering states from writing operations, we show how a state on an observer's knowledge algebra of their memory is equivalent to a probability distribution.
We have seen that pulling back the facts an observer can store in their memory determined by their knowledge decomposition gives POVMs on the systems whose information they can read and write into their memory. 
Following algebraic quantum theory, we can try to define a state on an algebra $\mathbf{A}$ as a normalized positive linear functional $\omega: \mathbf{A} \rightarrow \mathbb{C}$, i.e., with $\omega(\mathbb{1})=1$ and $\omega\left(A^{\dagger} A\right) \geq 0 $.
On $\mathbf{S}$, we have the knowledge algebra $\mathcal A^{\mathrm{know}}_{\mathbf S}$, spanned by the set of commuting `knowledge' projectors $\{ \Pi_i^\mathbf{S}\}$. 
An element of this knowledge algebra can be written as $A = \sum_i a_i \Pi_i^\mathbf{S}$, so that a state is determined by \begin{equation} 
\omega(A) = \sum_i a_i \omega(\Pi_i^\mathbf{S}) = \sum_i a_i p_i. \end{equation} A state on $\mathcal A^{\mathrm{know}}_{\mathbf S}$ is thus determined by a probability distribution $p_i$, i.e., $p_i \geq 0$ and $\sum_i p_i = 1$, and can be represented by a non-unique density operator~\cite{Landsman2017,Busch2016}, see also par.~\ref{par:define_state_operationally} below. 
This provides an operational characterization of the observer's initial state restricted to their knowledge algebra. 
In particular, the observer's knowledge that their
memory is initialized in the ready sector
$\Pi_0^\mathbf{S}\mathcal{H}_\mathbf{S}$ corresponds to a state on their
knowledge algebra satisfying $\omega(\Pi_0^\mathbf{S})=1$.
This knowledge is sufficient to determine the induced
POVM whenever Eq.~\eqref{eq:ready_sector_effects}
is satisfied.

\vspace{0.5cm}

\paragraph{Density operators from writing operations.}  \label{par:density_operators}
When an observer wants to write information using a writing operation $U_x$ from a system $\mathbf{N}$ to their memory $\mathbf{S}$, an induced POVM $E_{i|x}^\mathbf{N}$ can be obtained as in \cref{eq:POVM_writing,eq:ready_sector_effects}. Let the observer now have many possible writing operations $x$ that induce POVMs $E_{i|x}^\mathbf{N}=\Phi_x^*(\Pi_i^\mathbf{S})$ on the system $\mathbf{N}$. We can then define the operator system
\begin{equation} \mathcal S_\mathbf{N}^{\rm obs}
:=
\operatorname{span}_{\mathbb C}
\{\mathbb{1}_\mathbf{N},E^\mathbf{N}_{a|x}\}_{a,x}
\end{equation} as the set of possible answers $a$ from questions $x$ an observer can ask about the system $\mathbf{N}$.
Again, we can follow the algebraic quantum theory route and define an observer-relative state on $\mathbf{N}$ as a positive normalized complex-linear functional on this operator system:
\begin{equation}
\omega_\mathbf{N}^{\rm obs}:
\mathcal S_\mathbf{N}^{\rm obs}\to\mathbb C,
\quad \text{with }
p(a|x)=\omega_\mathbf{N}^{\rm obs}(E^\mathbf{N}_{a|x}).
\end{equation}
If the observer can ask sufficiently many different questions $x$ (given by writing operations $U_\text{w}^{(x)}$) such that the operator system is complete in the sense that $\mathcal S_\mathbf{N}^{\rm obs} = \mathcal B(\mathcal H_\mathbf{N}),$
then every such state $\omega_\mathbf{N}^{\rm obs}$ is represented \textit{uniquely} by a density operator~\cite{Landsman2017}:
\begin{equation}
\omega_\mathbf{N}^{\rm obs}(A)=\operatorname{Tr}[\rho_\mathbf{N} A].
\end{equation}
If \(\mathcal S_\mathbf{N}^{\rm obs}\) is not informationally complete and smaller than $\mathcal{B}(\mathcal{H}_\mathbf{N})$, the density-operator representation of the observer's state is generally nonunique, with density
operators representing the same functional on $\mathcal{S}_\mathbf{N}^{\mathrm{obs}}$ being operationally equivalent for the observer~\cite{Busch2016}.

Thus, we can say that the knowledge decomposition determines what a state means operationally for the observer. Note that an observer's question repertoire $\mathcal S_\mathbf{N}^{\rm obs}$ can be informationally complete through several questions with different effects, but it can also occur if the observer has one question with sufficiently many different effects.

\vspace{0.5cm}

\paragraph{Defining a state operationally: why is a state a positive, normalized linear functional?} \label{par:define_state_operationally} In the previous paragraphs, we have followed the algebraic quantum theory route and taken a state to be a positive linear functional on the algebra. Now let us try to define this more intuitively, following operational approaches to probabilistic
theories~\cite{barrett2007information,hardy2001quantumtheoryreasonableaxioms,Pl_vala_2023}. Let $P$ be a preparation procedure about which Alice can learn by writing into her memory $\mathbf{S}$, with writing operations labeled by $x$ with outcome $a$, obtaining empirical probabilities $p(a|x,P)$. We define an equivalence class of preparations $P$ for a system $\mathbf{N}$ as those operationally indistinguishable for Alice, i.e. $P \sim P'$ iff $p(a|x,P)=p(a|x,P')$ for all $a,x$~\cite{barrett2007information,hardy2001quantumtheoryreasonableaxioms,Pl_vala_2023,spekkens2005contextuality}. 
We define the state associated with preparation $P$ as determining all probabilities of outcomes $a$ about enquiries $x$: \begin{equation} \omega_P(E^\mathbf{N}_{a|x}) = p(a|x,P). \end{equation} 
Note that this definition actually requires that two POVM elements that are the same are operationally equivalent, i.e., $p(a'|x',P)=p(a|x,P)$ for all preparations $P$ if $E_{a|x}=E_{a'|x'}$. 
As discussed in \Cref{remark:reliable_measurements}, we take this to be part of what makes up a good measurement interaction.
Now suppose two knowledge sectors in Alice's memory with outcomes $a,b$ are joined as `$a$ or $b$', giving POVM element $
E_{a \lor b|x}=E_{a|x}+E_{b|x}$ by inserting $\Pi_{a|x}+\Pi_{b|x}$ in \cref{eq:POVM_writing}. With $a,b$ being mutually exclusive probability events, we get \begin{equation} \label{eq:state_def_POVMs_sum}
\begin{split}
    \omega_P(E_{a \lor b|x}) &= 
p(\, a \lor b|x,P)
=
p(a|x,P)+p(b|x,P) \\ &= \omega_P(E_{a|x})+\omega_P(E_{b|x}).
\end{split}
\end{equation} Now suppose Alice classically randomizes in that with probability $\lambda$ she performs a test involving the effect $E_{a|x}$, giving effect $\lambda E_{a|x}$, and with probability $1-\lambda$ she performs a test involving the effect $E_{b|x'}$, giving the effect $(1-\lambda)E_{b|x'}$. Then we have \begin{equation}
p(\lambda E_{a|x}+(1-\lambda) E_{b|x'}|P)=\lambda p(E_{a|x}|P)+(1-\lambda) p(E_{b|x'}|P),    
\end{equation}
and thus that $\omega_P(\lambda E_{a|x} + (1-\lambda) E_{b|x'})=\lambda\omega_P(E_{a|x})+(1-\lambda) \omega_P(E_{b|x'})$ for $0\leq\lambda\leq 1$.
Coarse-graining and probabilistically mixing outcomes on Alice's records in her memory (assuming she can perform these operations)  thus give an affine functional on the convex hull of the implementable effects on $\mathbf{N}$. Including the impossible outcome, represented by
$0_\mathbf{N}$ with $\omega_P(0_\mathbf{N})=0$, this affine functional admits a unique real-linear extension to their $\mathbb{R}$-linear span, similar to Gleason-type derivations of
the Born rule~\cite{busch2003quantum,Caves_2004}. We thus assume that observers can implement classical mixtures of the relevant effects and that operational equivalences also apply to the resulting procedures.

The state must moreover be positive and normalized. 
Normalization follows from the certain outcome, $\omega_P( \mathbb{1}_\mathbf{N})=1$. 
Positivity follows from the nonnegativity of empirical probabilities if Alice can implement all effects $0\leq E\leq  \mathbb{1}_\mathbf{N}$, since every nonzero positive operator is proportional to such an effect. 
If Alice has a smaller repertoire of operations and she cannot implement all such effects, we impose positivity on the entire positive cone of $\mathcal{S}_\mathbf{N}^{\mathrm{obs}}$ as an additional consistency requirement, motivated by requiring that her probability assignments admit a consistent extension to those of a hypothetical observer who can implement all effects.
Extending from POVM effects to the $\mathbb{C}$-linear span by taking a canonical complexification of the unique real-linear extension then results in the state as a $\mathbb{C}$-linear, positive, normalized functional on $\mathcal{S}_\mathbf{N}^\mathrm{obs}$ associated with preparation $P$.


\vspace{0.5cm}

\paragraph{The state-update rule.} \label{par:state_update} This may also give an interesting viewpoint on the state-update rule. Suppose an observer Alice is given a preparation $P$ (or performs it herself) for a system $\mathbf{N}$, and next interacts with $\mathbf{N}$, gaining information about it by writing into her memory through the operation $U_x$, obtaining outcome $a$. We can see this as a new preparation $P_{a|x}$, with now updated operational probabilities $p(a'|x',P_{a|x})$, defining a state $\omega_{P_{a|x}}$ through \begin{equation}
    \omega_{P_{a|x}}(E_{a'|x'}) = p(a'|x',P_{a|x}),
\end{equation} which gives again a density operator $\rho_{a|x}$ (a unique one if the observer's operator system $\mathcal S_\mathbf{N}^{\rm obs}$ is informationally complete) through \begin{equation}
    \omega_{P_{a|x}}(E_{a'|x'}) = \operatorname{Tr}[ \rho_{a|x} E_{a'|x'}].
\end{equation} Let $\rho$ be the initial density operator associated with preparation $P$: \begin{equation}
    p(a|x,P) = \operatorname{Tr}[ \rho E_{a|x}] = \omega_P(E_{a|x}),
\end{equation} and we denote the unitary writing information into Alice's memory by $U_x$. (We assume for now that the observer's operator system  $\mathcal S_\mathbf{N}^{\rm obs}$ is informationally complete so that this density operator $\rho$ is uniquely determined.) Then for a subsequent writing operation $U_{x'}$, we have \begin{equation}
    p(a'|x',a,x,P) = \operatorname{Tr} [ \rho_{a|x} E_{a'|x'}]
\end{equation} 
As we will prove now, this state $\rho_{a|x}$ can be obtained from the initial state $\rho$ on $\mathbf{N}$ through the usual state-update rule.

We first consider the joint effect $E_{a',a|x',x}$, given by composing the writing operations $U_x$ and $U_{x'}$, 
assuming initialization of the observer's memory in the state $\sigma^0_{\mathbf{S}}$, uncorrelated with $\mathbf{N}$:
\begin{equation} \begin{split}
    E_{a',a|x',x} & \\  = \operatorname{Tr}_\mathbf{S} & \bigg[ (\sigma_\mathbf{S}^0 \otimes \mathbb{1}_\mathbf{N})(U_{x'} U_x)^\dagger(\Pi_{a',a|x',x}^\mathbf{S} \otimes \mathbb{1}_\mathbf{N})(U_{x'} U_x) \bigg].
\end{split} \end{equation} As the outcomes $a,a'$ must be jointly storable, we have $\Pi_{a',a|x',x}^\mathbf{S}=\Pi^\mathbf{S}_{a|x} \Pi^\mathbf{S}_{a'|x'}$.\footnote{A less general treatment could instead assume that these records are in fact stored on separate tensor factors of $\mathbf{S}$, i.e., $\Pi_{a',a|x',x}=\Pi_{a|x} \otimes \Pi_{a'|x'}$ on $\mathcal{H}_\mathbf{S} = \mathcal{H}_\mathbf{S_1} \otimes \mathcal{H}_\mathbf{S_2}$, while the writing unitaries $U_x,U_{x'}$ leave the appropriate records of the other measurement untouched.} For ease of notation, we write $P_a = \Pi_{a|x}^\mathbf{S}, Q_{a'} = \Pi_{a'|x'}^\mathbf{S}$ for the projectors corresponding to the outcome records of the first and second measurement.
We assume that \begin{equation} \label{eq:condition_state_update}
\left[P_{a}, Q_{a'}\right]=0, \quad\left[P_a, R\right]=0 , \quad \sigma_\mathbf{S}^0 = R \sigma_\mathbf{S}^0 R,
\end{equation} where $R$ is the projector onto the ready sector for the second measurement. The first equality actually holds by our commutative knowledge algebra (meaning the records corresponding to $P_a,Q_{a'}$ can be stored jointly), and the second equality expresses that the memory being ready for the second measurement is compatible with the memory storing outcome $a$ of the first measurement already.
Additionally, we assume that $[U_x,R]=0, [U_{x'},P_a]=0$, meaning the first measurement preserves the ready sector for the second measurement and the second measurement leaves the outcome record $a$ of the first measurement untouched.

We have already defined the initial state and obtained a density matrix $\rho$ on $\mathbf{N}$ for it, with probabilities given by the Born rule: \begin{equation} \label{eq:state_update_proof_rho_Born}
    p(a',a|x',x) = \operatorname{Tr}[\rho E_{a',a|x',x}].
\end{equation}
If the observer has obtained outcome $a$, their memory is now in the sector $P_a \mathcal{H}_\mathbf{S}$, so that the POVM element for $a'|x'$ is given by \begin{equation}
\begin{split}
    E_{a'|x'} &= \operatorname{Tr}_\mathbf{S} \big[ (\sigma_\mathbf{S}^R \otimes \mathbb{1}_\mathbf{N}) U_{x'}^\dagger ( Q_{a'} \otimes \mathbb{1}_\mathbf{N}) U_{x'}  \big],   
\end{split}
\end{equation} where $\sigma_\mathbf{S}^R$ is a density operator on
$\mathcal{H}_\mathbf{S}$ satisfying $R\sigma_\mathbf{S}^R R=\sigma_\mathbf{S}^R$.
We now impose a condition ensuring that the resulting effects are independent of this choice. 
Namely, we need that for all \(a,a'\),
\begin{equation} \label{eq:condition-state_update-rule}
(P_a R\otimes\mathbb{1}_\mathbf{N})
U_{x'}^\dagger(Q_{a'}\otimes\mathbb{1}_\mathbf{N})U_{x'}
(P_a R\otimes\mathbb{1}_\mathbf{N})
=
P_a R\otimes E_{a'|x'},
\end{equation} so that within each joint sector where Alice retains the first outcome and is ready to write the second one, the second measurement gives the same effects on $\mathbf{N}$.\footnote{This condition is satisfied, for instance, when the two outcome records are stored on distinct tensor factors of the memory initialized in a product state, and each writing operation acts only on the measured system and its respective memory factor.}
Now using this definition for the POVM $E_{a'|x'}$ 
we obtain the usual state-update rule after doing some manipulations on \cref{eq:state_update_proof_rho_Born}: 
\begin{equation} \label{eq:state_update_proof_Born_2}
    \begin{split}
        &p(a',a|x',x, P) = \operatorname{Tr}_\mathbf{N}[\rho E_{a',a|x',x}] \\ &= \operatorname{Tr}_\mathbf{N}\bigg[\rho  \operatorname{Tr}_\mathbf{S} \big[ (\sigma_\mathbf{S}^0 \otimes \mathbb{1}_\mathbf{N})(U_{x'} U_x)^\dagger(Q_{a'} P_a \otimes \mathbb{1}_\mathbf{N})(U_{x'} U_x) \big] \bigg] \\ 
        &= \operatorname{Tr}_\mathbf{NS} \bigg[ \rho \, R \sigma_\mathbf{S}^0 R \, U_x^\dagger P_a (U_{x'}^\dagger Q_{a'} U_{x'}) P_a U_x  \bigg] \\ 
        &= \operatorname{Tr}_\mathbf{NS} \bigg[ \rho \,  \sigma_\mathbf{S}^0 R \, U_x^\dagger P_a (U_{x'}^\dagger Q_{a'} U_{x'}) P_a U_x R  \bigg] \\ 
        &= \operatorname{Tr}_\mathbf{NS} \bigg[ \rho \,  \sigma_\mathbf{S}^0  \, U_x^\dagger P_a R (U_{x'}^\dagger Q_{a'} U_{x'})  P_a R U_x  \bigg] \\ 
         &= \operatorname{Tr}_\mathbf{NS} \bigg[ \rho \,  \sigma_\mathbf{S}^0  \, U_x^\dagger (P_a R \otimes E_{a'|x'}) U_x  \bigg] \\ 
          &= \operatorname{Tr}_\mathbf{NS} \bigg[ \rho \,  R \sigma_\mathbf{S}^0 R \, U_x^\dagger (P_a \otimes E_{a'|x'}) U_x  \bigg] \\ 
           &= \operatorname{Tr}_\mathbf{NS} \bigg[ \rho \,   \sigma_\mathbf{S}^0  \, U_x^\dagger (P_a \otimes E_{a'|x'}) U_x  \bigg] \\ 
           &=  \operatorname{Tr}_\mathbf{N} \bigg[ \rho \,  \operatorname{Tr}_\mathbf{S}[ \sigma_\mathbf{S}^0  \, U_x^\dagger (P_a \otimes E_{a'|x'}) U_x ] \bigg] \\ 
       &= \operatorname{Tr}_\mathbf{N} \bigg[\rho \mathcal J_{a|x}^*( E_{a'|x'} )\bigg]  \\ &= \operatorname{Tr}_\mathbf{N} \bigg[\mathcal J_{a|x}(\rho) E_{a'|x'} \bigg] = \operatorname{Tr}_\mathbf{N} \bigg[\rho_{a|x} E_{a'|x'} \bigg] p(a|x,P)
    \end{split}
\end{equation} with the instrument $\mathcal J_{a|x}$ on $\mathbf{N}$ given by \begin{equation}
    \mathcal J_{a|x}(\rho_\mathbf{N}) =
 \operatorname{Tr}_\mathbf{S}\left[ (P_a \otimes \mathbb{1}_\mathbf{N}) U_x(\sigma_\mathbf{S}^0\otimes\rho_\mathbf{N})U_x^\dagger (P_a\otimes\mathbb{1}_\mathbf{N}) \right].
\end{equation} 
(If the writing operation $U_x$ satisfies the condition
of \cref{eq:instrument_ready_sector}, this instrument is independent of the
choice of $\sigma_\mathbf{S}^0$ within the initial ready sector.)
The updated state $\rho_{a|x}$ is thus indeed given by the state-update rule~\cite{Davies:1970cf,ozawa1984measuring}: \begin{equation}
    \label{eq:state_update_rule_final}
    \rho_{a|x} = \frac{\mathcal{J}_{a|x}(\rho)}{\Tr \mathcal{J}_{a|x}(\rho)},
\end{equation} with 
\begin{equation}
\begin{aligned}
p(a',a|x',x,P)
&=p(a'|x',a,x,P)p(a|x,P)\\
&=\operatorname{Tr}[\rho_{a|x}E_{a'|x'}]
p(a|x,P).
\end{aligned}
\end{equation}
(In \cref{eq:state_update_proof_Born_2} we have omitted tensor padding with the identity at certain points for notational ease, and in going from the second to the third line we used the assumption that $U_{x'}$ does not disturb the observer's record of $a$, i.e. $[U_{x'}, P_a ] = 0$.)
Note that from the second-to-last line of \cref{eq:state_update_proof_Born_2}, we can implement a state-update rule as well by updating the subsequent POVMs instead of the initial state.

Under the above assumptions, we thus recover the state-update rule from the observer updating their knowledge in their memory, with the instrument determined by the physical writing interaction. This might have important implications for the measurement problem, as we discuss in \Cref{sec:measurement_problem}. The state-update rule is thus an observer-dependent rule from this viewpoint.

\vspace{0.5cm}

Below in \Cref{sec:measurements} we will reconsider measurements performed by the observer, where writing operations will be essential by providing the possibility for the observer to write the outcome of the measurement into the observer's memory $\mathbf{S}$, or even the writing operation itself can be seen as a measurement by the observer.  
As mentioned above in \Cref{remark:successful_reading_ready}, for successful writing, the memory $\mathbf{S}$ (or at least a part of it) must be appropriately initialized into a ready state or sector; we discuss this more in \Cref{sec:prep_preset_initial_states}.

\subsection{Meaning of knowledge operators, semantics and reference structures} \label{sec:meaning_and_semantics}

 In \Cref{sec:observer_reading} we have seen how reading operations of an observer Alice, reading her memory $\mathbf{S}$, impose a commutative structure of facts determined by knowledge projectors $\Pi_a$ on that memory by the requirements that (i) the reading operation makes a knowledge operator from $\mathbf{S}$ accessible to the system to which Alice reads that information while (ii) not losing that knowledge in her memory. 
 We could thus say that `facts' for the observer are encoded in these knowledge projectors $\Pi_a$ of this commutative algebra. 
But how exactly does Alice interpret that knowledge in her memory?

\vspace{0.5cm}

\paragraph{What is the meaning of Alice's memory being in $\Pi_a^\mathbf{S}$ vs. $\Pi_{a'}^\mathbf{S}$ for herself?} 
If Alice's internal structure cannot distinguish between $a$ and $a'$ in the sense that there is an unbroken symmetry that relates the two, then Alice reading $a$ versus $a'$ would not have any meaning for her. 
Therefore, there needs to be something in Alice's internal structure that breaks this symmetry to give meaning to her reading $a$ versus $a'$, serving as a reference structure. 
One way to define a particular observer (`this is Alice') is by their history, as we will argue in \Cref{sec:remarks_questions_observers}.
This allows us to look for the semantic meaning of $a$ versus $a'$ for Alice through her history, her stored programs, and potentially, her learned dynamics if she has a form of learning. 

If Alice learns something about the world or another system, she has done so through writing in her memory $\mathbf{S}$. As we have seen in \Cref{sec:writing}, this induces a POVM through the pullback $\Phi_x^*(\Pi_a^\mathbf{S}) =: E_{a|x}$, i.e., pulling back the knowledge projectors $\Pi_a$ on Alice's memory to the system of interest from which she read information through writing operation labeled by $x$ here. 
This is a first minimal instance of giving meaning to Alice's $a$ versus $a'$.

For example, suppose Alice measures the color of a box, with $a$ denoting blue and $a'$ red\footnote{One might need a (quantum) reference frame to define this color, in which case this color is a relational notion, see also \Cref{sec:QRFs}.}. The POVM can give a color, but still involves the `box', which Alice has identified earlier. 
Let us say $\mathcal{J}_\beta$ was the instrument that Alice used to identify the box $\beta$, then the meaning of $a$ versus $a'$ is that the box $\beta$ has color blue or red, identified by the POVM $F_a$, with the box having meaning through $\mathcal{J}_\beta$; composing both gives the meaning of the box and color, through $\mathcal{J}_\beta^* (F_a)$ with combined probability \begin{equation}
    p(\beta, \text { blue } \mid \rho)=\operatorname{Tr}\left[F_{\text {blue }} \mathcal{J}_\beta(\rho)\right] .
\end{equation} Moreover, Alice's memory and dynamics can be such that `blue' and `red' relate to her past experiences, breaking the symmetry again. 
However, were we to swap every instance of blue and red in her experiences and the world, then blue vs. red is a symmetry again.

An observer's history, reference systems and repertoire of available operations may therefore all contribute to the interpretation of their memory records.
Our identification of the knowledge algebra should consequently be viewed as identifying a physical structure for encoding and reusing facts, rather than as providing a complete account of their semantics. 
We leave such an account for future work.

\section{Challenging the memory retaining structure of our observer} \label{sec:challenging}

The main idea behind our model of an ideal observer was that an observer needs a memory, a quantum system, with the ability to (i) read information from the memory and be able to (ii) later (perfectly) read that information again from the memory, leading to a commutative algebra of knowledge operators on the memory. Moreover, we considered the observer gaining information about the environment through writing operations.

However, we can question this organizational structure of our observer. Particularly, we can question the necessity of requirement (ii) that, after reading information from the memory, this information must remain potentially accessible in the memory for future readings.
Is such requirement, and the resulting commutative structure of `knowledge operators' on the observer's memory of \Cref{sec:general_def_observer}, really necessary for a system to qualify as an observer's memory? 
In this section, we will reconsider our notion of an observer from the viewpoint of this question. 

\vspace{0.5cm}

First, in \Cref{sec:arguments_for_ii} we provide potential arguments in favor of requirement (ii) for ideal observers, or at least certain `sophisticated' ideal observers. In particular, we consider the possibility of an observer deriving logical consequences without resource constraints, which can also be interpreted as defining a `fact'. An observer having such capability will satisfy requirement (ii) regarding these facts. Next, we probe the question of consciousness for an observer, and provide arguments for why for certain operations a conscious observer seems to satisfy requirement (ii) (or a similar requirement for isometries leading to commutativity) for facts or more generally information they are conscious of. We do not claim to fully close all loopholes in these arguments for (ii) regarding consciousness, and it may well be the case that our treatment of consciousness is too restrictive in the sense that (ii) need not be satisfied for it. Further work and discussion may bring further clarification. 

\vspace{0.5cm}

Next, in \Cref{sec:candidate_observers} we analyze a few known examples of (quantum) candidate-observers that do not satisfy requirement (ii) for all the information that they process, and investigate what limitations such candidate-observers have. 
We will consider quantum predictive models~\cite{Gu_2012}, which give quantum advantage over classical predictive models, the advantage being in potentially fewer entropy resources, and quantum adaptive agents~\cite{elliot2022quantum}, which can have external stimuli as well. If such systems fail to meet requirement (ii), can they still qualify as an observer?  We note that often, these candidate-observers still rely on some classical commutative structures (as arises also from (ii)). But for candidate-observers not satisfying this requirement (ii) and not relying on commutative structures, information used for reasoning seems more of a resource than a fact. How do these observers perceive the outside world?

Namely, if our definition of an (ideal) observer is too narrow, and requirement (ii), or more essentially, a commutative substructure of facts, is not necessary for an observer, there is no immediate decomposition into knowledge projectors, and thus `writing' information from a system to the memory does not naturally give a POVM as in \Cref{sec:writing}. (The operational emergence or use of POVMs, measurement outcomes and states from the observer's own perspective would therefore require a different justification.) 
Recall that we have also defined states there through probabilities from recorded outcomes using these knowledge projectors. 
Can we still talk about the analogue of a measurement and knowing, learning or gaining information obtained from another system? 
(These questions relate to relational QM~\cite{rovelli1996relational}, where correlations could be considered (pre-)knowledge of one system `knowing' about another system, see also \Cref{sec:comparison_literature}.) In other words, how would it be to be such a system without requirement (ii), interacting with the world? Could such a system qualify as an observer while not satisfying (ii), and if so, can we get into the `head' of such an observer and understand how they would view the outside world?


\subsection{Arguments for requirement (ii) of re-reading memory information}
\label{sec:arguments_for_ii}

\paragraph{Probing (logical) consequences of a fact.} Suppose an observer gains information, we denote abstractly by $p$, for instance about an outside system, possibly quantum information a priori. Now suppose the observer wants to draw a logical consequence of this piece of information $p$, denoted by $p \Rightarrow q$. (In fact, this presupposes the observer can use certain laws and a type of logic to draw consequences, possibly encoded in their dynamics, which may already require (ii).) 
Now there could be many more logical consequences, $p \Rightarrow r$, for instance. 
(We do not assume that an observer knows all logical consequences of what they know.  Such deductive closure, as assumed in standard epistemic logics, leads to the problem of logical omniscience, addressed, for instance, by logics that account for the limited reasoning capabilities and resource constraints of actual agents~\cite{fagin_halpern_1988,alechina_logan_whitsey_2004}.)
It is then not necessarily true that from $p$ the observer can compute both consequences $q$ and $r$; for this, they would have to re-use $p$ (in parallel or sequentially), in general. 
In the case of sequential re-use, $p$ must be left available after its use for the computation $p \Rightarrow q$ and thus (ii) is satisfied (giving a commutative structure as we saw). In the parallel case $p$ is broadcast when assuming each of the two parallel computations has independently and faithfully recoverable access to the original information $p$, such that no-broadcasting already gives the commutative structure.
Therefore, if the observer wants to draw many conclusions from $p$, they might have to be able to re-use $p$ many times, giving the commutative structure that (ii) leads to.

In standard classical and intuitionistic logic, such re-use of a hypothesis $p$ is always allowed, through the structural rule of contraction~\cite{gentzen_1935,girard_1987}:
\begin{equation} \displaystyle\frac{\Gamma,p,p\vdash q}{\Gamma,p\vdash q}. \end{equation}

A logical framework without this contraction rule is that of linear logic~\cite{selinger_valiron_2006,girard_1987}, in which propositions available to an agent are treated as resources that cannot in general be freely duplicated or discarded;
the requirement that $p$ can be re-used (indefinitely) is denoted using the exponential (or `of course') modality $!p$ there. 
For instance, it could occur that\footnote{Having resources $p$ and $p'$ is denoted by $p \otimes p'$}
\begin{equation}
 p,\quad
p\multimap q,\quad
p\multimap r
\nvdash q\otimes r,
\end{equation}
whereas \begin{equation}
p\otimes p,\quad
p\multimap q,\quad
p\multimap r
\vdash q\otimes r.
\end{equation} Here $\multimap$ is the linear implication, the linear-logic counterpart of the standard $\Rightarrow$ or $\rightarrow$.
Therefore, it seems tempting to identify the facts that an observer holds as those for which they can derive many logical consequences, namely those pieces of information that are available to the observer as reusable resources, analogous to the exponential modality \(!p\) of linear logic.
In intuitionistic linear logic with exponentials, formulas of the form $!p$ can be re-used: contraction gives $!p\vdash {!p}\otimes {!p}$, and dereliction gives $!p\vdash p$, which together give \begin{equation}
!p\vdash p \otimes p\, .
\end{equation}  Categorically, contraction on
resources is represented by a comultiplication
~\cite{benton_1995}
\begin{equation} \label{eq:contraction!}
d_p:!p\longrightarrow !p\otimes !p \,.
\end{equation} 
In categorical quantum mechanics~\cite{coecke_pavlovic_vicary_2013,abramsky_nocloning_2009,coecke_kissinger_2017,abramsky2009categorical}, an analogous comultiplication describes the copying of information encoded in a chosen classical structure.

These arguments for re-use concern exact re-use (for an idealized observer), which is of interest for our idealized observer. 
As throughout this work, approximations could be investigated through defining approximate (potential) accessibility and recovery; we leave this for future work.

\vspace{0.5cm}

A motivation for $p$ to remain potentially accessible by reading operations and the resulting commutative structure of requirements (i) and (ii), in addition to deriving multiple logical consequences (potentially in parallel through broadcasting), is open-ended re-use of $p$.
Later questions to or later required actions of the candidate-observer might require the observer to re-use $p$ later, without currently knowing which questions they will be asked. 
For instance, an example of such re-use could be re-using a (physical) law. Suppose an observer learned a law, then presumably instead of re-discovering it each time before use (for instance in mental simulations), it could be more efficient to keep the information about the law potentially accessible, potentially encoded in systems governing their dynamics.

Moreover, requirement (ii) may also appear from the observer's need to retain certain `contextual' information for interpreting information the observer obtained.  
As discussed in \Cref{sec:meaning_and_semantics}, there could be several possible writing operations, labeled by $x$, through which the observer obtained information. Interpreting a memory operator $M$ can depend on the writing operation $x$, as expressed, at least partially, by the pullback $\Phi^*_x(M)$.
For instance, an observer might remember the outcome of a spin measurement, but to interpret that outcome they might need which spin system was measured along which axis; such contextual information should thus remain potentially accessible for such subsequent interpretations.

A related motivation arises from an observer's capacity for counterfactual reasoning. 
An observer may wish to use information $p$ about the world to explore the consequences of several hypothetical actions or scenarios, and subsequently compare these consequences. 
Moreover, it could occur that the set of scenarios that the observer may wish to investigate is not specified when the observer first acquires or uses the information. 
For a sufficiently rich repertoire of enquiries, this may effectively require faithful recoverability of the original information that requirement (ii) gives.

\vspace{0.5cm}

\paragraph{Self-awareness.} 
We can also relate the resource-sensitivity of linear logic regarding quantum information to epistemic logic~\cite{fagin2004reasoning,blackburn2001modal}, which captures what an observer knows. In particular, we can motivate requirement (ii) from self-awareness or self-consciousness of an observer. Namely, let us consider an observer Alice and introduce an epistemic modality \(K\), where  \(K p\) means `Alice knows $p$'. In epistemic logic, one often imposes factivity and positive introspection \(Kp\Rightarrow KKp\) (or bounded form thereof~\cite{solaki2025logic})~\cite{fagin2004reasoning,blackburn2001modal}. We could introduce an epistemic modality $K$ in linear logic with resource-sensitive analogue of factivity $ Kp\vdash p$.
Now suppose our observer Alice has a notion of self and self-awareness, and we could then require that $Kp$, `Alice knows $p$', gives $KKp$ (positive introspection) that Alice also knows that she knows $p$ while she keeps on knowing $p$. Together with factivity, this gives \begin{equation}
    Kp \vdash Kp \otimes KKp \vdash Kp \otimes Kp,
\end{equation} and thus such information $Kp$ cannot be just any information in linear logic, it should be copiable, similarly to the modality $!$ and to the reusable information satisfying requirement (ii) in Alice's memory.
This argument thus does not derive reusability from positive introspection alone, but relates reusability to a particular form of self-awareness in which the observer retains their knowledge while reflecting upon it.
In particular, it does not rule out weaker forms of introspection for candidate-observers failing requirement (ii), who might consume the original epistemic resource upon positive introspection.

Epistemic logic has also been used to investigate Wigner's friend paradoxes~\cite{nurgalieva2018inadequacy,vilasini2019multi,montanhano2023contextuality,baltag2023logic}, but, to our knowledge, not in
conjunction with the resource sensitivity of linear
logic.
In fact, simply by the intuitive meaning of the possibility to `ask' an observer for their outcome, as is implicitly assumed in (extended) Wigner's friend paradoxes~\cite{brukner2017quantum,frauchiger2018quantum,bong2020strong,cavalcanti2021implications,haddara2022possibilistic,guerin2020no,utreras2023allowing,haddara2024local,szangolies2023quantum,walleghem_refined_2024,walleghem2023extended,walleghem2024connecting,walleghem2025extendedwignersfriendnogo,vilasini2019multi,vilasini2022general,ormrod2023theories,leegwater2022greenberger,schmid2023review,brukner2018no,ormrod2022no,nurgalieva2018inadequacy,montanhano2023contextuality,zukowski2021physics,ying2023relating,walleghem2025wignersfriendsblackhole,wiseman2022thoughtful}, one could argue a form of (ii) is already assumed: one can ask an observer Alice for her outcome while at the same time it is understood that Alice remains aware of that information (see also \Cref{sec:asking}). 
This implicit assumption in Wigner's paradoxes thus yields our notion of an observer with commutative structure on their memory when implemented in quantum theory. 
We refer to \Cref{sec:measurement_problem} for an analysis of Wigner's friend paradoxes and the measurement problem.

Resource-sensitive extensions of epistemic logic, including extensions based on linear logic, have been considered in Refs.~\cite{marion2004reasoning,galmiche2019substructural}, while epistemic logic has also been studied in the context of quantum information and quantum observers~\cite{dhondt2005reasoning,baltag2022reasoning,baltag2023logic}.
Here, we use these ideas to provide a further motivation for requirement (ii) from a certain notion of self-awareness of an observer.

\vspace{0.5cm}

\paragraph{Re-use in reasoning and metareasoning.} \label{par:reuse_metalogic}
A further motivation for information for which an observer satisfies requirement (ii) concerns the logical rules themselves according to which an observer can reason.
For instance, consider the inference rule
\[
\frac{\Gamma\vdash p\qquad\Delta\vdash q}
{\Gamma,\Delta\vdash p\otimes q},
\]
meaning that if \(\Gamma\vdash p\) is derivable and \(\Delta\vdash q\) is derivable, then \(\Gamma,\Delta\vdash p\otimes q\) is derivable.
Even in a resource-sensitive logic, it is typically taken for granted that such inference rules can be applied repeatedly. 
But what does the repeated application of such reasoning rules require of an observer implementing them physically?

Such reasoning rules could be encoded in the internal physical structure determining an observer's effective dynamics, without being explicitly represented in its memory; however, in that case, these rules must still remain represented in these internal systems that determine the observer's dynamics.
Moreover, the ability to access, reconsider, compare and modify its own reasoning processes may require explicit representations of the observer’s reasoning rules and derivations in their memory.
The ability to repeatedly access and use such representations provides a further motivation for requirement (ii).

Conversely, for candidate-observers not satisfying requirement (ii) for such information, even the internal representations of their inference rules may constitute consumable resources, for instance as a resource-sensitive (linear) metalogic.\footnote{While resource-sensitive metalanguages and metalogics have been investigated~\cite{cervesato2002linear,nigam2010framework}, the inference rules are typically still taken as reusable resources in these frameworks.}

\vspace{0.5cm}

\paragraph{Consciousness.} Suppose an observer holds a piece of (abstract, potentially quantum) information $p$ in their memory. When can they become `conscious' of this information? For this question, we briefly recall proposed definitions or characterizations of consciousness from literature, after which we provide an argument regarding the necessity of (ii).

Consciousness can, loosely, be characterized as being aware of something within oneself, or of states or objects in one's external environment~\cite{MerriamWebsterConsciousness}. 
Consciousness is often linked to some kind of ``selfhood'', such as the feeling of agency or a conscious system as a reasoning system that has certain beliefs, can make choices, and decides what to think about and what to do~\cite{kahneman2011thinking}. 
A standard concept capturing some part of consciousness in the philosophy
of mind and cognitive science is that of access consciousness, according to which information is available and ready for use in reasoning, decision-making, verbal report, working memory, and guiding behavior~\cite{Block1995}.
Another type of consciousness, often contrasted with access consciousness, is phenomenal consciousness, capturing the subjective, qualitative ``what it is like'' to feel an experience~\cite{Nagel1974,Block1995}. 

\vspace{0.5cm}

Suppose that a candidate-observer system Alice interacts with the world, and decides to alter another external physical system, for instance by turning a door knob or by (coherently) rotating the spin of a particle through the application of a magnetic field. 
Technically, we can capture this as Alice making (potentially quantum) information denoted abstractly by $p$ accessible to the outside system. 
For Alice to be \emph{aware} or \emph{conscious} of this action of hers,  information about her action must also remain available within her internal systems (potentially including her memory and other internal information-processing systems) for interpreting that information, reasoning or reporting.
Such information processing may occur either simultaneously with or subsequent to her action on the external system.
As we will now make more precise, this view on consciousness or awareness of Alice about her action leads to a commutative structure of such information Alice is `conscious' or `aware' of, as follows from requirement (ii) alongside requirement (i).\footnote{So strictly speaking, this is not an argument for (ii), but for a similar requirement regarding isometries instead of unitaries, and leads to the commutative structure on the memory that is the central consequence of requirements (i) and (ii), and is what the results of this work rely on.}

\vspace{0.5cm}

Accessibility as previously defined in \Cref{sec:math_prelim} (following Ref.~\cite{ormrod2026decoherencestatecausalquantum}) is a state-independent notion of \emph{possible} information flow, and does not guarantee that the information is actually made accessible, which might necessitate certain initial conditions on the relevant systems. 
We therefore first extend our notion of accessibility from using unitaries to isometries as follows, using elements of Refs.~\cite{BenyKempfKribs2007a,BenyKempfKribs2007b}.

Consider a unitary interaction $U$ between the observer's memory $\mathbf{S}$ and additional systems initialized in some fixed ready state $|\eta_0\rangle$, giving the isometry
\begin{equation}
    V:\mathcal{H}_\mathbf{S}\longrightarrow
    \mathcal{H}_\mathbf{R}\otimes\mathcal{H}_\mathbf{N}\otimes\mathcal{H}_\mathbf{E},
    \qquad
    V|\psi\rangle=U(|\psi\rangle\otimes|\eta_0\rangle),
\end{equation}
where $\mathbf{R}$ denotes the retained internal systems of the observer (later we will take this to be system $\mathbf{S}$ again, but allow for sufficient generality now) and
$\mathbf{N}$ the outside system on which the observer acts. We have included an environment \(\mathbf E\) to allow for additional discarded degrees of freedom and for purifications of mixed ready states.

We will need the following Heisenberg-pullback channels:
\begin{align}
    \Phi_\mathbf{R}^*(B)
    &:=V^\dagger(B\otimes \mathbb{1}_\mathbf{NE})V,\\
    \Phi_\mathbf{N}^*(C)
    &:=V^\dagger( \mathbb{1}_\mathbf{R}\otimes C
                  \otimes \mathbb{1}_\mathbf{E})V,
\end{align}
for $B\in\mathbf{R}$ and $C\in\mathbf{N}$, respectively. Both maps are unital and completely positive (UCP).

\begin{definition}[Accessibility under fixed ready conditions] \label{def:access_isometry}
An operator $M\in\mathbf{S}$ is \emph{accessible} to $\mathbf{N}$ through the isometry $V$ if, for every $A\in\mathbf{S}$,
\begin{equation}
    [A,M]\neq 0
    \quad\Longrightarrow\quad
    \exists C\in\mathbf{N}:
    [A,\Phi_\mathbf{N}^*(C)]\neq 0.
\end{equation}
The set of such accessible operators is denoted by $\mathbf{S}_{\mathrm{acc}\,\mathbf{N}}^{V}$.
\end{definition}

An equivalent definition is to take
\begin{equation}
    \mathbf{S}_{\mathrm{acc}\,\mathbf{N}}^{V}
    =\big(\Phi_\mathbf{N}^*(\mathbf{N})\big)'',
    \label{eq:accessibility_isometry}
\end{equation}
with commutants taken within $\mathbf{S}$.
In particular, this is a von Neumann algebra, though not
necessarily a commutative one.
Note that this definition does not require that the information associated with an accessible operator can be faithfully recovered from $\mathbf{N}$; accessibility does not require that the statistics of an accessible observable $M$ on $\mathbf{S}$ can be reproduced by measuring $\mathbf{N}$ for every initial state of $\mathbf{S}$.

Having discussed the action on the outside system $\mathbf{N}$, we now consider the (stronger) requirement that the observer can faithfully recover information from their retained internal (memory) systems $\mathbf{R}$. This is the same notion of correctability from operator algebra quantum error
correction~\cite[Eq.~(4)]{BenyKempfKribs2007a}
\cite[Definition~8 and Eq.~(7)]{BenyKempfKribs2007b}.

\begin{definition}[Faithful recoverability] \label{def:faithful_recovery}
A unital von Neumann subalgebra
$\mathcal{A}\subseteq\mathbf{S}$ is \emph{faithfully recoverable} from $\mathbf{R}$ through $V$ if there exists a unital completely positive recovery map
\begin{equation}
    \mathcal{R}^*:\mathbf{S}\longrightarrow\mathbf{R}
\end{equation}
such that
\begin{equation}
    \Phi_\mathbf{R}^*\big(\mathcal{R}^*(M)\big)=M
    \qquad\forall M\in\mathcal{A}.
    \label{eq:faithful_recoverability}
\end{equation}
\end{definition}

Operationally, faithful recoverability thus means that the information associated with $\mathcal{A}$ can be recovered through a physically implementable channel (hence a unital completely positive recovery map) acting on the retained systems $\mathbf{R}$, independently of the initial state of $\mathbf{S}$. 
(For an observer Alice to actually be able to recover this information, Alice must thus have such operation among her available operations.)

The following result will give the desired commutativity structure on the observer's memory; it can be read as a consequence of the correctability
criterion of Refs.~\cite[Theorem~2]{BenyKempfKribs2007a}
and \cite[Theorem~9, Corollary~10 and Sec.~IV]
{BenyKempfKribs2007b}. 
For completeness, we provide a self-contained proof.

\begin{theorem}[External accessibility and faithful internal recovery] \label{th:commutativity_isometries}
Let
\begin{equation}
    V:\mathcal{H}_\mathbf{S}\longrightarrow
    \mathcal{H}_\mathbf{R}\otimes\mathcal{H}_\mathbf{N}\otimes\mathcal{H}_\mathbf{E}
\end{equation}
be an isometry and
$\mathcal{A}_{\mathrm{rec}}\subseteq\mathbf{S}$ a unital von Neumann algebra faithfully recoverable from $\mathbf{R}$ through $V$. Then we have that
\begin{equation}
    \mathcal{A}_{\mathrm{rec}}
    \subseteq
    \big(\mathbf{S}_{\mathrm{acc}\,\mathbf{N}}^{V}\big)',
    \label{eq:recoverability_commutant}
\end{equation} and thus the algebra
\begin{equation}
    \mathcal{A}_{\mathrm{action}}
    :=
    \mathcal{A}_{\mathrm{rec}}
    \cap\mathbf{S}_{\mathrm{acc}\,\mathbf{N}}^{V}
    \label{eq:action_information_algebra}
\end{equation}
is commutative.
\end{theorem}
\begin{proof}
    Take $M \in \mathcal{A}_{\mathrm{rec}}$ and $X \in \mathbf{S}_{\mathrm{acc}\,\mathbf{N}}^V$. Assume that $[M,X]\neq 0$. Then, as $X \in \mathbf{S}_{\mathrm{acc}\,\mathbf{N}}^V$ there exists a $C \in \mathbf{N}$ such that $[M,\Phi^*_\mathbf{N}(C)]\neq 0$. 
    Take now $M$ to be a projector $P$, from which the general result follows as $\mathcal{A}_\mathrm{rec}$ is spanned by projections. Let $\tilde{P} = \mathcal{R}^*(P) \in \mathbf{R}$. Then, as \(P\) is a projection and \(\tilde P\) an effect, from $P = \Phi_\mathbf{R}^*(\tilde{P})$ we get $(\tilde P\otimes\mathbb{1}_\mathbf{NE})V=VP.$
    We then obtain that \begin{equation}
        \begin{split}
            [P,\Phi^*_\mathbf{N}(C)] &= [P,V^\dagger C V] = V^\dagger [\tilde{P},C] V = 0,
        \end{split}
    \end{equation} and thus we obtain a contradiction, ending our proof. (We have omitted tensor padding here; for instance, we have denoted $\mathbb{1}_\mathbf{R} \otimes C \otimes \mathbb{1}_\mathbf{E}$ simply by $C$.)
\end{proof}

Note that Eq.~\eqref{eq:recoverability_commutant} is analogous to the characterization of potential accessibility for unitaries of \Cref{sec:math_prelim} and Ref.~\cite{ormrod2026decoherencestatecausalquantum}.

\vspace{0.5cm}

\Cref{th:commutativity_isometries} thus yields our desired result. Suppose an observer Alice performs an action on an external system $\mathbf{N}$, defined by making operators $M$ accessible from Alice's memory $\mathbf{S}$ to $\mathbf{N}$ through an isometry $V$. 
For Alice to be `aware' or `conscious' of this action defined by the accessible operators $\mathbf{S}_{\mathrm{acc}\,\mathbf{N}}^V$, we require that these operators are also faithfully recoverable from her internal systems $\mathbf{R}$ for reasoning, interpretation or reporting. 
We thus take `awareness' or `consciousness' in a functional sense close to access consciousness~\cite{Block1995}: the content must remain available in Alice's memory for reasoning, interpretation or report, formalized as faithful recoverability.
In other words, these operators must also be in $\mathcal{A}_\mathrm{rec}$, and thus the actions she is aware of are given by the commutative algebra $\mathcal{A}_\mathrm{action}=\mathcal{A}_\mathrm{rec}\cap \mathbf{S}_{\mathrm{acc}\,\mathbf{N}}^V$. This thus gives a commutative structure on her memory $\mathbf{S}$.

Note that we have not assumed exact broadcasting of information: our formulation required faithful recoverability only from the observer's retained memory, and accessibility to the outside system $\mathbf{N}$. 

\vspace{0.5cm}

Whereas we have considered a specific example of an observer Alice `aware' or `conscious' (in a sense close to access consciousness) about an action she performs on an outside system, we could investigate similar arguments for cases where Alice is conscious of certain information she holds or certain sensations she feels as in phenomenal consciousness~\cite{Block1995}. 
We leave this for future work; in case information must be made accessible to one processor while remaining faithfully recoverable from other internal systems, the above argument can be used.

\vspace{0.5cm}

Prominent neuroscientific work regarding the workings of human consciousness is in line with our arguments of several `uses' of information and requirement (ii); in the global workspace theory, conscious access is identified with global availability, or global ``broadcasting'' (understood functionally as information availability rather than its technical quantum information definition) of information to processors such as reasoning, report, memory and motor control~\cite{SethBayne2022,Baars1988,DehaeneKerszbergChangeux1998,DehaeneNaccache2001,DehaeneChangeux2011,Mashour2020}. 
Global broadcasting has also been proposed as an indicator of consciousness in artificially intelligent systems~\cite{DehaeneLauKouider2017,Butlin2023}. 
(We should note that our requirement relies on a form of broadcasting of information, but not necessarily a `global broadcast'.)
Our conclusion parallels a recent heuristic argument that agency cannot be realized in a purely coherent quantum system~\cite{AdlamMcQueenWaegell2025}, with agency understood in this case as including the construction of a world-model and its use to evaluate alternative actions for selecting one.

While the above arguments resonate with functional accounts of access consciousness (as in global workspace theory, for instance), it would be interesting to understand its relation to other accounts of consciousness, such as integrated information theory~\cite{TononiEtAl2016,AlbantakisEtAl2023,tegmark2015consciousness}. 

\vspace{0.5cm}

We have assumed faithful recovery as a prerequisite for Alice to be `conscious' or `aware' of certain information to use it for further processing, reasoning or reporting.
An interesting question would be whether candidate-observer systems failing requirement (ii) could still exhibit some weaker (or entirely different) form of (access) consciousness than the one we discussed here.

\subsection{Candidate-observers not re-reading memory information}
\label{sec:candidate_observers}

To illustrate the scope and limitations of the arguments for (ii) in the previous section, we consider two examples of quantum `candidate-observer' models that can perform certain tasks and exhibit predictive or adaptive behavior but violate (ii) for certain quantum information by using nonorthogonal memory encodings.
For a given behavior, such nonorthogonal memory encodings provide resource advantages for memory storage compared to classical models.

\paragraph{Quantum predictive model.}
A first example is a quantum predictive model~\cite{Gu_2012}, a quantum simulator for classical stochastic processes, with the goal of simulating a conditional probability distribution
\begin{equation}
P(Y_{\mathrm{future}}\mid Y_{\mathrm{past}}),
\end{equation} such as weather forecasting, for instance.
The quantum predictive model represents two distinct causal states, i.e. classes of histories with the same conditional future, represented by orthogonal states in the classical predictive machines, as nonorthogonal when both can emit the same output symbol and thereby transition to the same causal state.
Representing such causal states as nonorthogonal provides the quantum advantage in terms of entropic resources required. 
The quantum predictive model has two registers: it makes a prediction by measuring the first register in a given basis \(\{|y\rangle\}\), thereby obtaining an output \(y\) with a certain probability while the second register is then used to update to the quantum memory state corresponding to the successor causal state for the next prediction.

However, as a result of its nonorthogonal memory causal states, the quantum predictive model cannot perfectly distinguish between those causal states and thus, in contrast to classical predictive machines, when a quantum predictive model is asked about which outcome occurred just in its (recent) past, it can occur that it can only take a probabilistic guess. 
Note that the quantum predictive model's output $y$ is represented as classical information (outputted to us), and that this output is a sampled possible future, not an entire probability distribution. 
Moreover, its transition rules are encoded in the machine's construction, making it perhaps a pure simulator rather than an observer.

The quantum predictive model has a temporal organizational structure quite different from ours (see also par.~\ref{par:Hartle} and Hartle's discussion~\cite{Hartle_2005}): it can generically `predict' both the future and past only probabilistically; it cannot, in general, perfectly retrieve the causal state associated with its past from its quantum memory. Its potential sense of `present' is given by the computation it makes for its next prediction. 

\vspace{0.5cm}

\paragraph{Quantum adaptive agent.} Quantum adaptive agents~\cite{elliot2022quantum} are systems implementing a prescribed strategy for interacting with the environment. 
Namely, its strategy is specified by
\begin{equation}
P(y_t\mid x_t,\, s_t),
\end{equation} with \(x_t\) the environmental stimulus, \(y_t\) the agent's response and \(s_t\) the entire history of previous stimuli and actions.
Compared to quantum predictive models, quantum adaptive agents can thus additionally receive an environmental stimulus $x$; it can also choose to discard certain subsystems. 
One important feature is that the agent's internal memory is quantum, but the agent's stimuli $x$ and actions $y$ as output in this model are again classical and thus already do presume some commutative structure; to move beyond, one could consider quantum equivalents of those.
The output $y$ is, however, not necessarily retained classically (orthogonally) in the agent's memory.
The quantum adaptive agent thus demonstrates that it is possible for a system to incorporate its experiences into its internal (quantum) representation of the world without retaining those experiences as persistent facts.

\vspace{0.5cm}

\paragraph{How could such candidate-observers without commutative structure perceive the world?}
The models above demonstrate that physical systems can exhibit predictive or adaptive behavior without satisfying requirement (ii), and relaxing this requirement can yield advantages regarding memory resources.
However, such information encoded nonorthogonally in a candidate-observer's memory that determines its behavior is different from information that the system can repeatedly access for reasoning, interpretation or communication as we investigated in \Cref{sec:arguments_for_ii}. 
Moreover, implementing a prescribed strategy based on past stimuli does not mean the agent can reason about those stimuli or about alternative strategies. 
Furthermore, even the quantum adaptive agent's stimuli are still represented classically.

An interesting question to pursue is whether, and if so, how, candidate-observers lacking a nontrivial commutative knowledge algebra can construct and use internal representations of the world, interpret their own actions and acquired information, reason, learn, exhibit a weaker or different form of consciousness than argued for in \Cref{sec:arguments_for_ii}, etc.
It is not ruled out that such systems could exhibit a form of `observing' that does not admit a description in terms of persistent facts. 
Quantum processes (with memory)~\cite{chiribella2009theoretical,oreshkov2012quantum} may provide a setup to further probe this question. 
Moreover, as discussed in par.~\ref{par:reuse_metalogic}, if a candidate-observer's information encoding their logical reasoning rules is itself consumed through their use, a resource-sensitive metalogic may be appropriate for describing aspects of their reasoning.

\section{Measurements by the observer} \label{sec:measurements}

Using the results of \Cref{sec:general_def_observer} that gave a decomposition of the observer's memory, we consider how an observer can perform measurements in this section as writing into their memory. We first consider the case where an observer probes a system and directly writes that into their memory by that interaction. Next, we look at the case where an observer uses an apparatus, and also allow the information read to be relational information determined by quantum reference frames. 
After this, we turn to implications for extended Wigner's friend paradoxes and the measurement problem, and demonstrate how certain tensions may perhaps be relieved.
Finally, we briefly consider the case of several observers and how they could agree on certain information. We thereby connect to intersubjective agreement amongst observers and an emergent classicality.

\subsection{A measurement as writing}

Now let us consider the observer performing a measurement on a system $\mathbf{N}$.
In a first treatment, we can see this as the observer writing from $\mathbf{N}$ into $\mathbf{S}$ given by a unitary writing operation $U_\text{w}:\mathbf{NS} \rightarrow \mathbf{NS}$. 
We have already seen in \Cref{sec:writing} how the knowledge decomposition of $\mathbf{S}$ induces a POVM $\{E_i^\mathbf{N}\}_i$ on $\mathbf{N}$ through such writing operation. This thus indeed has the correct meaning of an observer performing a measurement on a system, given by a POVM with state-update rule determined by an instrument. 
The outcome of that measurement as a fact for the observer corresponds to a projection onto a knowledge sector of $\mathbf{S}$. In fact, this may be a coarse-graining of all the knowledge decomposition of the Hilbert space of $\mathbf{S}$, namely only the ones whose outcomes the observer is interested in.   

More specifically, the instrument $\{\mathcal{J}_i^\mathbf{N}\}_i$ associated with this measurement, its POVM, the outcome probabilities and the updated state after the observer obtains outcome $i$ are those of Eqs.~\eqref{eq:instrument_writing}--\eqref{eq:updated_state_writing} in \Cref{sec:writing}.

Thus, a measurement outcome becomes a fact for the observer through its encoding in the observer's memory as information that can be read and subsequently re-read. We investigate implications for the measurement problem in \Cref{sec:measurement_problem}.

\subsection{Measuring using an apparatus}  \label{sec:apparatus}
Suppose that an observer measures a system $\mathbf{N}$ with some apparatus $\mathbf{A}$, and only then writes the outcome of the apparatus $\mathbf{A}$ into their memory $\mathbf{S}$. 
As discussed in \Cref{sec:writing}, the knowledge structure of $\mathbf{S}$ induces a POVM \(\{E_a\}_a\) and associated instrument \(\{\mathcal J_a\}_a\) on $\mathbf{A}$ through the writing unitary $U_\text{w}$. 
However, for a reliable apparatus, we would additionally expect different observers reading the apparatus to agree on the outcome.

Namely, let two observers Alice and Bob write information from the apparatus to their memories. Their writing operations induce instruments \(\mathcal J_a^{(\mathrm{Alice})}\) and \(\mathcal J_b^{(\mathrm{Bob})}\), respectively. Perfect outcome agreement is nontrivial and requires
\begin{equation}
(\mathcal J_a^{(\mathrm{Alice})})^*(E_b^{(\mathrm{Bob})})
=\delta_{ab}E_a^{(\mathrm{Alice})}.
\end{equation}
If both observers implement the same instrument, this reduces to the requirement of repeatability. 
(Although the POVM of a repeatable instrument need not be a PVM, its restriction to the subspace supporting its possible post-measurement states is projective.) 
If relational information is measured, the two observers might additionally require access to the same (classical or quantum) reference frame, see also \Cref{sec:QRFs}.

However, repeatability alone does not distinguish between reading an outcome already encoded in the apparatus and establishing an outcome record through the first readout (in particular, generic instruments might swap outcome records in the post-measurement state). 
To read an outcome already encoded in the apparatus, we could require that the apparatus possesses an outcome algebra spanned by projectors \(\{Q_a\}_a\), which different observers can faithfully read without disturbing the encoded outcome, i.e., 
\begin{equation}
(\mathcal J_a^{(k)})^*(Q_b)
=\delta_{ab}Q_a
\end{equation}
for each observer \(k\). We propose this condition as a natural requirement for a reliable apparatus resulting in intersubjective agreement among observers. 
Environmental decoherence may provide a mechanism for selecting and stabilizing such a preferred record decomposition, as studied in the literature on pointer states, quantum Darwinism and spectrum broadcast structures~\cite{ormrod2026decoherencestatecausalquantum,zurek1981pointer,zurek1993preferred,ollivierzurek2005environment,Korbicz_2021}.

\subsection{Measuring relational variables and quantum reference frames} \label{sec:QRFs}

If one is only interested in measuring relational variables between a (quantum) system $\mathbf{N}$ and a quantum reference frame $\mathbf{R}$~\cite{Carette_2025,Loveridge_2018,vanrietvelde_switching_2023,Vanrietvelde_2020,giacomini2019quantum,delahamette2026accessibilityglobalpropertiesinternal}, then instead of probing the algebra on $\mathbf{N}$, the observer probes the relational algebra of $\mathbf{RN}$, i.e. the observer writes from this relational algebra into their memory $\mathbf{S}$. 

In addition, in the case of a finite quantum reference frame, repeated use of the quantum reference frame may degrade the state it needs in order to function as the desired reference frame~\cite{Bartlett_2006,Bartlett_2007}; we ignore such issues here, leaving a more detailed treatment for future work.

\subsection{Extended Wigner's friend paradoxes and the measurement problem} \label{sec:measurement_problem}

\paragraph{Measurement problem.} According to the textbook postulates, quantum theory prescribes two distinct ways of time evolution: (a) the unitary, deterministic evolution of a closed system according to Schrödinger's equation, and (b) the probabilistic, indeterministic evolution of a system after a measurement upon it, also referred to as the wavefunction collapse.\footnote{This section follows Ref.~\cite[Chapter~2.3]{walleghem2026thesis}, nearly verbatim.} 
But what causes the wavefunction to collapse? What precisely qualifies as a measurement such that evolution (b) applies?

This puzzle, also referred to as the measurement problem~\cite{schlosshauer2005decoherence,legget20005measurement,Hance_2022,brukner2017quantum,BubPitowsky2010,Pitowsky2007},
has been a veil of mystery right since the birth of quantum mechanics. 
A famous illustration of this problem was formulated in 1935 in the form of Schrödinger's cat, where the cat's survival depends on a quantum event, and, according to the unitary Schrödinger evolution, the cat, in a sealed box, evolves into a superposition of dead and alive. 
However, when we open the box, the cat is found either dead or alive, and the wavefunction has collapsed. 
But what causes this collapse, and when? Is it the role of the observer, for the cat's wavefunction to collapse only when observed by us, or the chamber, or something else? 

\begin{figure}[h]
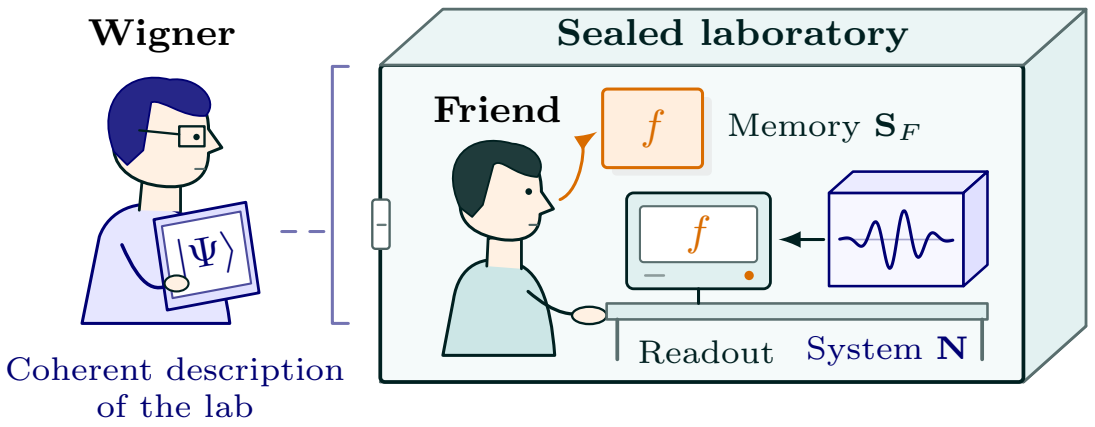

         {\centering \includestandalone[width=0.41\textwidth]{figs/figure2_wigner} \par}
         \caption{Wigner's friend scenario.}
         \label{fig:Wignerfriend}
\end{figure}

\paragraph{Wigner's friend.} Wigner's thought experiment~\cite{wigner1995remarks} is another scenario showcasing the tension of the measurement problem, where an observer referred to as Wigner's friend resides in a sealed lab, measures a quantum system $\mathbf{N}$ and obtains a single-valued outcome $f$. 
According to Wigner, a \textit{superobserver}, the friend is ultimately a quantum system too and evolves into a superposition of seeing different outcomes, at odds with the friend's description, and it is only when Wigner opens the friend's lab to ask for their outcome that their descriptions match. See also \Cref{fig:Wignerfriend}.

\paragraph{Extended Wigner's friend paradoxes.} 
One can argue that this contradiction is only problematic if one believes the quantum state is a real physical state, with only one possible description, irrespective of anything else in the universe~\cite{Pitowsky2007}. 
However, the problem then shifts to the question of when, where and how a measurement happens, and which systems would count as measurement devices or observers.
Recent results, so-called extended Wigner's friend paradoxes~\cite{brukner2017quantum,frauchiger2018quantum,bong2020strong,cavalcanti2021implications,haddara2022possibilistic,guerin2020no,utreras2023allowing,haddara2024local,szangolies2023quantum,walleghem_refined_2024,walleghem2023extended,walleghem2024connecting,walleghem2025extendedwignersfriendnogo,vilasini2019multi,vilasini2022general,ormrod2023theories,leegwater2022greenberger,schmid2023review,brukner2018no,ormrod2022no,nurgalieva2018inadequacy,montanhano2023contextuality,zukowski2021physics,ying2023relating,walleghem2025wignersfriendsblackhole,wiseman2022thoughtful}, have strengthened the tension in the measurement problem, obtaining a contradiction at the level of outcomes of performed measurements and observers' predictions, and have furthermore extended the same tension to an observer's free choice~\cite{Walleghem_2026}. A central assumption in extended Wigner's friend paradoxes is the Absoluteness of Observed Events~\cite{bong2020strong}, stating that `\textit{an observed event is an absolute single event, not relative to anything or anyone}'. Here an `event' includes measurement outcomes as well as free choices.

\vspace{0.5cm}

\paragraph{Proposed resolutions of (extended) Wigner's friend paradoxes.} 
Resolutions of extended Wigner's friend paradoxes can be categorized\footnote{We follow Ref.~\cite[Sec.~IV]{Walleghem_2026} nearly verbatim.} as (R1) refuting the concept of a superobserver who can model other observers unitarily, (R2) refuting absoluteness, or (R3) adhering to absoluteness at the cost of fine-tuning, see also Ref.~\cite[Chapter 10]{walleghem2026thesis} and  Refs.~\cite{walleghem2025extendedwignersfriendnogo,ying2023relating,Walleghem_2026}.
Our proposal towards a definition of observers in quantum theory is compatible with superobservers and can be argued to cast doubt upon resolution (R1), and one can argue to disfavor resolution (R3) on grounds of simplicity. Resolution (R2) suggests replacing absoluteness by a relational notion of observed events. 
One such proposed principle~\cite{walleghem_refined_2024,Walleghem_2026} is the following: \begin{quote}
    \textbf{Relativity of Observed Events}: Every observed event can be assigned a single value by an observer who observes that event.
\end{quote} Here `observing an event' means `learning about the (outcome) value of that event through (indirect) interactions with the system holding the record of that event',  and events comprise both outcomes of performed measurements and interventions or free choices.
This principle, the Relativity of Observed Events, can be phrased as an extension of Peres's dictum~\cite{peres1978unperformed}, \begin{quote}
    `Unperformed operations have no results, and unknown results have no values',
\end{quote} where `operations' comprise both measurements and interventions.

\vspace{0.5cm}

\paragraph{What does our attempt at a definition of an observer tell us?} 
Our definition of an observer gave an observer a memory $\mathbf{S}$ from which information can be read and re-read, leading to a decomposition of the Hilbert space of $\mathbf{S}$ into `knowledge sectors' determined by operators $\Pi_i^\mathbf{S}$. This suggests taking a fact for an observer to be determined by these knowledge sectors. We defined a measurement by an observer Alice as Alice writing information into her memory as determined by her knowledge sectors. Therefore, this suggests an observer-relative notion of facts, following resolution (R2) of Wigner's friend paradoxes, and it can become a fact for other observers when they ask Alice about her outcome and write this information into their own memory, i.e. making that information accessible to their own memory (see also \cref{sec:asking} for asking an observer about their outcome). This suggestion therefore seems in line with the proposed principle Relativity of Observed Events from above.

\vspace{0.5cm}

\paragraph{Reconsidering the measurement problem.}
Together with our derivation of the state-update rule in \Cref{sec:writing} from an observer updating their knowledge, our characterization of an observer provides an alternative perspective on the measurement problem. 
Namely, suppose the friend has performed a measurement on a system \(\mathbf{N}\) by writing information into her memory \(\mathbf{S_F}\), with corresponding outcome records represented by knowledge projectors \(\Pi_i^\mathbf{S_F}\). 
Now let us consider a subsequent enquiry by the friend, whose outcome becomes part of her knowledge while retaining her existing outcome record. 
As a result, by Prop.~\ref{prop:commutative_vN}, the knowledge operators associated with the new outcome $a$ must commute with the knowledge operators $\Pi_i^\mathbf{S_F}$ associated with the previous outcome.
Since the earlier outcome projectors $\Pi_i^\mathbf{S_F}$, transported forward by the subsequent interaction, belong to the same commutative knowledge algebra as the newly acquired outcome projectors, pulling the latter back to the time before the enquiry yields effects $F_a$ satisfying
\begin{equation}
[F_a,\Pi_i^\mathbf{S_F}\otimes\mathbb{1}_\mathbf{N}]=0
\qquad\forall \, i.
\end{equation}
As a result, we obtain that
\begin{equation}
\begin{aligned}
p(a|\rho_\mathbf{S_FN})
&=\operatorname{Tr}[F_a\rho_\mathbf{S_FN}]\\
&=\operatorname{Tr}[F_a\Delta_F(\rho_\mathbf{S_FN})]\\
&=p(a|\Delta_F(\rho_\mathbf{S_FN})),
\end{aligned}
\end{equation}
where
\begin{equation}
\Delta_F(\rho_\mathbf{S_FN})
:=
\sum_i
(\Pi_i^\mathbf{S_F}\otimes\mathbb{1}_\mathbf{N})
\rho_\mathbf{S_FN}
(\Pi_i^\mathbf{S_F}\otimes\mathbb{1}_\mathbf{N}).
\end{equation}

Thus, relative to subsequent enquiries through which the friend acquires new facts while retaining her existing facts, the density operator \(\rho_\mathbf{S_FN}\) and its block-diagonal counterpart \(\Delta_F(\rho_\mathbf{S_FN})\) are operationally equivalent for her. 
The friend can therefore use this block-diagonal state to describe the system for such enquiries. 
Conditioning additionally on the outcome recorded in her memory gives the state-update rule of \Cref{sec:writing}, corresponding to wavefunction collapse in the friend's description.

Wigner, on the other hand, need not be restricted to operations that preserve the friend's outcome record and facts and may therefore in principle distinguish the two density operators $\rho_\mathbf{S_FN}$ and \(\Delta_F(\rho_\mathbf{S_FN})\), describing the evolution of the friend's laboratory coherently. 
From this viewpoint, wavefunction collapse is thus observer-relative. 
In fact, our characterization of states and derivation of the state-update rule in \Cref{sec:writing} already suggested the state-update rule, central to the measurement problem, to be an observer-dependent rule.

\vspace{0.5cm}

Concluding, our attempt towards a definition of an observer perhaps already alleviates some tension of the measurement problem. 
Our characterization of an observer provides an operational justification for employing a collapsed description relative to the observer's acquired facts, without imposing a fundamentally nonunitary dynamics. 
It does not, however, explain why or how a particular outcome is instantiated.

\subsection{Asking an observer for their outcome, intersubjective agreement and an emergent classicality} \label{sec:asking}
Similarly to reading an apparatus, we can ask an observer Alice for her outcome. Unlike for a generic apparatus, however, we have already identified a preferred knowledge decomposition on Alice's memory, determined by her reading operations (cf. \Cref{sec:general_def_observer}). 
Subsequently, we could ask Alice again for her outcome; do we get the same answer? The knowledge structure of Alice's memory is spanned by a set of commuting projectors giving a decomposition of her memory Hilbert space, and thus a faithful readout of Alice's outcome record should therefore implement the PVM associated with the relevant knowledge projectors on her memory.
The Lüders state-update rule would perhaps suggest that such a measurement is repeatable, i.e., gives the same outcome when applying it twice. However, we can theoretically come up with an instrument implementing this PVM, but reshuffling Alice's memory space afterwards; on a qubit, for instance, the instrument with Kraus operators $K_0=\ket{1}\bra{0}$ and $K_1=\ket{0}\bra{1}$ for the outcomes $0$ and $1$ implements this PVM while swapping the record. 
So then one can probe Alice with such an instrument for her outcome, obtain $a$, but leave her in a state where she sees a different outcome $\sigma(a)\neq a$, or leave her in a superposition of such states, etc. 
Thus, `asking an observer' for their outcome is nontrivial.

To `ask Alice for her outcome' she obtained earlier, we could require that we are probing a pre-existing fact.
Thus, in accordance with the motivation behind requirements (i) and (ii) of \Cref{sec:observer_reading}, this entails that Alice's outcome information is successfully read into Bob's memory while remaining available for subsequent readout from Alice's own memory. 
(Mere accessibility of Alice's outcome operators to Bob's memory does not guarantee perfect agreement; this additionally requires appropriate initial conditions and a faithful readout.)

Alternatively, we could also let Alice prepare her outcome in some system (in perfectly distinguishable states for different outcomes) that she sends to another observer, while preserving her own outcome record. 
Letting Alice perform many such preparations and sending them to different observers establishes intersubjective agreement among these observers regarding which outcome Alice obtained, and can be seen as broadcasting a classical variable. 
This provides a connection between our dynamical characterization of observers, intersubjectivity and the emergence of classicality, as studied in quantum Darwinism and spectrum broadcast structures~\cite{korbics2014objectivity,Korbicz_2021,ollivierzurek2005environment,horodecki2015quantum,le2019strong}.
We leave a more detailed treatment for future work.

\section{An observer's preparations, resets and initial states} \label{sec:prep_preset_initial_states}

In \Cref{sec:general_def_observer}, we have considered requirements that an observer should satisfy to work towards a definition of an observer, focusing on an observer's memory and its reading and writing operations. We applied the resulting structures to measurements performed by an observer, and communication and intersubjective agreement among several observers. We saw that requirements regarding its reading operations already impose quite some structure on the observer, particularly on their memory. 
However, as we have noted, whether the observer's reading and writing operations actually succeed depends on the initial states of the systems involved.  
Therefore, an observer needs ways to initialize the relevant degrees of freedom into suitable ready states or sectors and, given finite memory resources, to reset some of these degrees of freedom when necessary.
Closely related is the more general question of how the observer can prepare a quantum system in a particular state or subset of states. 
We already saw in \Cref{sec:writing} how a state or density operator on a quantum system can be defined purely from observer-dependent operational equivalences for preparations. 
Here we investigate how an observer can practically prepare systems in specific states.

We now discuss these matters of an observer's preparations, resets and initial states in this section. At certain points our goal is merely to illustrate certain points, so that we will not deal with the most general setup.

\subsection{An observer's preparations} \label{sec:preparations}
Let an observer read information from their memory into a processor, a working memory $\mathbf{W}$ for instance.
To have successful reading operations into this working memory, parts of $\mathbf{W}$ need to be properly initialized for such writing, requiring some preparation procedure. Similarly, for the observer writing into $\mathbf{S}$, they would need parts of $\mathbf{S}$ properly initialized.
Moreover, an observer might also want to prepare a certain system in a specific (quantum) state for experiments, communication, later use, etc. 
We now take a closer look at how an observer could prepare systems, such as the working memory for reading. 

\vspace{0.5cm}

\paragraph{Successful reading and initial states.} 
Before thinking about how an observer can prepare systems, let us see how initial state preparation matters for reading from $\mathbf{S}$ into $\mathbf{W}$.
Note that the reading operation can be seen as a classical-to-quantum map. Let $\Pi_\alpha^\mathbf{S}$ be the projectors that decompose the Hilbert space of the observer's memory $\mathbf{S}$ into knowledge sectors that can be read by a certain reading operation $U$. For a specified family of initial states \(\rho_\mathbf{SW}^\alpha\), a reading operation \(U\) induces a classical-to-quantum map from the sector label \(\alpha\) to the corresponding output state: \begin{equation}
    \alpha \mapsto \sigma_\alpha^U = \operatorname{Tr}_\mathbf{S} \bigg[ U \rho_\mathbf{SW}^\alpha U^\dagger \bigg]
\end{equation} with $\rho_\mathbf{SW}^\alpha$ a state on $\mathbf{SW}$ supported in the subspace onto which $\Pi^\mathbf{S}_\alpha \otimes  \mathbb{1}_\mathbf{W}$ projects.
Now for this reading operation to truly read new information into $\mathbf{W}$, one may additionally require that there is no prior information on $\alpha$ in the reduced state on $\mathbf{W}$, \begin{equation}
    \operatorname{Tr}_\mathbf{S} \rho_\mathbf{SW}^\alpha = \tau_\mathbf{W} \text{ for all $\alpha$}.
\end{equation}
A reading operation conveys nontrivial information about the sector label $\alpha$ if the states \(\sigma_\alpha^U\) are not all identical. 
Perfect reading, on the other hand, requires these states to have mutually orthogonal supports for distinct \(\alpha\). 
For a successful reading operation from $\mathbf{S}$ to $\mathbf{W}$, the system $\mathbf{W}$ must thus be initialized in an appropriate state or subset of states. 
More generally, successfully writing information into a system may require initializing that system in an appropriate state or subset of states.

\vspace{0.5cm}

\paragraph{A single preparation.\footnote{For a recent treatment of preparation protocols in quantum field theory, see Ref.~\cite{Fewster_2026}, where a probe is used to prepare states on a system through coupling with the system. Importantly, such preparations are contingent on having the correct probe state, in line with the conclusions we will find.}} Now let us focus on the case where an observer Alice wants to prepare a system, which could be some external system, or (parts of) one of her own systems, for instance a part of her memory $\mathbf{S}$, if she wants to reset (parts) of those. 
We will consider now the specific case where Alice wants to prepare a system $\mathbf{N}$ in some pure state $\ket{\psi}_\mathbf{N}$. Alice wants to do this regardless of the initial state of $\mathbf{N}$, and thus we need a channel on $\mathbf{N}$ that sends $\rho_\mathbf{N} \rightarrow \ket{\psi}\bra{\psi}_\mathbf{N}$ for all $\rho_\mathbf{N}$.
This cannot be a unitary and thus must have a unitary dilation $U$ on $\mathbf{NE}$ for some resource $\mathbf{E}$ that we refer to as the environment. We assume that
$\mathbf{N}$ and $\mathbf{E}$ are initially
uncorrelated, with joint state
$\rho_\mathbf{NE}=\rho_\mathbf{N}\otimes\sigma_\mathbf{E}$.
We want this unitary thus to act as \begin{equation}
    U_\mathbf{NE} \rho_\mathbf{NE} U_\mathbf{NE}^\dagger =  \ket{\psi} \bra{\psi}_\mathbf{N}  \otimes f(\rho)_\mathbf{E},
\end{equation} but this can only act in this way on a subspace of $\mathbf{NE}$. Thus, the observer can perform this preparation only for a subspace of $\mathbf{E}$: they need the environment $\mathbf{E}$ to be in some appropriate sector, i.e. in some subset of states. We can express this using the following effect on $\mathbf{E}$:
\begin{equation}
F_\mathbf{E}=\frac{1}{d_\mathbf{N}}\operatorname{Tr}_\mathbf{N}
\left[
U_\mathbf{NE}^\dagger
\left(|\psi\rangle\langle\psi|_\mathbf{N}\otimes \mathbb{1}_\mathbf{E}\right)
U_\mathbf{NE}
\right],
\end{equation} with \(d_\mathbf{N}=\dim\mathcal H_\mathbf{N}\) and \(0\leq F_\mathbf{E}\leq \mathbb{1}_\mathbf{E}\). 
For an environmental state \(\sigma_\mathbf{E}\),
\begin{equation}
\operatorname{Tr}(F_\mathbf{E}\sigma_\mathbf{E})
\end{equation}
is the preparation's average fidelity with \(|\psi\rangle_\mathbf{N}\), averaged over pure input states of \(\mathbf N\), or equivalently evaluated for the maximally mixed input state on \(\mathbf{N}\); this fidelity is equal to 1 if and only if the preparation of $\ket{\psi}_\mathbf{N}$ succeeds perfectly for every initial input state of \(\mathbf{N}\). 
Therefore, we have that the projector $P_{\mathrm{good}}^\mathbf{E}$ onto the eigenspace of $F_\mathbf{E}$ with eigenvalue $1$, i.e.,
\begin{equation}
P_{\mathrm{good}}^\mathbf{E}
=
\operatorname{Proj}\ker(\mathbb{1}_\mathbf{E}-F_\mathbf{E}),
\end{equation} determines which environmental states ensure such perfectly successful preparations; if the initial environment state $\sigma_\mathbf{E}$ has support in $\mathcal H_\mathrm{good} := P_\mathrm{good}^\mathbf{E} \mathcal{H}_\mathbf{E}$, then for all initial states of $\mathbf{N}$ the preparation succeeds in preparing $\ket{\psi}_\mathbf{N}$.

Equivalently, on the good sector, the preparation unitary satisfies
\begin{equation}
U_\mathbf{NE}\big(\mathcal H_\mathbf{N}\otimes
\mathcal H_{\mathrm{good}}\big)
\subseteq
|\psi\rangle_\mathbf{N}\otimes\mathcal H_\mathbf{E},
\end{equation}
and thus the restriction of \(U_\mathbf{NE}\) to this subspace takes the form
\begin{equation}
U_\mathbf{NE}(|\phi\rangle_\mathbf{N}\otimes|e\rangle_\mathbf{E})
=
|\psi\rangle_\mathbf{N}\otimes
V(|\phi\rangle_\mathbf{N}\otimes|e\rangle_\mathbf{E}),
\end{equation}
where \(V:\mathcal H_\mathbf{N}\otimes\mathcal H_{\mathrm{good}}\rightarrow\mathcal H_\mathbf{E}\) is an isometry. As a result, we have that
\begin{equation}
d_\mathbf{N}\dim\mathcal H_{\mathrm{good}}\leq d_\mathbf{E}.
\end{equation}
In particular, a full-rank state of finite-dimensional \(\mathbf E\) cannot allow for the perfect preparation of $\ket{\psi}_\mathbf{N}$ regardless of the initial state $\rho_\mathbf{N}$ of a nontrivial system \(\mathbf N\). Similarly to the ready sector for reading operations considered above, the good sector is determined relative to the available dynamics. We denote the orthogonal complement of \(\mathcal H_{\mathrm{good}}\) by \(\mathcal H_{\mathrm{bad}}\).

\vspace{0.5cm}

While the preparation itself does not require the observer to know that the environment occupies the good sector, certifying its success may require the observer to acquire information about the environment. 
This requires a successful writing operation into the observer's memory that certifies that the environmental state subsequently used for the preparation has support in \(\mathcal H_{\mathrm{good}}\). 
Such a writing operation may then itself require the observer's memory to be initialized in an appropriate ready sector.

\subsection{Certifying preparations, boundary conditions and arrows of time} \label{sec:certification_regress}

\paragraph{Some speculation: a potential certification regress of preparing `ready' states: boundary conditions and evolution?} 
As we have seen, certifying the success of a preparation could itself require the initialization of (part of) the observer's memory into a suitable ready sector. 
In turn, preparing this sector could require another environmental resource and potentially another act of certification. 
(The observer may also use a temporary register to condition their preparation on information about the environment, without necessarily retaining this information as a fact.)
In practice, this often happens when the environment functions as a bath with some \textit{known} relaxing dynamics for certain systems interacting with it, leading to the preparation of a memory into a predictable ready state or sector, and can be seen as a reset operation of that part of their memory. 

This suggests a potential regress in the certification of successful preparations: certifying the readiness conditions for a reading operation may itself require a writing operation whose successful implementation requires again appropriate readiness conditions. 
Iterating this certification procedure would give rise to a regress. 
(This certification regress is thus conditional on the observer demanding successive certifications.)
One possibility that could terminate this regress is when an observer's memory readiness would follow from facts already available to the observer. 
For instance, a fact concerning the observer's own memory sector and dynamics could provide readiness for a subsequent operation (which could be specified by an isometry defined on this known ready sector).
Alternatively, the required readiness conditions could be satisfied, and thus the corresponding operations reliably implemented, without the observer possessing a fact that certifies them.  
A further possibility is that certain degrees of freedom of the observer's memory function as reference structures (see also \Cref{sec:meaning_and_semantics,sec:QRFs}), relative to which readiness conditions are defined.

One may thus speculate about the origin or birth of observers, and which initial or boundary conditions, together with dynamics, could account for their reliable acquisition and processing of information. 
Rather than assuming initial conditions that already incorporate a particular type of observer, one could consider initial or boundary conditions providing suitable physical resources, together with dynamics through which reliable information-processing systems emerge, potentially through evolutionary processes. 
Such processes could also shape (and maintain) appropriate ready sectors for the observer's operations.
When the regress terminates in a fact already possessed by the observer, one may ask how this fact came to be instantiated in the first place. 
A possibility is that the physical processes through which an observer comes into existence jointly shape their memory, the facts and reference structures instantiated therein, and the dynamical capabilities that allow the observer to use them.

The origin and reliability of an observer's information processing may thus be questions about the physical emergence of observers and, perhaps, reference structures rather than an indefinite regress of certification.
The physical resources required for reliable implementations of preparations, resets and reading and writing operations may furthermore suggest a connection between the thermodynamical arrow of time and the emergence of an observer's own arrow of time. 

\vspace{0.5cm}

\paragraph{Relating to Hartle's treatment of observers and arrows of time.} \label{par:Hartle}
Hartle~\cite{Hartle_2005} considered observers as information gathering and utilizing systems to investigate their (subjective) arrow of time arising from their organizational structure and its link to a thermodynamical arrow. 
An observer's subjective arrow of time can be described as flowing from information acquisition to its later erasure and memory reset, with such memory reset generically requiring entropy transfer to other degrees of freedom.  
Embedded as a system within the universe with a thermodynamical arrow of time, an observer could thus be expected to experience their subjective arrow of time pointing in the same direction, with acquisition of information from the past.

Hartle next questions why the organizational structure of such an observer could be split into a conscious present, a mental schema or compressed past data to make future predictions. Computations for these future predictions then take as input the (raw, most newly acquired) data from the present and this (subconscious) schema of compressed past data, which is updated after each time step.

In principle, other temporal organizational structures are possible; an observer could for example experience certain past data consciously, or there could be `two-time' observers, conscious of both present data and some earlier past data.
Hartle then interestingly speculates that `the present, past, and future organization might be favored by evolution and be therefore, a cognitive universal'~\cite{Hartle_2005}, as the laws of physics are local in time, and do not require two-time data.
Our treatment motivates investigating which initial conditions, physical resources and potentially evolutionary processes can account for the emergence of observers that reliably acquire and process information.
As opposed to our treatment, already reliably functioning `information gathering and utilizing systems' were assumed by Hartle, focusing on its temporal organizational structure.
Nevertheless, Hartle's conclusions and speculation, based on the idea that those observers would aim to or would be evolved (by laws local in time) to gather and process information about the universe usefully, thus support a perspective closely related to ours.

\section{Remarks, questions and literature on (defining) observers} 
\label{sec:remarks_questions_observers_literature}

\subsection{Remarks and questions about (defining) observers}
\label{sec:remarks_questions_observers}

\paragraph{Why a qubit is not an observer.} The treatment of this work, specifically the requirements of (i) reading from the observer's memory while (ii) not exhibiting information loss, giving the commutative knowledge structure on the observer's memory, explains why a simple qubit in itself is not an observer~\cite{brukner2021qubits}: it does not have the dynamics of an observer. A simple qubit, solely on the grounds of being correlated with another system, need not possess such structure. Nevertheless, when equipped with suitable interactions, a qubit may constitute a minimal memory capable of storing a single reusable classical bit. More sophisticated notions of an observer may additionally require capacities for processing information, learning and performing preparations. 

\vspace{0.5cm}

\paragraph{Epistemic vs. ontic interpretation of the state.} In \Cref{sec:writing}, we have derived the quantum state and density operators from defining operational equivalence classes of preparations and empirical probabilities for them as obtained (or calculated) by the observer. The state-update rule is derived as an information updating by the observer from this viewpoint, and thereby provides an intriguing viewpoint on the measurement problem. Moreover, this suggests that a quantum state may arise from an observer's knowledge (regarding future possibilities and probabilities), and thus suggests the possibility that the quantum state has an epistemic origin, rather than ontic (or `real').
It does not exclude the possibility of such a model, but illustrates how the quantum state and its updating can be understood in terms of the information and operational capabilities of an observer.
This epistemic origin is not ruled out by the Pusey--Barrett--Rudolph (PBR) theorem~\cite{pusey2012reality}, as the PBR theorem assumes an ontological model underlying the physics (and such assumption is absent in our treatment).

\vspace{0.5cm}

\paragraph{Arrow of time and timeless representations of observers.} At several points in our work, a notion of time and an arrow of time played an important role; in the composition of reading and writing operations in \Cref{sec:general_def_observer}, in the boundary conditions for preparations and resets (with potentially an arrow of time shaping observers) in \Cref{sec:prep_preset_initial_states}, and in the potential role of an observer's history in giving meaning to their outcome records. 
However, in a more fundamental treatment, we would have to clarify which thermodynamic or clock time we are using, and how a time orientation comes about. 
Therefore, a more detailed and fundamental treatment could include a quantum reference frame for the time, giving a relational notion of time~\cite{Rovelli_2002,kuchar2011time,isham1992canonicalquantumgravityproblem,page1983evolution,hoehn_trinity_2021}, and how such arrow of time comes about, potentially from dynamics or constraints à la Wheeler--DeWitt~\cite{wheeler1968super,dewitt1967quantum} and a boundary condition~\cite{Hartle_2005,kiefer1995arrow,hartle2012arrows,zeh2007physical}, or as intrinsic to systems~\cite{buchholz2023arrow}. A related question is how the temporal organization of an observer into past records, present and future predictions, relates to the thermodynamic arrow of time~\cite{Hartle_2005}, see also paragraph~\ref{par:Hartle}. 
We leave these questions for future work.

\vspace{0.5cm}

\paragraph{Beyond an a priori decomposition into subsystems?} \label{par:system_identification} We have assumed an a priori tensor product decomposition of the observer's memory, the systems they probe and other relevant degrees of freedom. 
It would be interesting to investigate whether such factorization into subsystems could itself emerge from the dynamics and potentially boundary conditions~\cite{Zanardi_2004,Cotler_2019locality,carroll2021quantum,Loizeau_2024,soulas2025emergencepreferredstructuresquantum}.

\vspace{0.5cm}

\paragraph{Defining a specific observer.} 
So far, we have mainly considered properties that a generic ideal observer could be argued to satisfy. But how do we characterize specific observers, for instance, how do we identify a certain observer as being Alice, and another one as Bob, and how do we identify the same observer at different times?
One potential route could be to define an observer through their history, as stored in their memory, and potentially in their dynamics through learning, together with the operations available to them.
As discussed in \Cref{sec:meaning_and_semantics}, these structures may also contribute to the meaning of an observer's memory records.
However, if an observer features a total reset of their memory at a specific time, we would perhaps intuitively argue the observer before and after to be different, and so a certain robustness or stability property of the observer's memory can provide a notion of persistence of an observer over time.

\vspace{0.5cm}

\paragraph{An observer's notion of self.} 
When an observer reports that they have obtained a particular outcome, rather than merely communicating the outcome itself, they may additionally require some internal representation of themselves and of their relation to the recorded event. 
Such self-representation need not be a complete description of the observer's physical state (indeed, limitations on physical systems' capacities for self-measurement and self-inference have been identified~\cite{Breuer_1995,Wolpert_2008}). 
It would be interesting to investigate which physical structures allow an observer to represent and reason about their own physical processes, complementing our discussion of access consciousness and self-awareness
in \Cref{sec:arguments_for_ii}.

\vspace{0.5cm}

\paragraph{Free choices.} An observer Alice making a  `free' choice could be modeled as making a choice whose outcome is not determined by the information available to her in her memory prior to making the choice, but which can subsequently be encoded as a fact in her memory. 
This makes a free choice also a relative fact~\cite{Walleghem_2026}.
Her uncertainty about the outcome of the choice may arise from classical or quantum uncertainty about the world or herself, while the choice itself may result from her own goals and deliberations (if present). 
One can additionally ask how such choices, when pertaining to which operation to perform, are physically represented. 
For instance, Alice's choice of which reading operation to perform could be encoded in a program register controlling the unitary acting on her memory. 
The no-programming theorem of Nielsen and Chuang~\cite{Nielsen_1997} then establishes that, for a fixed quantum processor implementing distinct unitaries (up to a global phase) exactly and deterministically on arbitrary input states, the corresponding pure program states must be mutually orthogonal. 
In such case, under these assumptions, the different choices of which operation to perform can thus be represented in terms of a commutative algebra. 
However, the physical degrees of freedom controlling these operations need not reside within Alice's memory, or even within Alice herself. 

A related question is whether Alice could perfectly predict her own future choices, which connects to the so-called paradox of predictability~\cite{RummensCuypers2010,Ismael2019}. Suppose a predictor provides Alice with a binary prediction of her subsequent action. 
If Alice could read the outcome of the predictor, to next perform the opposite action, we run into a paradox: the predictor cannot be universally correct. (This limitation arises even if Alice's counterpredictive response is deterministic.) 
Once made accessible to Alice, the prediction is no longer merely a description of her future behavior, but constitutes an additional physical input to the dynamics determining that behavior.

\vspace{0.5cm}

\paragraph{Redundant encoding vs. coherence.}
In this paragraph we show how a model of reliable and redundant encoding of outcome variables relates to the causal spread of the operator exploiting the coherence between branches of different outcome variables, which for instance a superobserver such as Wigner in Wigner's friend scenario would want to exploit. 
Consider the following model. 
We have an observer's memory or apparatus, which we denote by $\mathbf{A}$, interacting with the environment or other parts of its memory such that the measurement outcomes or the outcome operators are redundantly encoded in the environment $\mathbf{E}$. 
In other words, the outcome projectors $\Pi^\mathbf{A}_i$ on $\mathbf{A}$ are decohered, i.e., made accessible to different parts $\mathbf{E}_1,\mathbf{E}_2, \ldots, \mathbf{E}_K$ of the environment through different (sequential) interactions $U_1,U_2,...$ while remaining potentially accessible under those interactions. 
For simplicity, let us for now focus on the case of a two-outcome measurement with projectors $\Pi_1^\mathbf{A},\Pi_2^\mathbf{A}$.

The `pure coherence' operators corresponding to Wigner coherently manipulating the outcome operators on $\mathbf{A}$ (prior to interactions with the environments) are given by  \begin{equation}
    \mathcal{C}_{12}=\Pi_1^\mathbf{A} \mathbf{A} \Pi_2^\mathbf{A} \oplus \Pi_2^\mathbf{A} \mathbf{A} \Pi_1^\mathbf{A}.
\end{equation} 
Any nonzero operator $X_{12} \in \mathcal{C}_{12}$ does not commute with the knowledge projectors: \begin{equation}
    [X_{12},\Pi^\mathbf{A}_i] \neq 0 \quad \forall \, i=1,2.
\end{equation}

Recall that the outcome projectors $\Pi_i^\mathbf{A}$ on $\mathbf{A}$ are made accessible to the different parts of the environments through $U_1,U_2,...$ while remaining potentially accessible: \begin{equation}
    \Pi_j^\mathbf{A} \in \mathbf{A}_{\mathrm{dec}\,\mathbf{E}_i}^{U_i \ldots U_1} \text{ for all $i=1,\ldots,K$}.
\end{equation} for $j=1,2$. 
That means that an operator $X_{12}$ probing the coherence between the outcome sectors $\Pi_1^\mathbf{A},\Pi_2^\mathbf{A}$, influences all the different parts of the environment through the different interactions that redundantly encode the information. 
Namely, by definition, each nonzero $X_{12} \in \mathcal{C}_{12}$ does not commute with the outcome projectors in $\text{span}\{\Pi_1^\mathbf{A},\Pi_2^\mathbf{A}\} \subseteq \mathbf{A}_{\mathrm{dec}\,\mathbf{E}_i}^{U_i \ldots U_1}$, and so by the definition of accessibility as part of decoherence, we must have that
\begin{equation}
     X_{12} \overset{U_1}{\rightarrow} \mathbf{E}_1, \quad  X_{12} \overset{U_2 U_1}{\rightarrow} \mathbf{E}_2, \ldots.
\end{equation}
Therefore, the more (and faster) information (about measurement outcomes, for instance) gets redundantly encoded into the environment, the more the coherence operators $X_{12} \in \mathcal{C}_{12}$ get `causally spread' into all of the different parts $\mathbf{E}_1,\ldots,\mathbf{E}_K$ of the environment. (And such redundantly encoded information must be part of a commutative algebra.)
So for `reliable' or `stable' redundantly encoded information about the outcome in the apparatus or observer's memory, the off-diagonal operators exploiting coherences between outcome sectors, which a superobserver would want to exploit for (extended) Wigner's friend protocols, get causally spread into the environment or the rest of the observer's memory. 
(For complementary work on the hardness of detecting interference between two orthogonal observer states, see Ref.~\cite{aaronson2020hardnessdetectingmacroscopicsuperpositions}.)  
An important caveat here is that the initial states of the environment are also important for this redundant encoding of the outcome into the environment to take place; the focus on operators above merely says it can take place.

\subsection{Previous literature on observers and observing} \label{sec:comparison_literature}
Many elements in our treatment of an observer with memory and a resulting decomposition of the memory Hilbert space are not new.

Serious considerations of the role of the observer in quantum theory date back to Everett's relative state interpretation~\cite{Everett1957relative}, where Everett already endowed the observer with memory holding the past experiences of an observer, without clarifying a physical origin of those memory states. 
Subsequent works identified the appearance of a preferred basis arising dynamically in a treatment of reading and stability of the memory states or through environmental decoherence~\cite{zeh1973toward,zurek1981pointer,zurek1993preferred,zurek1998existential}. 
The recent dynamical treatment of decoherence by Ormrod et al.~\cite{ormrod2026decoherencestatecausalquantum} provided the mathematical tools for our argument.

\vspace{0.5cm}

In relational quantum mechanics (RQM)~\cite{rovelli1996relational} historically any system can act as an observer, in the sense of a system relative to which variables take values through interactions.
These relative facts may become stable upon decoherence~\cite{di2021stable}. 
Aside from the problem that correlations may be reference-frame and tensor-product dependent~\cite{giacomini2019quantum,Zanardi_2004,Ali_Ahmad_2022}, Brukner~\cite{brukner2021qubits} argued that without additional structure ordinary qubits cannot hold facts or knowledge, unless we entirely redefine what facts or knowledge means.

To relate the notion of facts and observers in RQM to our treatment, generic observers in RQM, which can be any quantum system, could fail the requirement to be an observer in our treatment. Namely, our requirement that information can be re-read from an observer's memory could fail, and, in fact, RQM does not define a distinguished memory with suitable dynamics for an observer. 
Particularly, RQM asks when physical events or facts occur relative to another system, and argues that its answer is that correlations between systems are facts, and all systems are observers. Our proposal, on the other hand, asks when those `facts' can be persistently encoded and (re-)used by a system qualifying as an observer. 
Notably, recently, Di Biagio and Rovelli have argued that `It is better to reserve the use of operational expressions such as ``observer'' and
``measurement'' to those specific situations where there is enough decoherence to underpin stability'~\cite{Di_Biagio_2022} and `we cannot associate a perspective to a qubit because it has non-commuting variables. Second, while we can associate a perspective to a specific variable of the qubit, this is also not an observer, because it lacks the resources and structure needed to be called an observer'~\cite{dibiagio2026relativeinformationrelativefacts}. Such proposal of an observer thus becomes close to our requirements (i)--(ii) for an observer: (i) reading and (ii) the ability to re-read that information, alongside the question of resources that we encountered.

\vspace{0.5cm}

QBism is another interpretation of quantum theory where the observer or agent plays a central role~\cite{Fuchs_2014,fuchs2025qbismpolishingpoints,schack2023agentsagreequantummeasurement}. QBism's treatments of intersubjective agreement~\cite{schack2023agentsagreequantummeasurement} and the nature of a quantum state and measurement outcomes~\cite{Fuchs_2014} seem in line with our derivations of them. However, we go beyond the starting point of QBism and derive these features as a consequence of modeling an observer as a quantum system equipped with a memory and physical reading and writing operations, focusing on what information may be accessed.

M\"uller~\cite{muller2020law} takes an even more radical first-person starting point, taking observer states as fundamental, with an observer's description emerging as if there were an external world evolving according to simple laws. 
Our approach instead started from quantum theory to ask what dynamics a subsystem needs to qualify as an observer.

\vspace{0.5cm}

In the decoherent histories interpretation of quantum mechanics, Halliwell~\cite{halliwel} studied the existence of physical records about histories as projectors acting on the final state from the decoherence of these histories for pure initial states. These projectors, however, were not generally required to act only on a particular memory subsystem, but Halliwell also considered explicit models where these records are stored in environmental degrees of freedom.
However, these records are not characterized through the ability of a particular physical observer to read and retain their information for subsequent use as in our case.

\vspace{0.5cm}

Baltag and Smets~\cite{baltag2023logic} considered conditions under which a quantum system qualifies as an observer within the context of Wigner's friend, invoking a notion of informational persistence similarly to our requirement (ii). 
Their criterion defines a system as an `admissible observer' $A$ relative to another observer $O$ and history $h$ if and only if `it is possible that (as far as the background observer $O$ can know) none of the information carried by $A$ will be fully erased from the universe at any moment of the given history $h$'~\cite{baltag2023logic}, and thus requires the epistemic possibility that the information survives somewhere in the world in history $h$ rather than within the observer's own memory as in our proposal. 
While Baltag and Smets consider the observer's memory as typically representing classical records, we derive such commutative structure of knowledge or facts in an observer's memory from a dynamical point of view through the observer's reading dynamics, to subsequently relate to the measurements, state assignments and state updates available to the observer. 
Their introspection postulate concerning the state assigned by the observer to themselves probes questions similar to ours in \Cref{sec:writing,sec:prep_preset_initial_states} of an observer's memory starting in a `ready' sector for measurements and writing into their memory.  
It would be interesting to investigate what precise implications our dynamical characterization of observers and facts has for the conditions for multi-agent epistemic reasoning considered in their work.

\vspace{0.5cm}

In our \Cref{sec:general_def_observer} and \Cref{sec:measurement_problem}, we have identified `facts' or `events' for an observer with knowledge operators, i.e. that information that can be read by the observer, while being left potentially accessible for future reading operations by that observer. 
A similar proposal for how to define events was put forward by de la Hamette, Kabel and Brukner~\cite{delahamette2024eventnotunravellingidentity} in the context of quantum gravity and spacetime. They propose a notion of an event that depends on the measurement context and phenomenon under consideration: `a property of an event should be regarded as inherent if one can, in principle and without destroying the phenomenon of interest, access the property'.
For instance, de la Hamette, Kabel and Brukner treat the Wigner's friend scenario as follows, paraphrased from Ref.~\cite{delahamette2024eventnotunravellingidentity}. Relative to the friend's measurement setup, measuring a quantum system in her lab, it is possible to access her outcome without disturbing her setup, thus describing an event relative to the friend's setup. 
However, relative to Wigner’s experimental context, in which the coherence of the entangled state of the friend and the system is verified through an interference experiment, the property of the quantum system measured by the friend is not accessible and thus does not constitute an event relative to Wigner's setup.
Thus our two requirements for an observer's facts to be readable or accessible to the observer while being left potentially accessible have analogues in the treatment of Ref.~\cite{delahamette2024eventnotunravellingidentity} in the form of being accessible within the context (the reading operation in our treatment) while not disturbing the setup (formalized as being left potentially accessible by the reading operation in our treatment). 

A related distinction between the quantum information carried by a system and the knowledge possessed by an observer about quantum systems was considered by D'Hondt and Panangaden~\cite{dhondt2005reasoning}.
Our requirements (i)--(ii) provide a dynamical motivation for such a distinction.

\vspace{0.5cm}

The operational approach of characterization of states through measurement probabilities and the instrument-based state-update rule of \cref{sec:writing} are well established~\cite{Davies:1970cf,hardy2001quantumtheoryreasonableaxioms,Caves_2004,busch2003quantum,Ozawa1985}, as discussed there. The additional aspect of our work is that the measurements accessible to an observer, and the resulting operational state assignments, are related to the observer's knowledge algebra on their memory, derived from physical requirements on the observer's memory and its reading and writing dynamics.

\vspace{0.5cm}

Moreover, recent work has developed frameworks for measurements in relativistic quantum field theory, including approaches incorporating preparations and physical reference frames~\cite{fewster2024measurementquantumfieldtheory,Fewster_2024,Fewster_2026,Gisin2024towardsmeasurement}. Related work in quantum gravity has investigated observables and states defined relative to physical observers serving as reference systems, such as clocks and worldlines~\cite{Chandrasekaran_2023,devuyst2025gravitationalentropyobserverdependent,abdalla2025gravitationalpathintegralobservers}, as well as approaches explicitly incorporating observer degrees of freedom or detector models as physical systems~\cite{harlow2025quantummechanicsobserversgravity,akers2025observersholographicmaps,balasubramanian2026detectorbasedmeasurementinducedstateupdates}. While these approaches incorporate various physical structures associated with observers, they generally do not aim to characterize observers through the requirements that they can read and retain information in a memory, as we do here.

This list of how observers have been discussed in literature is unavoidably incomplete, and we apologize for omitted relevant work.

\section{Conclusion and outlook} \label{sec:outlook}

In this work, we have proposed dynamical requirements towards defining an ideal observer in quantum theory. Most importantly, we have taken an observer to have a memory, in which they can hold certain facts, meaning they are able to (i) read these facts from their memory while (ii) retaining them for subsequent use. 
As a result, the observer's memory is endowed with a commutative algebra of knowledge operators, and hence a preferred decomposition of its Hilbert space into knowledge sectors, determined by the observer's history of operations and capabilities.

We have subsequently investigated how an observer acquires information about other systems by writing into their memory. 
The observer's knowledge decomposition, together with the writing dynamics and suitable ready-sector conditions, then gives rise to the structure of POVMs on these systems. 
From operational equivalence classes of preparations and consistency requirements on the observer's empirical probabilities, we also recover the density-operator representation of states and the Born-rule form of probabilities. 
Updating the observer's knowledge moreover gives rise to the state-update rule.
Our treatment can be argued to provide an epistemic viewpoint on the nature of the quantum state.

These results provide an interesting viewpoint on the measurement problem and (extended) Wigner's friend scenarios. In particular, we have shown how a coherent description and a corresponding block-diagonal description of a system can be operationally equivalent relative to operations that retain the observer's previously acquired facts, while not necessarily being equivalent for another observer. 
This provides an operational justification for wavefunction collapse as an observer-dependent description without introducing a fundamentally nonunitary dynamics, and suggests how facts are relative. 
Our treatment does not, however, explain why or how a particular measurement outcome is instantiated. 
We have also briefly touched upon conditions of faithful communication and intersubjectivity between different observers.

We have also questioned the necessity of requirement (ii), investigating its relation to distinguishing facts from information as mere resources for logical reasoning, and notions of access consciousness. 
On the other hand, examples of quantum predictive models and quantum adaptive agents illustrate that relaxing the requirement of retaining information can provide advantages in terms of memory resources. 
An important question is whether systems lacking a nontrivial commutative knowledge algebra can nevertheless be argued to be legitimate `observers', and if so, how such systems would perceive (and perhaps reason about) the world.

Finally, we have investigated how an observer can practically prepare states, and read and write successfully, and identified a potential regress in the certification of successful preparations.
This raises questions concerning the physical resources, initial or boundary conditions, and dynamics underlying the emergence of observers capable of reliably acquiring and processing information.

In addition to these topics and the ones of \Cref{sec:remarks_questions_observers} for future research, we now briefly list some potential further avenues concerning our notion of an observer.

\vspace{0.5cm}

An important first direction is to investigate the interplay between quantum reference frames and the requirements of our observer, including the effects of nonideal reference frames and their degradation on reliable measurements and the meaning of information.
This question could be studied by internalizing reference systems within the observer or their laboratory.
One could further ask whether an observer as treated in our approach would preferably identify systems with certain properties as serving as suitable reference frames for particular relational quantities, thereby potentially contributing to the question of what exactly constitutes a (quantum) reference frame~\cite{vanrietvelde_specifying_2026,Loveridge_2018,Carette_2025,Adlam2026RelationalObservables}.

Moreover, while we have restricted our treatment to finite-dimensional systems, several of our requirements have been formulated in algebraic terms.
It would be interesting to investigate to what extent the dynamical identification of an observer's knowledge algebra extends to the more general algebraic structures encountered in quantum field theory and quantum gravity, and how such a treatment relates to approaches in which
observers serve as physical reference systems (see \Cref{sec:comparison_literature}).

\vspace{0.5cm}

Second, we have briefly considered how several observers might communicate, the question of intersubjective agreement and reading outcomes from reliable apparatuses. An interesting direction is to further pursue the connection with the emergence of classicality, especially given how an observer assigns states epistemically in \Cref{sec:writing}: what if they can only probe coarse-grained observables?

\vspace{0.5cm}

Third, our model of an observer's information and facts arises from the part of the memory algebra that is decohered by the reading operation, in the technical sense of accessibility and potential accessibility of Ormrod et al.~\cite{ormrod2026decoherencestatecausalquantum}.
Ormrod et al. argue that (environmental) decoherence (without invoking an observer or reading operations) selects measurement outcomes as events, whereas its time-reversed counterpart, referred to as dual decoherence, selects quantum states. 
We have, however, obtained the quantum state from an observer's empirical probabilities and operational equivalence classes of preparations; it would be interesting to more carefully analyze the link between dual decoherence and our treatment.

\vspace{0.5cm}

Fourth, a more systematic connection with quantum thermodynamics could  quantify the physical resources required for an observer's reading, writing, preparation and reset operations, extending our treatment in \Cref{sec:prep_preset_initial_states}.

\vspace{0.5cm}

Fifth, we have not solved the part of the measurement problem that explains how and why a certain outcome value is instantiated. 
Another potential way to think about this problem could be to take relations between systems as primary~\cite{Martin_Dussaud_2023}.
A further question is to what extent taking the notion of an observer as primary could motivate alternative reconstructions of quantum theory, and whether such approach could shed light on this remaining problem of outcome instantiation. 

\vspace{0.5cm}

Finally, our dynamical viewpoint on the notion of an observer may provide a starting point for investigating questions concerning observation and agency at the intersection of physics, artificial intelligence, biology and philosophy.  
In particular, we hope that distinguishing facts from information solely used as a resource may contribute to understanding what distinguishes a system that merely processes information about the world from a system that can be said to observe it.

\begin{acknowledgments}
I acknowledge the use of the AI tools Claude (Opus 5.5) and ChatGPT (GPT-6 and -6.2) for improving language, drawing figures, critical feedback on earlier versions of the manuscript and certain ideas, for advanced literature searches (particularly regarding consciousness in neuroscience and quantum agents in \Cref{sec:challenging}, the connection to operator algebra quantum error correction in \Cref{sec:challenging} and Gleason-type derivations of
the Born rule in \Cref{sec:writing}).
I thank Nick Ormrod for conversations about observers in Wigner's friend at QPL 2024.
I thank Raman Choudhary for useful discussions on the idea of an observer's memory and for feedback on earlier versions of this manuscript.
I thank Rui Soares Barbosa for conversations on requirement (ii) and categorical quantum mechanics.
\end{acknowledgments}

\bibliography{refs}

\end{document}

%% file: preamble.tex
\usepackage{graphicx}
\usepackage{tikz}
\usetikzlibrary{shadows.blur}
\usetikzlibrary{positioning,fit,arrows.meta,backgrounds,calc}

\usepackage{physics}
\usepackage{braket}
\usepackage{float}  
\usepackage[english]{babel}
\usepackage[utf8]{inputenc}

\usepackage[colorlinks=true,linktocpage=true]{hyperref}
\hypersetup{
    allcolors  = {blue},
}
\usepackage{booktabs} 

\usepackage{amsmath}
\usepackage{amssymb} 
\usepackage{bbold}
\usepackage{amsthm}

\usepackage{xfrac}
\usepackage{mathtools}

\usepackage{standalone}

\usepackage{thmtools}
\usepackage{thm-restate}

\usepackage{listings}
\usepackage{enumitem}   

\usepackage[page,toc,titletoc,title]{appendix}

\usepackage{footmisc}
\usepackage{subcaption}

\usepackage{microtype} 
\usepackage[capitalize]{cleveref} 
\crefname{section}{Sec.}{Secs.}

\usepackage{nomencl}
\makenomenclature

\usepackage{soul}
\newtheorem{theorem}{Theorem}

\newtheorem{prop}[theorem]{Prop.}

\theoremstyle{definition}
\newtheorem{definition}[theorem]{Definition}

\newtheorem{remark}[definition]{Remark}

\usepackage{csquotes}

%% file: figs/observer2.tex
\begin{tikzpicture}[x=1cm,y=1cm,font=\small,>=latex,
    flow/.style={->,line width=.85pt,line cap=round},
    note/.style={font=\footnotesize,align=center},
    titlelabel/.style={font=\small\bfseries}]
\colorlet{ink}{black!75!teal}
\colorlet{paper}{teal!4!white}
\colorlet{paperback}{teal!18!white}
\colorlet{accent}{orange!85!black}
\colorlet{blueink}{blue!45!black}
\fill[blue!3] (.10,-.58) rectangle (2.05,.72);
\fill[blue!8] (.10,.72)--(.48,1.00)--(2.43,1.00)--(2.05,.72)--cycle;
\fill[blue!13] (2.05,-.58)--(2.43,-.30)--(2.43,1)--(2.05,.72)--cycle;
\draw[blueink,line width=.65pt] (.10,-.58) rectangle (2.05,.72);
\draw[blueink,line width=.65pt] (.10,.72)--(.48,1)--(2.43,1)--(2.43,-.30)--(2.05,-.58) (2.05,.72)--(2.43,1);
\draw[blueink!35,dashed,line width=.45pt] (.48,1)--(.48,-.30)--(2.43,-.30) (.10,-.58)--(.48,-.30);
\draw[blueink!35,thin] (.22,.06)--(1.93,.06);
\draw[blueink,line width=.85pt,samples=100,domain=.23:1.93,smooth,variable=\t]
  plot ({\t},{.43*exp(-5*(\t-1.08)^2)*sin(850*(\t-1.08))+.06});
\node[titlelabel] at (1.24,1.32) {System $\mathbf{N}$};
\node[note,text=ink] at (1.24,-.92) {System to be probed};
\draw[flow,ink] (2.55,.05) -- (3.57,.05)
  node[midway,above=2pt,font=\footnotesize] {Writing}
  node[midway,below=2pt] {$U_{\mathrm w}$};
\path[draw=ink!75, line width=.55pt, fill=paper] (3.815,-0.552)--(3.879,-0.570)--(3.943,-0.576)--(4.006,-0.571)--(4.069,-0.554)--(4.133,-0.526)--(4.197,-0.486)--(4.261,-0.437)--(4.327,-0.378)--(4.394,-0.310)--(4.463,-0.236)--(4.534,-0.156)--(4.606,-0.072)--(4.681,0.015)--(4.758,0.102)--(4.957,0.102)--(4.879,0.168)--(4.798,0.233)--(4.715,0.293)--(4.630,0.347)--(4.544,0.395)--(4.456,0.435)--(4.366,0.467)--(4.275,0.488)--(4.184,0.499)--(4.092,0.499)--(4.000,0.489)--(3.908,0.467)--(3.816,0.436)--(3.725,0.394)--cycle;
\path[draw=ink!75, line width=.55pt, fill=paperback] (4.758,0.102)--(4.880,0.233)--(5.007,0.356)--(5.138,0.465)--(5.274,0.553)--(5.412,0.617)--(5.553,0.655)--(5.695,0.662)--(5.837,0.640)--(5.978,0.590)--(6.116,0.512)--(6.252,0.411)--(6.383,0.292)--(6.510,0.160)--(6.633,0.021)--(6.433,0.021)--(6.315,-0.076)--(6.203,-0.168)--(6.095,-0.249)--(5.992,-0.317)--(5.891,-0.365)--(5.792,-0.393)--(5.695,-0.398)--(5.598,-0.379)--(5.499,-0.338)--(5.398,-0.276)--(5.295,-0.196)--(5.187,-0.104)--(5.075,-0.003)--(4.957,0.102)--cycle;
\path[draw=ink!75, line width=.55pt, fill=paper] (6.633,0.021)--(6.750,-0.119)--(6.862,-0.252)--(6.970,-0.374)--(7.073,-0.478)--(7.174,-0.560)--(7.273,-0.615)--(7.370,-0.643)--(7.467,-0.641)--(7.566,-0.610)--(7.667,-0.552)--(7.770,-0.470)--(7.878,-0.368)--(7.990,-0.252)--(8.107,-0.126)--(8.307,-0.126)--(8.185,-0.016)--(8.058,0.091)--(7.927,0.190)--(7.791,0.276)--(7.653,0.345)--(7.512,0.392)--(7.370,0.417)--(7.228,0.418)--(7.087,0.395)--(6.949,0.351)--(6.813,0.287)--(6.682,0.208)--(6.555,0.117)--(6.433,0.021)--cycle;
\path[draw=ink!75, line width=.55pt, fill=paperback] (8.107,-0.126)--(8.221,-0.005)--(8.339,0.113)--(8.461,0.223)--(8.587,0.322)--(8.715,0.406)--(8.846,0.470)--(8.978,0.513)--(9.111,0.534)--(9.243,0.531)--(9.373,0.506)--(9.502,0.459)--(9.628,0.394)--(9.750,0.314)--(9.868,0.222)--(9.672,0.000)--(9.567,-0.119)--(9.466,-0.230)--(9.368,-0.329)--(9.274,-0.413)--(9.181,-0.478)--(9.090,-0.521)--(8.999,-0.541)--(8.908,-0.538)--(8.816,-0.512)--(8.721,-0.465)--(8.623,-0.399)--(8.522,-0.318)--(8.417,-0.226)--(8.307,-0.126)--cycle;
\path[draw=ink!55,fill=white!85!paper,line width=.4pt] (3.943,-0.451)--(3.965,-0.449)--(3.987,-0.446)--(4.009,-0.443)--(4.031,-0.438)--(4.053,-0.433)--(4.075,-0.427)--(4.097,-0.419)--(4.119,-0.411)--(4.142,-0.401)--(4.164,-0.391)--(4.186,-0.380)--(4.208,-0.368)--(4.231,-0.355)--(4.253,-0.342)--(4.327,0.363)--(4.298,0.367)--(4.269,0.371)--(4.240,0.373)--(4.211,0.375)--(4.181,0.376)--(4.152,0.376)--(4.123,0.375)--(4.093,0.373)--(4.064,0.371)--(4.035,0.367)--(4.005,0.362)--(3.976,0.357)--(3.947,0.351)--(3.917,0.344)--cycle;
\draw[ink!50,line width=.35pt] (3.988,0.168)--(3.994,0.169)--(3.999,0.170)--(4.005,0.171)--(4.011,0.172)--(4.017,0.173)--(4.022,0.174)--(4.028,0.175)--(4.034,0.176)--(4.040,0.177)--(4.045,0.178)--(4.051,0.179)--(4.057,0.180)--(4.063,0.180)--(4.068,0.181)--(4.070,0.303)--(4.064,0.302)--(4.058,0.301)--(4.052,0.300)--(4.046,0.300)--(4.040,0.299)--(4.034,0.298)--(4.028,0.297)--(4.022,0.296)--(4.016,0.295)--(4.010,0.294)--(4.004,0.293)--(3.998,0.292)--(3.992,0.291)--(3.986,0.290)--cycle;
\draw[ink!45,line width=.35pt,line cap=round] (4.000,0.001)--(4.218,0.037);
\draw[ink!45,line width=.35pt,line cap=round] (4.001,-0.116)--(4.210,-0.072);
\draw[ink!45,line width=.35pt,line cap=round] (4.001,-0.243)--(4.201,-0.191);
\path[draw=ink!55,fill=white!85!paper,line width=.4pt] (4.368,-0.261)--(4.391,-0.243)--(4.414,-0.224)--(4.438,-0.205)--(4.461,-0.185)--(4.485,-0.164)--(4.509,-0.144)--(4.533,-0.123)--(4.557,-0.101)--(4.581,-0.079)--(4.605,-0.057)--(4.630,-0.035)--(4.655,-0.012)--(4.680,0.010)--(4.705,0.033)--(4.855,0.150)--(4.829,0.165)--(4.802,0.181)--(4.776,0.196)--(4.749,0.210)--(4.722,0.225)--(4.695,0.238)--(4.667,0.252)--(4.640,0.264)--(4.612,0.277)--(4.584,0.288)--(4.556,0.299)--(4.528,0.310)--(4.500,0.320)--(4.472,0.329)--cycle;
\draw[ink!50,line width=.35pt] (4.510,0.182)--(4.516,0.182)--(4.522,0.181)--(4.527,0.180)--(4.533,0.179)--(4.538,0.179)--(4.544,0.178)--(4.550,0.177)--(4.555,0.176)--(4.561,0.175)--(4.566,0.175)--(4.572,0.174)--(4.578,0.173)--(4.583,0.172)--(4.589,0.171)--(4.608,0.237)--(4.602,0.239)--(4.597,0.240)--(4.591,0.242)--(4.585,0.244)--(4.580,0.246)--(4.574,0.248)--(4.568,0.250)--(4.562,0.251)--(4.557,0.253)--(4.551,0.255)--(4.545,0.257)--(4.539,0.258)--(4.534,0.260)--(4.528,0.262)--cycle;
\draw[ink!45,line width=.35pt,line cap=round] (4.496,0.073)--(4.713,0.093);
\draw[ink!45,line width=.35pt,line cap=round] (4.479,-0.001)--(4.692,0.060);
\draw[ink!45,line width=.35pt,line cap=round] (4.461,-0.082)--(4.669,0.024);
\path[draw=ink!55,fill=paperback!85!white,line width=.4pt] (4.865,0.174)--(4.891,0.195)--(4.918,0.217)--(4.945,0.238)--(4.971,0.259)--(4.998,0.279)--(5.026,0.299)--(5.053,0.318)--(5.081,0.337)--(5.108,0.355)--(5.136,0.373)--(5.164,0.389)--(5.192,0.405)--(5.220,0.421)--(5.249,0.435)--(5.351,-0.160)--(5.328,-0.147)--(5.305,-0.134)--(5.282,-0.120)--(5.258,-0.106)--(5.235,-0.092)--(5.211,-0.077)--(5.187,-0.062)--(5.163,-0.047)--(5.139,-0.031)--(5.114,-0.015)--(5.090,0.001)--(5.065,0.017)--(5.040,0.033)--(5.015,0.049)--cycle;
\draw[ink!50,line width=.35pt] (4.961,0.174)--(4.967,0.176)--(4.972,0.179)--(4.978,0.181)--(4.983,0.184)--(4.989,0.186)--(4.994,0.189)--(5.000,0.192)--(5.005,0.194)--(5.011,0.196)--(5.016,0.199)--(5.022,0.201)--(5.027,0.204)--(5.033,0.206)--(5.038,0.209)--(5.017,0.257)--(5.012,0.253)--(5.006,0.250)--(5.000,0.246)--(4.995,0.243)--(4.989,0.239)--(4.984,0.236)--(4.978,0.232)--(4.972,0.228)--(4.967,0.225)--(4.961,0.221)--(4.956,0.217)--(4.950,0.213)--(4.945,0.210)--(4.939,0.206)--cycle;
\draw[ink!45,line width=.35pt,line cap=round] (5.002,0.131)--(5.219,0.162);
\draw[ink!45,line width=.35pt,line cap=round] (5.023,0.098)--(5.236,0.087);
\draw[ink!45,line width=.35pt,line cap=round] (5.046,0.062)--(5.254,0.006);
\path[draw=ink!55,fill=paperback!85!white,line width=.4pt] (5.405,0.498)--(5.434,0.506)--(5.463,0.513)--(5.492,0.520)--(5.521,0.525)--(5.551,0.530)--(5.580,0.533)--(5.609,0.535)--(5.639,0.536)--(5.668,0.536)--(5.697,0.535)--(5.727,0.533)--(5.756,0.530)--(5.786,0.525)--(5.815,0.520)--(5.785,-0.270)--(5.763,-0.271)--(5.741,-0.272)--(5.719,-0.272)--(5.697,-0.271)--(5.675,-0.269)--(5.653,-0.266)--(5.631,-0.263)--(5.609,-0.258)--(5.586,-0.253)--(5.564,-0.248)--(5.542,-0.241)--(5.520,-0.234)--(5.497,-0.226)--(5.475,-0.218)--cycle;
\draw[ink!50,line width=.35pt] (5.486,0.338)--(5.491,0.338)--(5.497,0.339)--(5.503,0.339)--(5.509,0.340)--(5.514,0.341)--(5.520,0.341)--(5.526,0.342)--(5.532,0.342)--(5.537,0.343)--(5.543,0.343)--(5.549,0.343)--(5.555,0.344)--(5.560,0.344)--(5.566,0.344)--(5.561,0.463)--(5.555,0.463)--(5.549,0.462)--(5.543,0.461)--(5.537,0.461)--(5.531,0.460)--(5.525,0.459)--(5.519,0.458)--(5.513,0.457)--(5.507,0.457)--(5.501,0.456)--(5.495,0.455)--(5.489,0.454)--(5.483,0.452)--(5.477,0.451)--cycle;
\draw[ink!45,line width=.35pt,line cap=round] (5.507,0.179)--(5.725,0.173);
\draw[ink!45,line width=.35pt,line cap=round] (5.515,0.070)--(5.724,0.056);
\draw[ink!45,line width=.35pt,line cap=round] (5.523,-0.050)--(5.723,-0.071);
\path[draw=ink!55,fill=paperback!85!white,line width=.4pt] (6.007,0.458)--(6.036,0.445)--(6.065,0.431)--(6.094,0.417)--(6.122,0.401)--(6.151,0.385)--(6.179,0.367)--(6.207,0.349)--(6.235,0.331)--(6.263,0.311)--(6.291,0.291)--(6.319,0.271)--(6.346,0.249)--(6.373,0.228)--(6.401,0.206)--(6.259,-0.093)--(6.235,-0.107)--(6.211,-0.120)--(6.187,-0.133)--(6.163,-0.145)--(6.140,-0.158)--(6.116,-0.169)--(6.093,-0.180)--(6.069,-0.191)--(6.046,-0.201)--(6.023,-0.211)--(6.001,-0.220)--(5.978,-0.228)--(5.955,-0.235)--(5.933,-0.242)--cycle;
\draw[ink!50,line width=.35pt] (6.054,0.272)--(6.059,0.270)--(6.065,0.268)--(6.071,0.266)--(6.076,0.264)--(6.082,0.262)--(6.088,0.260)--(6.093,0.258)--(6.099,0.256)--(6.105,0.254)--(6.110,0.252)--(6.116,0.250)--(6.122,0.248)--(6.127,0.245)--(6.133,0.243)--(6.149,0.331)--(6.143,0.334)--(6.137,0.337)--(6.131,0.340)--(6.126,0.343)--(6.120,0.346)--(6.114,0.349)--(6.108,0.352)--(6.102,0.354)--(6.096,0.357)--(6.090,0.360)--(6.085,0.363)--(6.079,0.366)--(6.073,0.368)--(6.067,0.371)--cycle;
\draw[ink!45,line width=.35pt,line cap=round] (6.045,0.133)--(6.262,0.090);
\draw[ink!45,line width=.35pt,line cap=round] (6.032,0.040)--(6.243,0.032);
\draw[ink!45,line width=.35pt,line cap=round] (6.017,-0.061)--(6.222,-0.032);
\path[draw=accent,fill=accent!22,line width=.8pt] (7.022,-0.352)--(7.045,-0.369)--(7.068,-0.385)--(7.090,-0.401)--(7.113,-0.415)--(7.136,-0.429)--(7.158,-0.442)--(7.180,-0.454)--(7.203,-0.465)--(7.225,-0.475)--(7.247,-0.484)--(7.269,-0.492)--(7.292,-0.499)--(7.314,-0.505)--(7.336,-0.510)--(7.324,0.293)--(7.295,0.294)--(7.266,0.295)--(7.236,0.294)--(7.207,0.293)--(7.178,0.291)--(7.149,0.288)--(7.120,0.284)--(7.090,0.280)--(7.062,0.274)--(7.033,0.268)--(7.004,0.262)--(6.975,0.254)--(6.947,0.246)--(6.918,0.238)--cycle;
\node[font=\small\bfseries,text=accent!85!black,inner sep=0pt] (chosen) at (7.150,-0.085) {$$};
\path[draw=ink!55,fill=white!85!paper,line width=.4pt] (7.456,-0.518)--(7.478,-0.517)--(7.500,-0.514)--(7.522,-0.510)--(7.545,-0.505)--(7.567,-0.499)--(7.589,-0.492)--(7.612,-0.484)--(7.634,-0.475)--(7.657,-0.465)--(7.680,-0.454)--(7.703,-0.442)--(7.726,-0.429)--(7.749,-0.416)--(7.772,-0.402)--(7.888,0.122)--(7.860,0.137)--(7.831,0.151)--(7.803,0.165)--(7.774,0.178)--(7.746,0.190)--(7.717,0.202)--(7.688,0.214)--(7.659,0.224)--(7.630,0.234)--(7.601,0.243)--(7.572,0.252)--(7.543,0.260)--(7.513,0.267)--(7.484,0.273)--cycle;
\draw[ink!50,line width=.35pt] (7.542,0.075)--(7.548,0.074)--(7.553,0.073)--(7.559,0.072)--(7.565,0.071)--(7.571,0.070)--(7.576,0.069)--(7.582,0.067)--(7.588,0.066)--(7.593,0.065)--(7.599,0.064)--(7.605,0.063)--(7.611,0.062)--(7.616,0.060)--(7.622,0.059)--(7.632,0.169)--(7.626,0.171)--(7.620,0.173)--(7.614,0.175)--(7.608,0.176)--(7.602,0.178)--(7.596,0.179)--(7.590,0.181)--(7.584,0.183)--(7.578,0.184)--(7.572,0.186)--(7.567,0.187)--(7.561,0.189)--(7.555,0.190)--(7.549,0.191)--cycle;
\draw[ink!45,line width=.35pt,line cap=round] (7.543,-0.088)--(7.760,-0.107);
\draw[ink!45,line width=.35pt,line cap=round] (7.536,-0.199)--(7.746,-0.194);
\draw[ink!45,line width=.35pt,line cap=round] (7.528,-0.320)--(7.730,-0.290);
\path[draw=ink!55,fill=paperback!85!white,line width=.4pt] (8.403,0.093)--(8.431,0.113)--(8.458,0.133)--(8.486,0.152)--(8.514,0.171)--(8.542,0.190)--(8.570,0.208)--(8.599,0.225)--(8.627,0.242)--(8.656,0.258)--(8.684,0.274)--(8.713,0.289)--(8.742,0.303)--(8.771,0.316)--(8.800,0.328)--(8.860,-0.413)--(8.837,-0.409)--(8.815,-0.404)--(8.792,-0.399)--(8.770,-0.393)--(8.747,-0.386)--(8.724,-0.378)--(8.701,-0.369)--(8.678,-0.360)--(8.655,-0.349)--(8.632,-0.338)--(8.608,-0.327)--(8.585,-0.315)--(8.561,-0.302)--(8.537,-0.288)--cycle;
\draw[ink!50,line width=.35pt] (8.497,0.031)--(8.503,0.033)--(8.508,0.036)--(8.514,0.038)--(8.519,0.041)--(8.525,0.043)--(8.531,0.046)--(8.536,0.048)--(8.542,0.051)--(8.547,0.053)--(8.553,0.055)--(8.559,0.058)--(8.564,0.060)--(8.570,0.063)--(8.576,0.065)--(8.559,0.148)--(8.553,0.144)--(8.547,0.141)--(8.541,0.138)--(8.536,0.134)--(8.530,0.131)--(8.524,0.128)--(8.518,0.124)--(8.513,0.121)--(8.507,0.118)--(8.501,0.114)--(8.495,0.111)--(8.490,0.107)--(8.484,0.104)--(8.478,0.100)--cycle;
\draw[ink!45,line width=.35pt,line cap=round] (8.534,-0.064)--(8.751,-0.019);
\draw[ink!45,line width=.35pt,line cap=round] (8.551,-0.132)--(8.762,-0.118);
\draw[ink!45,line width=.35pt,line cap=round] (8.571,-0.206)--(8.775,-0.227);
\path[draw=ink!55,fill=paperback!85!white,line width=.4pt] (8.959,0.382)--(8.989,0.389)--(9.018,0.395)--(9.047,0.400)--(9.077,0.404)--(9.106,0.407)--(9.136,0.409)--(9.165,0.410)--(9.194,0.411)--(9.223,0.410)--(9.253,0.409)--(9.282,0.406)--(9.311,0.403)--(9.340,0.399)--(9.369,0.394)--(9.291,-0.299)--(9.269,-0.313)--(9.246,-0.326)--(9.224,-0.339)--(9.202,-0.350)--(9.179,-0.361)--(9.157,-0.371)--(9.135,-0.380)--(9.113,-0.388)--(9.091,-0.395)--(9.069,-0.401)--(9.047,-0.406)--(9.025,-0.410)--(9.003,-0.414)--(8.981,-0.416)--cycle;
\draw[ink!50,line width=.35pt] (9.029,0.206)--(9.035,0.207)--(9.040,0.208)--(9.046,0.209)--(9.052,0.210)--(9.058,0.210)--(9.063,0.211)--(9.069,0.212)--(9.075,0.213)--(9.081,0.214)--(9.086,0.215)--(9.092,0.216)--(9.098,0.216)--(9.104,0.217)--(9.109,0.218)--(9.112,0.339)--(9.106,0.338)--(9.100,0.338)--(9.094,0.337)--(9.088,0.336)--(9.082,0.336)--(9.076,0.335)--(9.070,0.334)--(9.064,0.333)--(9.058,0.332)--(9.052,0.331)--(9.046,0.330)--(9.040,0.330)--(9.034,0.328)--(9.028,0.327)--cycle;
\draw[ink!45,line width=.35pt,line cap=round] (9.040,0.038)--(9.258,0.073);
\draw[ink!45,line width=.35pt,line cap=round] (9.040,-0.079)--(9.250,-0.034);
\draw[ink!45,line width=.35pt,line cap=round] (9.040,-0.206)--(9.240,-0.152);
\path[draw=ink!55,fill=paperback!85!white,line width=.4pt] (9.391,0.389)--(9.420,0.383)--(9.449,0.375)--(9.477,0.367)--(9.505,0.358)--(9.534,0.349)--(9.562,0.338)--(9.590,0.327)--(9.618,0.315)--(9.646,0.303)--(9.673,0.290)--(9.701,0.276)--(9.728,0.262)--(9.755,0.247)--(9.782,0.232)--(9.638,-0.024)--(9.613,-0.045)--(9.589,-0.067)--(9.565,-0.088)--(9.541,-0.108)--(9.517,-0.128)--(9.494,-0.148)--(9.470,-0.168)--(9.447,-0.187)--(9.423,-0.205)--(9.400,-0.223)--(9.377,-0.240)--(9.354,-0.257)--(9.332,-0.273)--(9.309,-0.288)--cycle;
\draw[ink!50,line width=.35pt] (9.435,0.225)--(9.441,0.224)--(9.447,0.224)--(9.452,0.223)--(9.458,0.223)--(9.464,0.222)--(9.469,0.222)--(9.475,0.221)--(9.481,0.221)--(9.486,0.220)--(9.492,0.219)--(9.497,0.219)--(9.503,0.218)--(9.509,0.217)--(9.514,0.217)--(9.531,0.299)--(9.525,0.301)--(9.520,0.302)--(9.514,0.304)--(9.508,0.306)--(9.502,0.307)--(9.496,0.309)--(9.491,0.310)--(9.485,0.311)--(9.479,0.313)--(9.473,0.314)--(9.467,0.316)--(9.462,0.317)--(9.456,0.318)--(9.450,0.319)--cycle;
\draw[ink!45,line width=.35pt,line cap=round] (9.425,0.095)--(9.642,0.114);
\draw[ink!45,line width=.35pt,line cap=round] (9.411,0.006)--(9.622,0.061);
\draw[ink!45,line width=.35pt,line cap=round] (9.395,-0.091)--(9.601,0.004);

\draw[flow,accent] (7.55,-.48) .. controls (8.02,-.88) and (7.86,-1.30) .. (7.18,-1.30)
   .. controls (6.49,-1.30) and (6.40,-.84) .. (6.85,-.48);
\node[note,text=accent] at (7.18,-1.53) {(ii) Retention};
\node[note,text=ink] at (7.18,-1.83) {Record remains potentially accessible};
\node[titlelabel] at (5.00,-.95) {Memory $\mathbf{S}$};
\path[draw=ink,fill=ink!8,rounded corners=3pt,line width=.7pt] (11.05,-.64) rectangle (13.65,1.03);
\path[draw=ink!65,fill=white,rounded corners=2pt,line width=.55pt] (11.22,-.23) rectangle (13.48,.86);
\node[font=\scriptsize,text=ink] at (12.35,.63) {Current readout};
\path[draw=accent,fill=accent!16,rounded corners=2pt,line width=.7pt] (11.44,-.09) rectangle (12.06,.40);
\node[font=\large\bfseries,text=accent] at (11.75,.155) {$$};
\draw[ink!45,line width=.55pt,line cap=round] (12.27,.28)--(13.23,.28) (12.27,.10)--(13.10,.10) (12.27,-.06)--(12.88,-.06);
\fill[teal!55!black] (13.37,-.43) circle[radius=.047];
\draw[ink!50,line width=.55pt,line cap=round] (11.36,-.43)--(11.62,-.43) (11.75,-.43)--(12.01,-.43);
\path[draw=ink,fill=ink!10,line width=.6pt] (12.12,-.64)--(12.05,-.91)--(12.65,-.91)--(12.58,-.64)--cycle;
\path[draw=ink,fill=ink!8,line width=.6pt,rounded corners=1pt] (11.79,-.91) rectangle (12.91,-1.00);
\node[titlelabel] at (12.35,1.36) {System $\mathbf{W}$};
\node[note,text=ink] at (12.35,-1.31) {Processing, communication\\or action};
\draw[flow,accent] (7.15,.47) .. controls (7.68,1.62) and (10.02,1.82) .. (10.94,.53);
\node[fill=white,inner sep=2pt,text=accent] at (9.18,1.30) {Reading $U_{\mathrm r}$};
\node[note,text=accent] at (9.18,1.65) {(i) Accessibility};
\end{tikzpicture}

%% file: figs/figure2_wigner.tex
\begin{tikzpicture}[x=1cm,y=1cm,font=\footnotesize,>=latex,
    line cap=round,line join=round,
    info/.style={font=\scriptsize,align=center},
    name/.style={font=\footnotesize\bfseries}]
\colorlet{wfink}{black!75!teal}
\colorlet{wfblue}{blue!45!black}
\colorlet{wfaccent}{orange!85!black}
\colorlet{wfwall}{teal!4!white}

\path[fill=teal!7,draw=wfink!65,line width=.6pt]
    (2.65,.20)--(3.12,.62)--(7.95,.62)--(7.48,.20)--cycle;
\path[fill=teal!11,draw=wfink!65,line width=.6pt]
    (7.48,.20)--(7.95,.62)--(7.95,3.00)--(7.48,2.58)--cycle;
\path[fill=wfwall,draw=wfink,line width=.8pt,rounded corners=1pt]
    (2.65,.20) rectangle (7.48,2.58);
\path[fill=teal!8,draw=wfink!65,line width=.6pt]
    (2.65,2.58)--(3.12,3.00)--(7.95,3.00)--(7.48,2.58)--cycle;
\node[name,text=wfink] at (5.30,2.80) {Sealed laboratory};
\path[draw=wfink!70,fill=white,rounded corners=.7pt,line width=.5pt]
    (2.59,1.20) rectangle (2.72,1.57);
\draw[wfink!60,line width=.5pt] (2.63,1.38)--(2.69,1.38);

\begin{scope}[shift={(3.52,.40)}]
  \path[fill=teal!20,draw=wfink,line width=.65pt]
    (-.40,0)--(-.32,.42) .. controls (-.28,.68) and (-.10,.76) .. (.12,.70)
      .. controls (.32,.65) and (.41,.41) .. (.44,0)--cycle;
  \path[fill=orange!11,draw=wfink,line width=.6pt]
    (-.07,.67)--(-.06,.88)--(.19,.89)--(.19,.65);
  \path[fill=orange!11,draw=wfink,line width=.65pt]
    (-.27,1.13) .. controls (-.31,1.45) and (-.12,1.60) .. (.11,1.56)
      .. controls (.30,1.52) and (.34,1.36) .. (.34,1.23)
      --(.43,1.10)--(.33,1.06)
      .. controls (.33,.89) and (.19,.85) .. (.04,.87)
      .. controls (-.14,.90) and (-.27,.98) .. (-.27,1.13)--cycle;
  \path[fill=wfink!88,draw=wfink,line width=.4pt]
    (-.27,1.11) .. controls (-.44,1.48) and (-.19,1.68) .. (.12,1.59)
      .. controls (.28,1.58) and (.39,1.45) .. (.31,1.34)
      .. controls (.13,1.35) and (.04,1.49) .. (-.02,1.43)
      --(-.10,1.13)--(-.18,1.04)--cycle;
  \fill[wfink] (.245,1.23) circle[radius=.025];
  \draw[wfink!70,line width=.45pt] (.25,.98)--(.31,.98);
  \draw[wfink,line width=.7pt] (.24,.48) .. controls (.44,.31) and (.58,.27) .. (.76,.35);
  \path[draw=wfink,fill=orange!11,line width=.5pt] (.70,.30) ellipse[x radius=.13,y radius=.065];
\end{scope}
\node[name] at (3.53,2.25) {Friend};

\path[fill=wfink!8,rounded corners=1pt] (4.39,1.75) rectangle (5.14,2.34);
\path[draw=wfaccent,fill=orange!13,rounded corners=1pt,line width=.65pt]
    (4.32,1.81) rectangle (5.07,2.40);
\node[text=wfaccent,font=\small\bfseries] at (4.70,2.105) {$f$};
\node[info,text=wfink,anchor=west] at (5.14,2.11) {Memory $\mathbf S_F$};
\draw[->,wfaccent,line width=.65pt] (4.00,1.57) .. controls (4.17,1.64) and (4.20,2.03) .. (4.28,2.08);

\path[draw=wfink!65,fill=teal!13,line width=.55pt]
    (4.35,.67) rectangle (7.21,.79);
\draw[wfink!65,line width=.8pt] (4.43,.67)--(4.43,.37) (7.17,.67)--(7.17,.37);
\path[draw=wfink,fill=teal!12,rounded corners=1.5pt,line width=.6pt]
    (4.50,.90) rectangle (5.58,1.62);
\path[draw=wfink!65,fill=white,rounded corners=.8pt,line width=.45pt]
    (4.60,1.10) rectangle (5.48,1.52);
\node[text=wfaccent,font=\small\bfseries] at (5.04,1.31) {$f$};
\fill[wfaccent] (5.42,1.00) circle[radius=.035];
\draw[wfink!45,line width=.55pt] (4.64,1.00)--(4.78,1.00);
\draw[wfink,line width=.65pt] (5.04,.90)--(5.04,.79);
\node[info,text=wfink] at (5.10,.43) {Readout};

\path[draw=wfblue,fill=blue!3,line width=.55pt] (6.02,.92) rectangle (7.03,1.62);
\path[draw=wfblue,fill=blue!8,line width=.55pt]
    (6.02,1.62)--(6.20,1.78)--(7.21,1.78)--(7.03,1.62)--cycle;
\path[draw=wfblue,fill=blue!12,line width=.55pt]
    (7.03,.92)--(7.21,1.08)--(7.21,1.78)--(7.03,1.62)--cycle;
\draw[wfblue!35,line width=.35pt] (6.10,1.27)--(6.95,1.27);
\draw[wfblue,line width=.65pt,samples=60,domain=6.10:6.95,variable=\t,smooth]
    plot ({\t},{1.27+.23*exp(-20*(\t-6.53)^2)*sin(1600*(\t-6.53))});
\draw[->,wfink,line width=.65pt] (5.98,1.27)--(5.64,1.27);
\node[info,text=wfblue] at (6.46,.43) {System $\mathbf N$};

\begin{scope}[shift={(.99,.64)}]
  \path[fill=blue!10,draw=wfblue,line width=.65pt]
    (-.58,0)--(-.45,.65) .. controls (-.38,.85) and (-.16,.94) .. (.05,.87)
      .. controls (.34,.80) and (.47,.46) .. (.53,0)--cycle;
  \path[fill=orange!11,draw=wfink,line width=.6pt] (-.15,.85)--(-.13,1.06)--(.16,1.07)--(.16,.84);
  \path[fill=orange!11,draw=wfink,line width=.65pt]
    (-.34,1.29) .. controls (-.37,1.65) and (-.17,1.84) .. (.10,1.80)
      .. controls (.32,1.78) and (.37,1.58) .. (.37,1.46)
      --(.47,1.32)--(.37,1.28) .. controls (.37,1.06) and (.20,1.01) .. (.02,1.03)
      .. controls (-.19,1.05) and (-.32,1.16) .. (-.34,1.29)--cycle;
  \path[fill=wfblue!85,draw=wfblue,line width=.4pt]
    (-.34,1.29) .. controls (-.49,1.68) and (-.22,1.91) .. (.08,1.83)
      .. controls (.28,1.86) and (.46,1.68) .. (.35,1.56)
      .. controls (.18,1.54) and (.02,1.69) .. (-.06,1.66)--(-.12,1.30)--(-.24,1.19)--cycle;
  \draw[wfink,line width=.5pt] (.15,1.48) rectangle (.34,1.33);
  \draw[wfink,line width=.5pt] (.15,1.42)--(-.15,1.45);
  \fill[wfink] (.28,1.40) circle[radius=.024];
  \draw[wfink!65,line width=.45pt] (.27,1.16)--(.34,1.16);
  \path[draw=wfblue,fill=blue!12,line width=.6pt] (.06,.10)--(.75,.23)--(.65,.91)--(-.04,.78)--cycle;
  \path[draw=wfblue!70,fill=white,line width=.45pt] (.10,.19)--(.69,.30)--(.61,.84)--(.02,.73)--cycle;
  \node[rotate=10,text=wfblue,font=\small] at (.36,.51) {$|\Psi\rangle$};
  \draw[wfblue,line width=.75pt] (-.28,.59) .. controls (-.13,.25) and (-.02,.21) .. (.14,.33);
  \path[draw=wfink,fill=orange!11,line width=.45pt] (.13,.30) ellipse[x radius=.09,y radius=.06];
\end{scope}
\node[name] at (1.01,2.80) {Wigner};
\node[info,text=wfblue] at (1.11,.16) {Coherent description\\of the lab};
\draw[wfblue!55,dashed,line width=.65pt] (1.91,1.33)--(2.29,1.33);
\draw[wfblue!55,line width=.65pt] (2.41,.64)--(2.29,.64)--(2.29,2.57)--(2.41,2.57);
\end{tikzpicture}

%% file: refs.bib
@article{horodecki2015quantum,
  title = {Quantum origins of objectivity},
  author = {Horodecki, R. and Korbicz, J. K. and Horodecki, P.},
  journal = {Phys. Rev. A},
  volume = {91},
  issue = {3},
  pages = {032122},
  numpages = {12},
  year = {2015},
  month = {Mar},
  publisher = {American Physical Society},
  doi = {10.1103/PhysRevA.91.032122},
  url = {https://link.aps.org/doi/10.1103/PhysRevA.91.032122}
}

@article{ollivierzurek2005environment,
  title = {Environment as a witness: Selective proliferation of information and emergence of objectivity in a quantum universe},
  author = {Ollivier, Harold and Poulin, David and Zurek, Wojciech H.},
  journal = {Phys. Rev. A},
  volume = {72},
  issue = {4},
  pages = {042113},
  numpages = {19},
  year = {2005},
  month = {Oct},
  publisher = {American Physical Society},
  doi = {10.1103/PhysRevA.72.042113},
  url = {https://link.aps.org/doi/10.1103/PhysRevA.72.042113}
}

@article{page1983evolution,
  title = {Evolution without evolution: {D}ynamics described by stationary observables},
  author = {Page, Don N. and Wootters, William K.},
  journal = {Phys. Rev. D},
  volume = {27},
  issue = {12},
  pages = {2885--2892},
  numpages = {0},
  year = {1983},
  month = {Jun},
  publisher = {American Physical Society},
  doi = {10.1103/PhysRevD.27.2885},
  url = {https://link.aps.org/doi/10.1103/PhysRevD.27.2885}
}

@incollection{wheeler1968super,
  author       = {Wheeler, J. A.},
  title        = {Superspace and the nature of quantum geometrodynamics},
  booktitle    = {Battelle Rencontres: 1967 Lectures in Mathematics and Physics},
  editor       = {DeWitt, C. M. and Wheeler, J. A.},
  publisher    = {W. A. Benjamin},
  address      = {New York},
  year         = {1968},
  pages        = {242--307},
  url          = {https://www.osti.gov/biblio/4124259}
}

@article{dewitt1967quantum,
  title = {Quantum Theory of Gravity. {I}. {T}he Canonical Theory},
  author = {DeWitt, Bryce S.},
  journal = {Phys. Rev.},
  volume = {160},
  issue = {5},
  pages = {1113--1148},
  numpages = {0},
  year = {1967},
  month = {Aug},
  publisher = {American Physical Society},
  doi = {10.1103/PhysRev.160.1113},
  url = {https://link.aps.org/doi/10.1103/PhysRev.160.1113}
}

@misc{hardy2001quantumtheoryreasonableaxioms,
      title={Quantum Theory From Five Reasonable Axioms}, 
      author={Lucien Hardy},
      year={2001},
      eprint={quant-ph/0101012},
      archivePrefix={arXiv},
      primaryClass={quant-ph},
      url={https://arxiv.org/abs/quant-ph/0101012}, 
}

@article{barrett2007information,
  title = {Information processing in generalized probabilistic theories},
  author = {Barrett, Jonathan},
  journal = {Phys. Rev. A},
  volume = {75},
  issue = {3},
  pages = {032304},
  numpages = {21},
  year = {2007},
  month = {Mar},
  publisher = {American Physical Society},
  doi = {10.1103/PhysRevA.75.032304},
  url = {https://link.aps.org/doi/10.1103/PhysRevA.75.032304}
}

@misc{balasubramanian2026detectorbasedmeasurementinducedstateupdates,
      title={Detector-based measurement-induced state updates in {AdS/CFT}}, 
      author={Vijay Balasubramanian and Esko Keski-Vakkuri and Nicola Pranzini},
      year={2025},
      eprint={2509.13457},
      archivePrefix={arXiv},
      primaryClass={hep-th},
      url={https://arxiv.org/abs/2509.13457}, 
}

@misc{abdalla2025gravitationalpathintegralobservers,
      title={The gravitational path integral from an observer's point of view}, 
      author={Ahmed I. Abdalla and Stefano Antonini and Luca V. Iliesiu and Adam Levine},
      year={2025},
      eprint={2501.02632},
      archivePrefix={arXiv},
      primaryClass={hep-th},
      url={https://arxiv.org/abs/2501.02632}, 
}

@misc{akers2025observersholographicmaps,
      title={On observers in holographic maps}, 
      author={Chris Akers and Gracemarie Bueller and Oliver DeWolfe and Kenneth Higginbotham and Johannes Reinking and Rudolph Rodriguez},
      year={2025},
      eprint={2503.09681},
      archivePrefix={arXiv},
      primaryClass={hep-th},
      url={https://arxiv.org/abs/2503.09681}, 
}

@article{Everett1957relative,
  title = {``{R}elative {S}tate'' Formulation of Quantum Mechanics},
  author = {Everett, Hugh},
  journal = {Rev. Mod. Phys.},
  volume = {29},
  issue = {3},
  pages = {454--462},
  numpages = {0},
  year = {1957},
  month = {Jul},
  publisher = {American Physical Society},
  doi = {10.1103/RevModPhys.29.454},
  url = {https://link.aps.org/doi/10.1103/RevModPhys.29.454}
}

@misc{delahamette2026accessibilityglobalpropertiesinternal,
      title={Accessibility of Global Properties from Internal Quantum Reference Frame Perspectives}, 
      author={Anne-Catherine de la Hamette and Viktoria Kabel and Brukner, {\v{C}}aslav},
      year={2025},
      eprint={2510.09100},
      archivePrefix={arXiv},
      primaryClass={quant-ph},
      url={https://arxiv.org/abs/2510.09100}, 
}

@misc{delahamette2024eventnotunravellingidentity,
      title={What an event is not: unravelling the identity of events in quantum theory and gravity}, 
      author={Anne-Catherine de la Hamette and Viktoria Kabel and Brukner, {\v{C}}aslav},
      year={2024},
      eprint={2404.00159},
      archivePrefix={arXiv},
      primaryClass={gr-qc},
      url={https://arxiv.org/abs/2404.00159}, 
}

@article{fagin_halpern_1988,
    author  = {Fagin, Ronald and Halpern, Joseph Y.},
    title   = {Belief, Awareness, and Limited Reasoning},
    journal = {Artificial Intelligence},
    volume  = {34},
    number  = {1},
    pages   = {39--76},
    year    = {1988},
    doi     = {10.1016/0004-3702(87)90003-8}
}

@book{kahneman2011thinking,
  title={Thinking, Fast and Slow},
  author={Kahneman, Daniel},
  publisher={Farrar, Straus and Giroux},
  address={New York},
  year={2011}
}

@article{BenyKempfKribs2007b,
    author        = {B{\'e}ny, C{\'e}dric and Kempf, Achim
                     and Kribs, David W.},
    title         = {Quantum Error Correction of Observables},
    journal       = {Phys. Rev. A},
    volume        = {76},
    pages         = {042303},
    year          = {2007},
    doi           = {10.1103/PhysRevA.76.042303},
    eprint        = {0705.1574},
    archivePrefix = {arXiv},
    primaryClass  = {quant-ph}
}

@article{BenyKempfKribs2007a,
    author        = {B{\'e}ny, C{\'e}dric and Kempf, Achim
                     and Kribs, David W.},
    title         = {Generalization of Quantum Error Correction
                     via the {H}eisenberg Picture},
    journal       = {Phys. Rev. Lett.},
    volume        = {98},
    pages         = {100502},
    year          = {2007},
    doi           = {10.1103/PhysRevLett.98.100502},
    eprint        = {quant-ph/0608071},
    archivePrefix = {arXiv},
    primaryClass  = {quant-ph}
}

@article{gentzen_1935,
    author  = {Gentzen, Gerhard},
    title   = {Untersuchungen {\"u}ber das logische
               {S}chlie{\ss}en {I}},
    journal = {Mathematische Zeitschrift},
    volume  = {39},
    pages   = {176--210},
    year    = {1935},
    doi     = {10.1007/BF01201353}
}

@misc{MerriamWebsterConsciousness,
  author       = {{Merriam-Webster}},
  title        = {Consciousness},
  howpublished = {Merriam-Webster.com Dictionary},
  url          = {https://www.merriam-webster.com/dictionary/consciousness},
  note         = {Accessed: December 3, 2026},
  year         = {2026}
}

@article{girard_1987,
    author  = {Girard, Jean-Yves},
    title   = {Linear Logic},
    journal = {Theor. Comput. Sci.},
    volume  = {50},
    number  = {1},
    pages   = {1--102},
    year    = {1987},
    doi     = {10.1016/0304-3975(87)90045-4}
}

@inproceedings{benton_1995,
    author    = {Benton, P. N.},
    title     = {A Mixed Linear and Non-Linear Logic:
                 Proofs, Terms and Models},
    booktitle = {Computer Science Logic},
    editor    = {Pacholski, Leszek and Tiuryn, Jerzy},
    series    = {Lecture Notes in Computer Science},
    volume    = {933},
    pages     = {121--135},
    publisher = {Springer},
    year      = {1995},
    doi       = {10.1007/BFb0022251}
}

@article{selinger_valiron_2006,
    author  = {Selinger, Peter and Valiron, Beno{\^i}t},
    title   = {A Lambda Calculus for Quantum Computation
               with Classical Control},
    journal = {Math. Struct. Comput. Sci.},
    volume  = {16},
    number  = {3},
    pages   = {527--552},
    year    = {2006},
    doi     = {10.1017/S0960129506005238},
    eprint  = {cs/0404056},
    archivePrefix = {arXiv}
}

@article{coecke_pavlovic_vicary_2013,
    author  = {Coecke, Bob and Pavlovic, Dusko
               and Vicary, Jamie},
    title   = {A New Description of Orthogonal Bases},
    journal = {Math. Struct. Comput. Sci.},
    volume  = {23},
    number  = {3},
    pages   = {555--567},
    year    = {2013},
    doi     = {10.1017/S0960129512000047},
    eprint  = {0810.0812},
    archivePrefix = {arXiv},
    primaryClass  = {quant-ph}
}

@inproceedings{alechina_logan_whitsey_2004,
    author    = {Alechina, Natasha and Logan, Brian
                 and Whitsey, Mark},
    title     = {A Complete and Decidable Logic for
                 Resource-Bounded Agents},
    booktitle = {Proceedings of the Third International
                 Joint Conference on Autonomous Agents
                 and Multiagent Systems},
    pages     = {606--613},
    year      = {2004},
    doi       = {10.1109/AAMAS.2004.10090}
}

@incollection{abramsky_nocloning_2009,
    author    = {Abramsky, Samson},
    title     = {No-Cloning in Categorical Quantum Mechanics},
    booktitle = {Semantic Techniques in Quantum Computation},
    editor    = {Gay, Simon and Mackie, Ian},
    pages     = {1--28},
    publisher = {Cambridge University Press},
    year      = {2009},
    doi       = {10.1017/CBO9781139193313.002}
}

@article{elliot2022quantum,
  title = {Quantum Adaptive Agents with Efficient Long-Term Memories},
  author = {Elliott, Thomas J. and Gu, Mile and Garner, Andrew J. P. and Thompson, Jayne},
  journal = {Phys. Rev. X},
  volume = {12},
  issue = {1},
  pages = {011007},
  numpages = {17},
  year = {2022},
  month = {Jan},
  publisher = {American Physical Society},
  doi = {10.1103/PhysRevX.12.011007},
  url = {https://link.aps.org/doi/10.1103/PhysRevX.12.011007}
}

@article{Gu_2012,
   title={Quantum mechanics can reduce the complexity of classical models},
   volume={3},
   ISSN={2041-1723},
   url={http://dx.doi.org/10.1038/ncomms1761},
   DOI={10.1038/ncomms1761},
   number={1},
   journal={Nat. Commun.},
   publisher={Springer Science and Business Media LLC},
   author={Gu, Mile and Wiesner, Karoline and Rieper, Elisabeth and Vedral, Vlatko},
   year={2012},
   month=mar, pages={762} }

@article{zeh1973toward,
  title={Toward a quantum theory of observation},
  author={Zeh, H Dieter},
  journal={Found. Phys.},
  volume={3},
  number={1},
  pages={109--116},
  year={1973},
  publisher={Springer}
}

@article{Davies:1970cf,
    author = "Davies, E. B. and Lewis, J. T.",
    title = "{An operational approach to quantum probability}",
    doi = "10.1007/BF01647093",
    journal = "Commun. Math. Phys.",
    volume = "17",
    pages = "239--260",
    year = "1970"
}

@article{halliwel,
  title = {Somewhere in the universe: Where is the information stored when histories decohere?},
  author = {Halliwell, J. J.},
  journal = {Phys. Rev. D},
  volume = {60},
  issue = {10},
  pages = {105031},
  numpages = {17},
  year = {1999},
  month = {Oct},
  publisher = {American Physical Society},
  doi = {10.1103/PhysRevD.60.105031},
  url = {https://link.aps.org/doi/10.1103/PhysRevD.60.105031}
}

@article{Masanes_2017,
   title={A general derivation and quantification of the third law of thermodynamics},
   volume={8},
   ISSN={2041-1723},
   url={http://dx.doi.org/10.1038/ncomms14538},
   DOI={10.1038/ncomms14538},
   number={1},
   journal={Nat. Commun.},
   publisher={Springer Science and Business Media LLC},
   author={Masanes, Lluís and Oppenheim, Jonathan},
   year={2017},
   month=mar, pages={14538} }

@article{Heinosaari_2010,
   title={Nondisturbing quantum measurements},
   volume={51},
   ISSN={1089-7658},
   url={http://dx.doi.org/10.1063/1.3480658},
   DOI={10.1063/1.3480658},
   number={9},
   journal={J. Math. Phys.},
   pages={092201},
   publisher={AIP Publishing},
   author={Heinosaari, Teiko and Wolf, Michael M.},
   year={2010},
   month=sep }

@misc{schack2023agentsagreequantummeasurement,
      title={When will two agents agree on a quantum measurement outcome? {I}ntersubjective agreement in {QB}ism}, 
      author={Rüdiger Schack},
      year={2023},
      eprint={2312.07728},
      archivePrefix={arXiv},
      primaryClass={quant-ph},
      url={https://arxiv.org/abs/2312.07728}, 
}

@misc{fuchs2025qbismpolishingpoints,
      title={{QB}ism, Polishing Some Points}, 
      author={Christopher A. Fuchs and Blake C. Stacey},
      year={2025},
      eprint={2512.14122},
      archivePrefix={arXiv},
      primaryClass={quant-ph},
      url={https://arxiv.org/abs/2512.14122}, 
}

@article{Fuchs_2014,
   title={An introduction to {QB}ism with an application to the locality of quantum mechanics},
   volume={82},
   ISSN={1943-2909},
   url={http://dx.doi.org/10.1119/1.4874855},
   DOI={10.1119/1.4874855},
   number={8},
   journal={Am. J. Phys.},
   publisher={American Association of Physics Teachers (AAPT)},
   author={Fuchs, Christopher A. and Mermin, N. David and Schack, Rüdiger},
   year={2014},
   month=Aug, pages={749–754} }

@article{Di_Biagio_2022,
   title={Relational Quantum Mechanics is About Facts, Not States: A Reply to {P}ienaar and {B}rukner},
   volume={52},
   ISSN={1572-9516},
   url={http://dx.doi.org/10.1007/s10701-022-00579-5},
   DOI={10.1007/s10701-022-00579-5},
   number={3},
   journal={Found. Phys.},
   publisher={Springer Science and Business Media LLC},
   author={Di Biagio, Andrea and Rovelli, Carlo},
   year={2022},
   month=jun, pages={62} }

@article{zurek1993preferred,
    author = {Zurek, Wojciech H.},
    title = {Preferred States, Predictability, Classicality and the Environment-Induced Decoherence},
    journal = {Prog. Theor. Phys.},
    volume = {89},
    number = {2},
    pages = {281-312},
    year = {1993},
    month = {02},
    issn = {0033-068X},
    doi = {10.1143/ptp/89.2.281},
    url = {https://doi.org/10.1143/ptp/89.2.281},
}

@article{zurek1981pointer,
  title = {Pointer basis of quantum apparatus: Into what mixture does the wave packet collapse?},
  author = {Zurek, W. H.},
  journal = {Phys. Rev. D},
  volume = {24},
  issue = {6},
  pages = {1516--1525},
  numpages = {0},
  year = {1981},
  month = {Sep},
  publisher = {American Physical Society},
  doi = {10.1103/PhysRevD.24.1516},
  url = {https://link.aps.org/doi/10.1103/PhysRevD.24.1516}
}

@article{buchholz2023arrow,
  title={Arrow of time and quantum physics},
  author={Buchholz, Detlev and Fredenhagen, Klaus},
  journal={Found. Phys.},
  volume={53},
  number={5},
  pages={85},
  year={2023},
  publisher={Springer},
  doi={10.1007/s10701-023-00728-4}
}

@article{Gisin2024towardsmeasurement,
  doi = {10.22331/q-2024-02-27-1267},
  url = {https://doi.org/10.22331/q-2024-02-27-1267},
  title = {Towards a measurement theory in {QFT}: ``{I}mpossible'' quantum measurements are possible but not ideal},
  author = {Gisin, Nicolas and Del Santo, Flavio},
  journal = {{Quantum}},
  issn = {2521-327X},
  publisher = {{Verein zur F{\"{o}}rderung des Open Access Publizierens in den Quantenwissenschaften}},
  volume = {8},
  pages = {1267},
  month = feb,
  year = {2024}
}

@article{Fewster_2026,
doi = {10.1088/1742-6596/3177/1/012138},
url = {https://doi.org/10.1088/1742-6596/3177/1/012138},
year = {2026},
month = {feb},
publisher = {IOP Publishing},
volume = {3177},
number = {1},
pages = {012138},
author = {Fewster, Christopher J.},
title = {Measurement and preparation protocols for quantum field theory on curved spacetimes},
journal = {Journal of Physics: Conference Series}
}

@misc{fewster2024measurementquantumfieldtheory,
      title={Measurement in Quantum Field Theory}, 
      author={Christopher J. Fewster and Rainer Verch},
      year={2023},
      eprint={2304.13356},
      archivePrefix={arXiv},
      primaryClass={math-ph},
      url={https://arxiv.org/abs/2304.13356}, 
}

@article{Pl_vala_2023,
   title={General probabilistic theories: An introduction},
   volume={1033},
   ISSN={0370-1573},
   url={http://dx.doi.org/10.1016/j.physrep.2023.09.001},
   DOI={10.1016/j.physrep.2023.09.001},
   journal={Phys. Rep.},
   publisher={Elsevier BV},
   author={Plávala, Martin},
   year={2023},
   month=sep, pages={1–64} }

@article{busch2003quantum,
  title = {Quantum States and Generalized Observables: A Simple Proof of {G}leason's Theorem},
  author = {Busch, P.},
  journal = {Phys. Rev. Lett.},
  volume = {91},
  issue = {12},
  pages = {120403},
  numpages = {4},
  year = {2003},
  month = {Sep},
  publisher = {American Physical Society},
  doi = {10.1103/PhysRevLett.91.120403},
  url = {https://link.aps.org/doi/10.1103/PhysRevLett.91.120403}
}

@article{Caves_2004,
   title={Gleason-Type Derivations of the Quantum Probability Rule for Generalized Measurements},
   volume={34},
   ISSN={1572-9516},
   url={http://dx.doi.org/10.1023/B:FOOP.0000019581.00318.a5},
   DOI={10.1023/b:foop.0000019581.00318.a5},
   number={2},
   journal={Found. Phys.},
   publisher={Springer Science and Business Media LLC},
   author={Caves, Carlton M. and Fuchs, Christopher A. and Manne, Kiran K. and Renes, Joseph M.},
   year={2004},
   month=Feb, pages={193–209} }

@article{Walleghem_2026,
   title={Questioning the absoluteness of free choices when internalized in {W}igner’s friend scenarios},
   volume={114},
   ISSN={2469-9934},
   url={http://dx.doi.org/10.1103/hf5j-t83v},
   DOI={10.1103/hf5j-t83v},
   number={3},
   journal={Phys. Rev. A},
   publisher={American Physical Society (APS)},
   author={Walleghem, Laurens},
   year={2026},
   month=sep, pages={032431} }

@article{korbics2014objectivity,
  title = {Objectivity in a Noisy Photonic Environment through Quantum State Information Broadcasting},
  author = {Korbicz, J. K. and Horodecki, P. and Horodecki, R.},
  journal = {Phys. Rev. Lett.},
  volume = {112},
  issue = {12},
  pages = {120402},
  numpages = {5},
  year = {2014},
  month = {Mar},
  publisher = {American Physical Society},
  doi = {10.1103/PhysRevLett.112.120402},
  url = {https://link.aps.org/doi/10.1103/PhysRevLett.112.120402}
}

@article{Korbicz_2021,
   title={Roads to objectivity: Quantum {D}arwinism, Spectrum Broadcast Structures, and Strong quantum {D}arwinism – a review},
   volume={5},
   ISSN={2521-327X},
   url={http://dx.doi.org/10.22331/q-2021-11-08-571},
   DOI={10.22331/q-2021-11-08-571},
   journal={Quantum},
   publisher={Verein zur Forderung des Open Access Publizierens in den Quantenwissenschaften},
   author={Korbicz, J. K.},
   year={2021},
   month=Nov, pages={571} }

@misc{ormrod2026decoherencestatecausalquantum,
      title={Decoherence without the state: A causal quantum {D}arwinist approach}, 
      author={Nick Ormrod and Tein van der Lugt and Yìlè Yīng and Jarosław K. Korbicz},
      year={2026},
      eprint={2605.07090},
      archivePrefix={arXiv},
      primaryClass={quant-ph}}

@article{legget20005measurement,
author = {A. J. Leggett},
title = {The Quantum Measurement Problem},
journal = {Science},
volume = {307},
number = {5711},
pages = {871-872},
year = {2005},
doi = {10.1126/science.1109541},
URL = {https://www.science.org/doi/abs/10.1126/science.1109541}}

@article{Hance_2022,
   title={What does it take to solve the measurement problem?},
   volume={6},
   ISSN={2399-6528},
   url={http://dx.doi.org/10.1088/2399-6528/ac96cf},
   DOI={10.1088/2399-6528/ac96cf},
   number={10},
   journal={J. Phys. Commun.},
   publisher={IOP Publishing},
   author = {J. R. Hance and S. Hossenfelder},
   year={2022},
   month=oct, pages={102001} }

@article{Vanrietvelde_2020,
   title={A change of perspective: switching quantum reference frames via a perspective-neutral framework},
   volume={4},
   ISSN={2521-327X},
   url={http://dx.doi.org/10.22331/q-2020-01-27-225},
   DOI={10.22331/q-2020-01-27-225},
   journal={Quantum},
   publisher={Verein zur Forderung des Open Access Publizierens in den Quantenwissenschaften},
   author = {A. Vanrietvelde and P. A. H{\"o}hn and F. Giacomini and E. Castro-Ruiz},
   year={2020},
   month=jan, pages={225} }

@article{giacomini2019quantum,
  title={Quantum mechanics and the covariance of physical laws in quantum reference frames},
  author = {F. Giacomini and E. Castro-Ruiz and {\v{C}}. Brukner},
  journal={Nat. Commun.},
  volume={10},
  number={1},
  pages={494},
  year={2019},
  publisher={Nature Publishing Group UK London},
  doi={10.1038/s41467-018-08155-0}
}

@article{devuyst2025gravitationalentropyobserverdependent,
  title = {Gravitational entropy is observer-dependent},
  author = {De Vuyst, Julian and Eccles, Stefan and H{\"o}hn, Philipp A. and Kirklin, Josh},
  journal = {J. High Energy Phys.},
  volume = {2025},
  number = {7},
  pages = {146},
  year = {2025},
  doi = {10.1007/JHEP07(2025)146},
  eprint = {2405.00114},
  archivePrefix = {arXiv},
  primaryClass = {hep-th}
}

@article{walleghem_refined_2024,
      title={A refined {F}rauchiger--{R}enner paradox based on strong contextuality},
      author = {L. Walleghem and R. S. Barbosa and M. Pusey and S. Weigert},
      journal={Quantum},
      volume={10},
      pages={2116},
      year={2026},
      eprint={2409.05491},
      archivePrefix={arXiv},
      primaryClass={quant-ph}}

@article{frauchiger2018quantum,
  title={Quantum theory cannot consistently describe the use of itself},
  author = {D. Frauchiger and R. Renner},
  journal={Nat. Commun.},
  volume={9},
  number={1},
  pages={3711},
  year={2018},
  publisher={Nature Publishing Group UK London},
  doi={10.1038/s41467-018-05739-8}
}

@incollection{wigner1995remarks,
  title={Remarks on the mind-body question},
  author = {E. P. Wigner},
  booktitle={Philosophical Reflections and Syntheses},
  pages={247--260},
  year={1995},
  publisher={Springer},
  address={Berlin, Heidelberg},
  doi= {10.1007/978-3-642-78374-6_20}
}

@misc{vilasini2022general,
  title={A general framework for consistent logical reasoning in {W}igner's friend scenarios: subjective perspectives of agents within a single quantum circuit},
  author = {V. Vilasini and M. P. Woods},
  archivePrefix={arXiv},
    eprint ={2209.09281},
    primaryClass = {quant-ph},
  year={2022}
}

@article{haddara2024local,
  title = {Local friendliness polytopes in multipartite scenarios},
  author = {M. Haddara and E. G. Cavalcanti},
  journal = {Phys. Rev. A},
  volume = {111},
  issue = {1},
  pages = {012206},
  numpages = {15},
  year = {2025},
  month = {Jan},
  publisher = {American Physical Society},
  doi = {10.1103/PhysRevA.111.012206},
  url = {https://link.aps.org/doi/10.1103/PhysRevA.111.012206}
}

@misc{walleghem2025extendedwignersfriendnogo,
      title={An extended {W}igner's friend no-go theorem inspired by generalized contextuality}, 
      author = {L. Walleghem and L. Catani},
      year={2025},
      eprint={2502.02461},
      archivePrefix={arXiv},
      primaryClass={quant-ph}
}

@article{vilasini2019multi,
  title={Multi-agent paradoxes beyond quantum theory},
  author = {V. Vilasini and N. Nurgalieva and L. del Rio},
  journal={New J. Phys.},
  volume={21},
  number={11},
  pages={113028},
  year={2019},
  publisher={IOP Publishing},
doi  = {10.1088/1367-2630/ab4fc4}
}

@article{brukner2018no,
  title={A no-go theorem for observer-independent facts},
  author = {{\v{C}}. Brukner},
  journal={Entropy},
  volume={20},
  number={5},
  pages={350},
  year={2018},
  publisher={MDPI},
 doi = {10.3390/e20050350}
}

@misc{aaronson2020hardnessdetectingmacroscopicsuperpositions,
      title={On the Hardness of Detecting Macroscopic Superpositions}, 
      author={Scott Aaronson and Yosi Atia and Leonard Susskind},
      year={2020},
      eprint={2009.07450},
      archivePrefix={arXiv},
      primaryClass={quant-ph},
      url={https://arxiv.org/abs/2009.07450}, 
}

@article{Loveridge_2018,
   title={Symmetry, Reference Frames, and Relational Quantities in Quantum Mechanics},
   volume={48},
   ISSN={1572-9516},
   url={http://dx.doi.org/10.1007/s10701-018-0138-3},
   DOI={10.1007/s10701-018-0138-3},
   number={2},
   journal={Found. Phys.},
   publisher={Springer Science and Business Media LLC},
   author={Loveridge, Leon and Miyadera, Takayuki and Busch, Paul},
   year={2018},
   month=feb, pages={135–198} }

@article{Barnum_1996,
   title={Noncommuting Mixed States Cannot Be Broadcast},
   volume={76},
   ISSN={1079-7114},
   url={http://dx.doi.org/10.1103/PhysRevLett.76.2818},
   DOI={10.1103/physrevlett.76.2818},
   number={15},
   journal={Phys. Rev. Lett.},
   publisher={American Physical Society (APS)},
   author={Barnum, Howard and Caves, Carlton M. and Fuchs, Christopher A. and Jozsa, Richard and Schumacher, Benjamin},
   year={1996},
   month=Apr, pages={2818–2821} }

@article{Nielsen_1997,
   title={Programmable Quantum Gate Arrays},
   volume={79},
   ISSN={1079-7114},
   url={http://dx.doi.org/10.1103/PhysRevLett.79.321},
   DOI={10.1103/physrevlett.79.321},
   number={2},
   journal={Phys. Rev. Lett.},
   publisher={American Physical Society (APS)},
   author={Nielsen, M. A. and Chuang, Isaac L.},
   year={1997},
   month=jul, pages={321–324} }

@article{Bartlett_2006,
   title={Degradation of a quantum reference frame},
   volume={8},
   ISSN={1367-2630},
   url={http://dx.doi.org/10.1088/1367-2630/8/4/058},
   DOI={10.1088/1367-2630/8/4/058},
   number={4},
   journal={New J. Phys.},
   publisher={IOP Publishing},
   author={Bartlett, Stephen D and Rudolph, Terry and Spekkens, Robert W and Turner, Peter S},
   year={2006},
   month=Apr, pages={58} }

@article{Carette_2025,
   title={Operational Quantum Reference Frame Transformations},
   volume={9},
   ISSN={2521-327X},
   url={http://dx.doi.org/10.22331/q-2025-03-27-1680},
   DOI={10.22331/q-2025-03-27-1680},
   journal={Quantum},
   publisher={Verein zur Forderung des Open Access Publizierens in den Quantenwissenschaften},
   author={Carette, Titouan and G{\l}owacki, Jan and Loveridge, Leon},
   year={2025},
   month=Mar, pages={1680} }

@article{Bartlett_2007,
   title={Reference frames, superselection rules, and quantum information},
   volume={79},
   ISSN={1539-0756},
   url={http://dx.doi.org/10.1103/RevModPhys.79.555},
   DOI={10.1103/revmodphys.79.555},
   number={2},
   journal={Rev. Mod. Phys.},
   publisher={American Physical Society (APS)},
   author={Bartlett, Stephen D. and Rudolph, Terry and Spekkens, Robert W.},
   year={2007},
   month=Apr, pages={555–609} }

@article{Ali_Ahmad_2022,
   title={Quantum Relativity of Subsystems},
   volume={128},
   ISSN={1079-7114},
   url={http://dx.doi.org/10.1103/PhysRevLett.128.170401},
   DOI={10.1103/physrevlett.128.170401},
   pages={170401},
   journal={Phys. Rev. Lett.},
   publisher={American Physical Society (APS)},
   author={Ali Ahmad, Shadi and Galley, Thomas D. and Höhn, Philipp A. and Lock, Maximilian P. E. and Smith, Alexander R. H.},
   year={2022},
   month=Apr }

@article{Wolpert_2008,
   title={Physical limits of inference},
   volume={237},
   ISSN={0167-2789},
   url={http://dx.doi.org/10.1016/j.physd.2008.03.040},
   DOI={10.1016/j.physd.2008.03.040},
   number={9},
   journal={Physica D: Nonlinear Phenomena},
   publisher={Elsevier BV},
   author={Wolpert, David H.},
   year={2008},
   month=jul, pages={1257–1281} }

@article{Breuer_1995, title={The Impossibility of Accurate State Self-Measurements}, volume={62}, DOI={10.1086/289852}, number={2}, journal={Philosophy of Science}, author={Breuer, Thomas}, year={1995}, pages={197–214}}

@incollection{marion2004reasoning,
  author    = {Marion, Mathieu and Sadrzadeh, Mehrnouche},
  title     = {Reasoning About Knowledge in Linear Logic:
               Modalities and Complexity},
  booktitle = {Logic, Epistemology, and the Unity of Science},
  editor    = {Rahman, Shahid and Symons, John and
               Gabbay, Dov M. and Van Bendegem, Jean Paul},
  pages     = {327--350},
  publisher = {Kluwer Academic Publishers},
  address   = {Dordrecht},
  year      = {2004},
  doi       = {10.1007/978-1-4020-2808-3_17}
}

@article{galmiche2019substructural,
  author  = {Galmiche, Didier and Kimmel, Pierre and
             Pym, David},
  title   = {A Substructural Epistemic Resource Logic:
             Theory and Modelling Applications},
  journal = {Journal of Logic and Computation},
  volume  = {29},
  number  = {8},
  pages   = {1251--1287},
  year    = {2019},
  doi     = {10.1093/logcom/exz024}
}

@article{solaki2025logic,
  author  = {Solaki, Anthia},
  title   = {A Logic for Bounded Multi-Agent Reasoning:
             Deductive Inference, Introspection,
             and Attribution},
  journal = {Synthese},
  volume  = {205},
  number  = {4},
  pages   = {169},
  year    = {2025},
  doi     = {10.1007/s11229-024-04907-2}
}

@misc{montanhano2023contextuality,
   title={Wigner and Friends, A Map is not the Territory! Contextuality in Multi-agent Paradoxes},
   volume={30},
   ISSN={1572-8471},
   url={http://dx.doi.org/10.1007/s10699-024-09971-y},
   DOI={10.1007/s10699-024-09971-y},
   number={4},
   journal={Found. Sci.},
   publisher={Springer Science and Business Media LLC},
   author={Montanhano, Sidiney B.},
   year={2025},
   month=Jan, pages={971–1002} }

@article{leegwater2022greenberger,
  title={When {G}reenberger, {H}orne and {Z}eilinger meet {W}igner's Friend},
  author = {G. Leegwater},
  journal={Found. Phys.},
  volume={52},
  number={4},
  pages={68},
  year={2022},
  publisher={Springer},
doi = {10.1007/s10701-022-00586-6}
}

@article{bong2020strong,
  title={A strong no-go theorem on the {W}igner's friend paradox},
  author = {K. Bong and Utreras-Alarc{\'o}n, An{\'i}bal and Ghafari, Farzad and Liang, Yeong-Cherng and Tischler, Nora and Cavalcanti, Eric G and Pryde, Geoff J and Wiseman, Howard M},
  journal={Nat. Phys.},
  volume={16},
  number={12},
  pages={1199--1205},
  year={2020},
  publisher={Nature Publishing Group},
doi = {10.1038/s41567-020-0990-x}
}

@article{wiseman2022thoughtful,
   title={A “thoughtful” {L}ocal {F}riendliness no-go theorem: a prospective experiment with new assumptions to suit},
   volume={7},
   ISSN={2521-327X},
   url={http://dx.doi.org/10.22331/q-2023-09-14-1112},
   DOI={10.22331/q-2023-09-14-1112},
   journal={Quantum},
   publisher={Verein zur Forderung des Open Access Publizierens in den Quantenwissenschaften},
   author = {H. M. Wiseman and E. G. Cavalcanti and E. G. Rieffel},
   year={2023},
   month=sep, pages={1112} }

@article{cavalcanti2021implications,
  title={Implications of {L}ocal {F}riendliness violation for quantum causality},
  author = {E. G. Cavalcanti and H. M. Wiseman},
  journal={Entropy},
  volume={23},
  number={8},
  pages={925},
  year={2021},
  publisher={Multidisciplinary Digital Publishing Institute},
doi = {10.3390/e23080925}
}

@misc{schmid2023review,
      title={A review and analysis of six extended {W}igner's friend arguments}, 
      author = {D. Schmid and Y. Yīng and M. Leifer},
      year={2023},
      eprint={2308.16220},
      archivePrefix={arXiv},
      primaryClass={quant-ph}
}

@article{haddara2022possibilistic,
   title={A possibilistic no-go theorem on the {W}igner’s friend paradox},
  author = {M. Haddara and E. G. Cavalcanti},
  journal={New J. Phys.},
  volume={25},
  number={9},
  pages={093028},
  year={2023},
doi = {10.1088/1367-2630/aceea3}
}

@misc{ying2023relating,
      title={Relating {W}igner's Friend scenarios to Nonclassical Causal Compatibility, Monogamy Relations, and Fine Tuning}, 
      author = {Y. Yīng and M. M. Ansanelli and A. {Di Biagio} and E. Wolfe and E. G. Cavalcanti},
      year={2023},
      eprint={2309.12987},
      archivePrefix={arXiv},
      primaryClass={quant-ph}}

@misc{ormrod2022no,
  title={A no-go theorem for absolute observed events without inequalities or modal logic},
  author = {N. Ormrod and J. Barrett},
  archivePrefix={arXiv},
eprint = {2209.03940},
primaryClass = {quant-ph},
  year={2022}
}

@misc{ormrod2023theories,
  title={Which theories have a measurement problem?},
  author = {N. Ormrod and V. Vilasini and J. Barrett},
  archivePrefix={arXiv},
eprint={2303.03353},
primaryClass = {quant-ph},
  year={2023}
}

@misc{nurgalieva2018inadequacy,
  title={Inadequacy of modal logic in quantum settings},
  author = {N. Nurgalieva and L. del Rio},
  archivePrefix={arXiv},
eprint = {1804.01106},
primaryClass = {quant-ph},
  year={2018}
}

@article{zukowski2021physics,
  title={Physics and metaphysics of {W}igner's friends: {E}ven performed premeasurements have no results},
  author = {{\.Z}ukowski, Marek and Markiewicz, Marcin},
  journal={Phys. Rev. Lett.},
  volume={126},
  number={13},
  pages={130402},
  year={2021},
  publisher={APS},
doi = {10.1103/PhysRevLett.126.130402}
}

@article{walleghem2023extended,
  title={Extended {W}igner's friend paradoxes do not require nonlocal correlations},
  author = {L. Walleghem and R. Wagner and D. Schmid and Y{\=i}ng, Y{\`i}l{\`e}},
  volume={112},
   ISSN={2469-9934},
   url={http://dx.doi.org/10.1103/n4hv-rlgj},
   DOI={10.1103/n4hv-rlgj},
   pages={022212},
   journal={Phys. Rev. A},
   publisher={American Physical Society (APS)},
   year={2025}
}

@article{guerin2020no,
  title={A no-go theorem for the persistent reality of {W}igner's friend's perception},
  author = {Gu{\'e}rin, P. A. and Baumann, V. and Del Santo, F. and Brukner, {\v{C}}.},
  journal={Commun. Phys.},
  volume={4},
  number={1},
  pages={93},
  year={2021},
  publisher={Nature Publishing Group UK London},
doi = {10.1038/s42005-021-00589-1}
}

@incollection{brukner2017quantum,
  title={On the quantum measurement problem},
  author = {{\v{C}}. Brukner},
  booktitle={Quantum [Un]Speakables II: Half a Century of {B}ell's Theorem},
  editor={Bertlmann, Reinhold and Zeilinger, Anton},
  pages={95--117},
  year={2017},
  publisher={Springer},
  address={Cham},
  eprint={1507.05255},
  archivePrefix={arXiv}
}

@misc{szangolies2023quantum,
  title={The Quantum {R}ashomon Effect: {A} Strengthened {F}rauchiger-{R}enner Argument},
  author = {J. Szangolies},
  primaryClass={quant-ph}, archivePrefix={arXiv}, eprint={2011.12716},
  year={2020}
}

@misc{utreras2023allowing,
  title={Allowing {W}igner's friend to sequentially measure incompatible observables},
  author = {Utreras-Alarc{\'o}n, An{\'i}bal and Cavalcanti, Eric G and Wiseman, Howard M},
  primaryClass={quant-ph}, archivePrefix={arXiv}, eprint={2305.09102},
  year={2023}
}

@incollection{Pitowsky2007,
  author    = {Pitowsky, Itamar},
  title     = {Quantum Mechanics as a Theory of Probability},
  booktitle = {Physical Theory and its Interpretation},
  editor    = {Demopoulos, William and Pitowsky, Itamar},
  series    = {The Western Ontario Series in Philosophy of Science},
  volume    = {72},
  publisher = {Springer},
  address   = {Dordrecht},
  year      = {2006},
  doi       = {10.1007/1-4020-4876-9_10},
  eprint    = {quant-ph/0510095},
  archivePrefix = {arXiv}
}

@incollection{BubPitowsky2010,
  author    = {Bub, Jeffrey and Pitowsky, Itamar},
  title     = {Two Dogmas About Quantum Mechanics},
  booktitle = {Many Worlds? Everett, Quantum Theory, and Reality},
  editor    = {Saunders, Simon and Barrett, Jonathan and Kent, Adrian and Wallace, David},
  publisher = {Oxford University Press},
  year      = {2010},
  pages     = {431--456},
  doi={10.48550/arXiv.0712.4258}
}

@article{oreshkov2012quantum,
  title={Quantum correlations with no causal order},
  author = {O. Oreshkov and F. Costa and {\v{C}}. Brukner},
  journal={Nat. Commun.},
  volume={3},
  number={1},
  pages={1092},
  year={2012},
  publisher={Nature Publishing Group UK London},
 doi = {10.1038/ncomms2076}
}

@book{coecke_kissinger_2017, place={Cambridge}, title={Picturing {Q}uantum {P}rocesses: {A} {F}irst {C}ourse in {Q}uantum {T}heory and {D}iagrammatic {R}easoning}, DOI={10.1017/9781316219317}, publisher={Cambridge University Press}, author = {B. Coecke and A. Kissinger}, year={2017}}

@article{abramsky2009categorical,
  title={Categorical quantum mechanics},
  author = {S. Abramsky and B. Coecke},
  journal={Handbook of quantum logic and quantum structures},
  volume={2},
  pages={261--325},
  year={2009},
  publisher={Elsevier Amsterdam, The Netherlands}, 
 doi = {10.48550/arXiv.0808.1023}
}

@article{peres1978unperformed,
  title={Unperformed experiments have no results},
  author = {A. Peres},
  journal={Am. J. Phys.},
  volume={46},
  number={7},
  pages={745--747},
  year={1978},
  publisher={American Association of Physics Teachers},
  doi = {10.1119/1.11393}
}

@misc{brukner2021qubits,
  title={Qubits are not observers--a no-go theorem},
  author = {{\v{C}}. Brukner},
  primaryClass={quant-ph}, archivePrefix={arXiv}, eprint={2107.03513},
  year={2021}
}

@article{cervesato2002linear,
  author  = {Cervesato, Iliano and Pfenning, Frank},
  title   = {A Linear Logical Framework},
  journal = {Inf. Comput.},
  volume  = {179},
  number  = {1},
  pages   = {19--75},
  year    = {2002},
  doi     = {10.1006/inco.2001.2951}
}

@article{nigam2010framework,
  title   = {A Framework for Proof Systems},
  author  = {Nigam, Vivek and Miller, Dale},
  journal = {Journal of Automated Reasoning},
  volume  = {45},
  number  = {2},
  pages   = {157--188},
  year    = {2010},
  doi     = {10.1007/s10817-010-9182-1}
}

@book{fagin2004reasoning,
  title={Reasoning about knowledge},
  author = {R. Fagin and J. Y. Halpern and Y. Moses and M. Vardi},
  year={2004},
  publisher={MIT press}
}

@book{blackburn2001modal,
  author    = {Blackburn, Patrick and de Rijke, Maarten
               and Venema, Yde},
  title     = {Modal Logic},
  series    = {Cambridge Tracts in Theoretical
               Computer Science},
  volume    = {53},
  publisher = {Cambridge University Press},
  year      = {2001},
  doi       = {10.1017/CBO9781107050884}
}

@article{baltag2023logic,
  author  = {Baltag, Alexandru and Smets, Sonja},
  title   = {Logic Meets {Wigner's Friend}
             (and their Friends)},
  journal = {Int. J. Theor. Phys.},
  volume  = {63},
  pages   = {97},
  year    = {2024},
  doi     = {10.1007/s10773-024-05611-0}
}

@inproceedings{dhondt2005reasoning,
  author    = {D'Hondt, Ellie and Panangaden, Prakash},
  title     = {Reasoning About Quantum Knowledge},
  booktitle = {Foundations of Software Technology
               and Theoretical Computer Science},
  series    = {Lecture Notes in Computer Science},
  volume    = {3821},
  pages     = {553--564},
  publisher = {Springer},
  year      = {2005},
  eprint    = {quant-ph/0507176},
  archivePrefix = {arXiv}
}

@article{baltag2022reasoning,
  author  = {Baltag, Alexandru and Smets, Sonja},
  title   = {Reasoning about Quantum Information:
             An Overview of Quantum Dynamic Logic},
  journal = {Appl. Sci.},
  volume  = {12},
  number  = {9},
  pages   = {4458},
  year    = {2022},
  doi     = {10.3390/app12094458}
}

@article{di2021stable,
  title={Stable facts, relative facts},
  author = {Di Biagio, A. and Rovelli, C.},
  journal={Found. Phys.},
  volume={51},
  number={1},
  pages={30},
  year={2021},
  publisher={Springer}, 
  doi={10.1007/s10701-021-00429-w}
}

@article{schlosshauer2005decoherence,
  title = {Decoherence, the measurement problem, and interpretations of quantum mechanics},
  author = {M. Schlosshauer},
  journal = {Rev. Mod. Phys.},
  volume = {76},
  issue = {4},
  pages = {1267--1305},
  numpages = {0},
  year = {2005},
  publisher = {American Physical Society},
  doi = {10.1103/RevModPhys.76.1267},
  url = {https://link.aps.org/doi/10.1103/RevModPhys.76.1267}
}

@article{rovelli1996relational,
  title={Relational quantum mechanics},
  author = {C. Rovelli},
  journal={Int. J. Theor. Phys.},
  volume={35},
  pages={1637--1678},
  year={1996},
  publisher={Springer},
  doi={10.1007/BF02302261}
}

@article{walleghem2024connecting,
  title = {Connecting extended {W}igner’s friend arguments and noncontextuality},
  author = {L. Walleghem and Y{\=i}ng, Y{\`i}l{\`e} and Wagner, Rafael and Schmid, David},
  volume={9},
   ISSN={2521-327X},
   url={http://dx.doi.org/10.22331/q-2025-07-31-1819},
   DOI={10.22331/q-2025-07-31-1819},
   journal={Quantum},
   publisher={Verein zur Forderung des Open Access Publizierens in den Quantenwissenschaften},
   year={2025},
   month=jul, pages={1819} }

@article{pusey2012reality,
  title={On the reality of the quantum state},
  author = {M. F. Pusey and J. Barrett and T. Rudolph},
  journal={Nat. Phys.},
  volume={8},
  number={6},
  pages={475--478},
  year={2012},
  publisher={Nature Publishing Group UK London},
 doi  = {10.1038/nphys2309}
}

@article{spekkens2005contextuality,
  title={Contextuality for preparations, transformations, and unsharp measurements},
  author = {R. W. Spekkens},
  journal={Phys. Rev. A},
  volume={71},
  number={5},
  pages={052108},
  year={2005},
  publisher={APS},
  doi = {10.1103/PhysRevA.71.052108}
}

@article{hoehn_trinity_2021,
    title = {The {Trinity} of {Relational} {Quantum} {Dynamics}},
    volume = {104},
    issn = {2470-0010, 2470-0029},
    doi = {10.1103/PhysRevD.104.066001},
    number = {6},
    urldate = {2025-05-07},
    journal = {Phys. Rev. D},
    author = {P. A. H{\"o}hn and A. R. H. Smith and M. P. E. Lock},
    month = sep,
    year = {2021},
    pages = {066001},
}

@article{vanrietvelde_switching_2023,
    title = {Switching quantum reference frames in the {N}-body problem and the absence of global relational perspectives},
    volume = {7},
    issn = {2521-327X},
    doi = {10.22331/q-2023-08-22-1088},
    urldate = {2025-05-07},
    journal = {Quantum},
    author = {A. Vanrietvelde and P. A. H{\"o}hn and F. Giacomini},
    month = aug,
    year = {2023},
    pages = {1088},
}

@misc{isham1992canonicalquantumgravityproblem,
      title={Canonical Quantum Gravity and the Problem of Time}, 
      author={Chris J. Isham},
      year={1992},
      eprint={gr-qc/9210011},
      archivePrefix={arXiv},
      primaryClass={gr-qc},
      url={https://arxiv.org/abs/gr-qc/9210011}, 
}

@article{Rovelli_2002,
   title={Partial observables},
   volume={65},
   ISSN={1089-4918},
   url={http://dx.doi.org/10.1103/PhysRevD.65.124013},
   DOI={10.1103/physrevd.65.124013},
   number={12},
   journal={Phys. Rev. D},
   publisher={American Physical Society (APS)},
   author = {C. Rovelli},
   year={2002},
   month=jun, pages={124013} }

@article{Fewster_2024,
   title={Quantum Reference Frames, Measurement Schemes and the Type of Local Algebras in Quantum Field Theory},
   volume={406},
   ISSN={1432-0916},
   url={http://dx.doi.org/10.1007/s00220-024-05180-7},
   DOI={10.1007/s00220-024-05180-7},
   pages={19},
   journal={Commun. Math. Phys.},
   publisher={Springer Science and Business Media LLC},
   author = {C. J. Fewster and D. W. Janssen and L. D. Loveridge and K. Rejzner and J. Waldron},
   year={2024},
   month=dec }

@Inbook{Landsman2017,
author="Landsman, Klaas",
title="Quantum mechanics on a finite-dimensional {H}ilbert space",
bookTitle="Foundations of Quantum Theory: From Classical Concepts to Operator Algebras",
year="2017",
publisher="Springer International Publishing",
address="Cham",
pages="39--81",
isbn="978-3-319-51777-3",
doi="10.1007/978-3-319-51777-3_2",
url="https://doi.org/10.1007/978-3-319-51777-3_2"
}

@article{kiefer1995arrow,
  author        = {Kiefer, Claus and Zeh, H. D.},
  title         = {Arrow of time in a recollapsing quantum universe},
  journal       = {Phys. Rev. D},
  volume        = {51},
  pages         = {4145--4153},
  year          = {1995},
  doi           = {10.1103/PhysRevD.51.4145},
  eprint        = {gr-qc/9402036},
  archivePrefix = {arXiv}
}

@article{hartle2012arrows,
  author        = {Hartle, James and Hertog, Thomas},
  title         = {Arrows of time in the bouncing universes of the no-boundary quantum state},
  journal       = {Phys. Rev. D},
  volume        = {85},
  pages         = {103524},
  year          = {2012},
  doi           = {10.1103/PhysRevD.85.103524},
  eprint        = {1104.1733},
  archivePrefix = {arXiv}
}

@misc{soulas2025emergencepreferredstructuresquantum,
      title={On the emergence of preferred structures in quantum theory}, 
      author={Antoine Soulas and Guilherme Franzmann and {Di Biagio}, Andrea},
      year={2025},
      eprint={2512.07468},
      archivePrefix={arXiv},
      primaryClass={quant-ph},
      url={https://arxiv.org/abs/2512.07468}, 
}

@misc{dibiagio2026relativeinformationrelativefacts,
      title={Relative Information, Relative Facts}, 
      author={Di Biagio, Andrea and Rovelli, Carlo},
      year={2025},
      eprint={2510.11349},
      archivePrefix={arXiv},
      primaryClass={quant-ph},
      url={https://arxiv.org/abs/2510.11349}, 
}

@Inbook{Busch2016,
author="Busch, Paul
and Lahti, Pekka
and Pellonp{\"a}{\"a}, Juha-Pekka
and Ylinen, Kari",
title="State Reconstruction",
bookTitle="Quantum Measurement",
year="2016",
publisher="Springer International Publishing",
address="Cham",
pages="405--424",
isbn="978-3-319-43389-9",
doi="10.1007/978-3-319-43389-9_18",
url="https://doi.org/10.1007/978-3-319-43389-9_18"
}

@article{Ozawa1985,
  author  = {Ozawa, Masanao},
  title   = {Conditional probability and a posteriori states in quantum mechanics},
  journal = {Publications of the Research Institute for Mathematical Sciences},
  volume  = {21},
  number  = {2},
  pages   = {279--295},
  year    = {1985},
  doi     = {10.2977/prims/1195179625}
}

@article{Cotler_2019locality,
   title={Locality from the Spectrum},
   volume={368},
   ISSN={1432-0916},
   url={http://dx.doi.org/10.1007/s00220-019-03376-w},
   DOI={10.1007/s00220-019-03376-w},
   number={3},
   journal={Communications in Mathematical Physics},
   publisher={Springer Science and Business Media LLC},
   author={Cotler, Jordan S. and Penington, Geoffrey R. and Ranard, Daniel H.},
   year={2019},
   month=Feb, pages={1267–1296} }

@article{Zanardi_2004,
    title = {Quantum Tensor Product Structures are Observable Induced},
  author = {Zanardi, Paolo and Lidar, Daniel A. and Lloyd, Seth},
  journal = {Phys. Rev. Lett.},
  volume = {92},
  issue = {6},
  pages = {060402},
  numpages = {4},
  year = {2004},
  month = {Feb},
  publisher = {American Physical Society},
  doi = {10.1103/PhysRevLett.92.060402},
  url = {https://link.aps.org/doi/10.1103/PhysRevLett.92.060402}
}

@book{zeh2007physical,
  author    = {Zeh, H. D.},
  title     = {The Physical Basis of the Direction of Time},
  edition   = {5th},
  series    = {The Frontiers Collection},
  publisher = {Springer},
  address   = {Berlin, Heidelberg},
  year      = {2007},
  doi       = {10.1007/978-3-540-68001-7},
  isbn      = {978-3-540-68000-0}
}

@article{Hartle_2005,
   title={The physics of now},
   volume={73},
   ISSN={1943-2909},
   url={http://dx.doi.org/10.1119/1.1783900},
   DOI={10.1119/1.1783900},
   number={2},
   journal={Am. J. Phys.},
   publisher={American Association of Physics Teachers (AAPT)},
   author={Hartle, James B.},
   year={2005},
   month=Jan, pages={101–109} }

@article{kuchar2011time,
author = {Kucha\v{r}, K. V.},
title = {Time and interpretations of quantum gravity},
journal = {Int. J. Modern Phys. D},
volume = {20},
number = {supp01},
pages = {3-86},
year = {2011},
doi = {10.1142/S0218271811019347},
URL = { 
    
        https://doi.org/10.1142/S0218271811019347
}}

@article{Loizeau_2024,
   title={Quantum Mereology and Subsystems from the Spectrum},
   volume={55},
   ISSN={1572-9516},
   url={http://dx.doi.org/10.1007/s10701-024-00813-2},
   DOI={10.1007/s10701-024-00813-2},
   number={1},
   journal={Found. Phys.},
   publisher={Springer Science and Business Media LLC},
   author={Loizeau, Nicolas and Sels, Dries},
   year={2024},
   month=Dec }

@article{carroll2021quantum,
  title = {Quantum mereology: Factorizing {H}ilbert space into subsystems with quasiclassical dynamics},
  author = {Carroll, Sean M. and Singh, Ashmeet},
  journal = {Phys. Rev. A},
  volume = {103},
  issue = {2},
  pages = {022213},
  numpages = {23},
  year = {2021},
  month = {Feb},
  publisher = {American Physical Society},
  doi = {10.1103/PhysRevA.103.022213},
  url = {https://link.aps.org/doi/10.1103/PhysRevA.103.022213}
}

@misc{walleghem2025wignersfriendsblackhole,
      title={{W}igner's friend's black hole adventure: an argument for complementarity?}, 
      author = {L. Walleghem},
      year={2025},
      eprint={2507.05369},
      archivePrefix={arXiv}

}

@book{Baars1988,
  author    = {Baars, Bernard J.},
  title     = {A Cognitive Theory of Consciousness},
  publisher = {Cambridge University Press},
  address   = {Cambridge},
  year      = {1988}
}

@article{DehaeneKerszbergChangeux1998,
  author  = {Dehaene, Stanislas and Kerszberg, Michel and Changeux, Jean-Pierre},
  title   = {A neuronal model of a global workspace in effortful cognitive tasks},
  journal = {Proc. Natl. Acad. Sci. U.S.A.},
  volume  = {95},
  number  = {24},
  pages   = {14529--14534},
  year    = {1998},
  doi     = {10.1073/pnas.95.24.14529}
}

@article{DehaeneNaccache2001,
  author  = {Dehaene, Stanislas and Naccache, Lionel},
  title   = {Towards a cognitive neuroscience of consciousness: basic evidence and a workspace framework},
  journal = {Cognition},
  volume  = {79},
  number  = {1--2},
  pages   = {1--37},
  year    = {2001},
  doi     = {10.1016/S0010-0277(00)00123-2}
}

@article{DehaeneChangeux2011,
  author  = {Dehaene, Stanislas and Changeux, Jean-Pierre},
  title   = {Experimental and theoretical approaches to conscious processing},
  journal = {Neuron},
  volume  = {70},
  number  = {2},
  pages   = {200--227},
  year    = {2011},
  doi     = {10.1016/j.neuron.2011.03.018}
}

@article{Mashour2020,
  author  = {Mashour, George A. and Roelfsema, Pieter and Changeux, Jean-Pierre and Dehaene, Stanislas},
  title   = {Conscious processing and the global neuronal workspace hypothesis},
  journal = {Neuron},
  volume  = {105},
  number  = {5},
  pages   = {776--798},
  year    = {2020},
  doi     = {10.1016/j.neuron.2020.01.026}
}

@article{Block1995,
  author  = {Block, Ned},
  title   = {On a confusion about a function of consciousness},
  journal = {Behavioral and Brain Sciences},
  volume  = {18},
  number  = {2},
  pages   = {227--247},
  year    = {1995}
}

@article{SethBayne2022,
  author  = {Seth, Anil K. and Bayne, Tim},
  title   = {Theories of consciousness},
  journal = {Nat. Rev. Neurosci.},
  volume  = {23},
  number  = {7},
  pages   = {439--452},
  year    = {2022},
  doi     = {10.1038/s41583-022-00587-4}
}

@article{DehaeneLauKouider2017,
  author  = {Dehaene, Stanislas and Lau, Hakwan and Kouider, Sid},
  title   = {What is consciousness, and could machines have it?},
  journal = {Science},
  volume  = {358},
  number  = {6362},
  pages   = {486--492},
  year    = {2017},
  doi     = {10.1126/science.aan8871}
}

@misc{Butlin2023,
  author        = {Butlin, Patrick and Long, Robert and Elmoznino, Eric and Bengio, Yoshua and Birch, Jonathan and Constant, Axel and Deane, George and Fleming, Stephen M. and Frith, Chris and Ji, Xu and Kanai, Ryota and Klein, Colin and Lindsay, Grace and Michel, Matthias and Mudrik, Liad and Peters, Megan A. K. and Schwitzgebel, Eric and Simon, Jonathan and VanRullen, Rufin},
  title         = {Consciousness in Artificial Intelligence: Insights from the Science of Consciousness},
  year          = {2023},
  eprint        = {2308.08708},
  archivePrefix = {arXiv},
  primaryClass  = {cs.AI}
}

@misc{AdlamMcQueenWaegell2025,
  author        = {Adlam, Emily C. and McQueen, Kelvin J. and Waegell, Mordecai},
  title         = {Agency cannot be a purely quantum phenomenon},
  year          = {2025},
  eprint        = {2510.13247},
  archivePrefix = {arXiv},
  primaryClass  = {quant-ph}
}

@article{TononiEtAl2016,
  author  = {Tononi, Giulio and Boly, Melanie and
             Massimini, Marcello and Koch, Christof},
  title   = {Integrated information theory: from consciousness
             to its physical substrate},
  journal = {Nat. Rev. Neurosci.},
  volume  = {17},
  number  = {7},
  pages   = {450--461},
  year    = {2016},
  doi     = {10.1038/nrn.2016.44}
}

@article{RummensCuypers2010,
  author  = {Rummens, Stefan and Cuypers, Stefaan E.},
  title   = {Determinism and the Paradox of Predictability},
  journal = {Erkenntnis},
  volume  = {72},
  pages   = {233--249},
  year    = {2010},
  doi     = {10.1007/s10670-009-9199-1}
}

@article{beck2025povm,
AUTHOR = {Beck, Christian and Lazarovici, Dustin},
TITLE = {The {POVM} Theorem in {B}ohmian Mechanics},
JOURNAL = {Entropy},
VOLUME = {27},
YEAR = {2025},
NUMBER = {4},
ARTICLE-NUMBER = {391},
PAGES = {391},
URL = {https://www.mdpi.com/1099-4300/27/4/391},
PubMedID = {40282626},
ISSN = {1099-4300},
DOI = {10.3390/e27040391}
}

@article{Martin_Dussaud_2023,
   title={Fact-nets: Towards a Mathematical Framework for Relational Quantum Mechanics},
   volume={53},
   ISSN={1572-9516},
   url={http://dx.doi.org/10.1007/s10701-022-00653-y},
   DOI={10.1007/s10701-022-00653-y},
   number={1},
   journal={Found. Phys.},
   publisher={Springer Science and Business Media LLC},
   author={Martin-Dussaud, Pierre and Carette, Titouan and Głowacki, Jan and Zatloukal, Vaclav and Zalamea, Federico},
   year={2023},
   month=jan, pages={26} }

@article{Adlam2026RelationalObservables,
  author  = {Adlam, Emily},
  title   = {How Do We Observe Relational Observables?},
  journal = {Journal for General Philosophy of Science},
  volume  = {57},
  pages   = {285--309},
  year    = {2026},
  doi     = {10.1007/s10838-024-09703-7}
}

@article{Ismael2019,
  author  = {Ismael, Jenann},
  title   = {Determinism, Counterpredictive Devices,
             and the Impossibility of {L}aplacean Intelligences},
  journal = {The Monist},
  volume  = {102},
  number  = {4},
  pages   = {478--498},
  year    = {2019},
  doi     = {10.1093/monist/onz021}
}

@article{Nagel1974,
  author  = {Nagel, Thomas},
  title   = {What Is It Like to Be a Bat?},
  journal = {Philos. Rev.},
  volume  = {83},
  number  = {4},
  pages   = {435--450},
  year    = {1974},
  doi     = {10.2307/2183914}
}

@article{AlbantakisEtAl2023,
  author  = {Albantakis, Larissa and Barbosa, Leonardo and
             Findlay, Graham and Grasso, Matteo and
             Haun, Andrew M. and Marshall, William and
             Mayner, William G. P. and Zaeemzadeh, Alireza and
             Boly, Melanie and Juel, Bj{\o}rn E. and
             Sasai, Shuntaro and Fujii, Keiko and
             David, Isaac and Hendren, Jeremiah and
             Lang, Jonathan P. and Tononi, Giulio},
  title   = {Integrated information theory ({IIT}) 4.0:
             Formulating the properties of phenomenal
             existence in physical terms},
  journal = {PLOS Computational Biology},
  volume  = {19},
  number  = {10},
  pages   = {e1011465},
  year    = {2023},
  doi     = {10.1371/journal.pcbi.1011465}
}

@article{chiribella2009theoretical,
    author = {Chiribella, Giulio and
              D'Ariano, Giacomo Mauro and
              Perinotti, Paolo},
    title = {Theoretical framework for quantum networks},
    journal = {Phys. Rev. A},
    volume = {80},
    pages = {022339},
    year = {2009},
    doi = {10.1103/PhysRevA.80.022339},
    eprint = {0904.4483},
    archivePrefix = {arXiv},
    primaryClass = {quant-ph}
}

@misc{harlow2025quantummechanicsobserversgravity,
      title={Quantum mechanics and observers for gravity in a closed universe}, 
      author = {D. Harlow and M. Usatyuk and Y. Zhao},
      year={2025},
      eprint={2501.02359},
      archivePrefix={arXiv},
      primaryClass={hep-th},
      url={https://arxiv.org/abs/2501.02359}, 
}

@article{Chandrasekaran_2023,
   title={An algebra of observables for de {S}itter space},
   volume={2023},
   ISSN={1029-8479},
   url={http://dx.doi.org/10.1007/JHEP02(2023)082},
   DOI={10.1007/jhep02(2023)082},
   number={2},
   pages={82},
   journal={J. High Energy Phys.},
   publisher={Springer Science and Business Media LLC},
   author = {V. Chandrasekaran and R. Longo and G. Penington and E. Witten},
   year={2023},
   month=feb }

@phdthesis{walleghem2026thesis,
  title={Foundational puzzles on quantum universality: from Wigner's friend to black holes},
  author = {L. Walleghem},
  year={2026},
  school={University of York},
  eprint={2610.03979},
  archivePrefix={arXiv},
  primaryClass={quant-ph}
}

@misc{vanrietvelde_specifying_2026,
  title = {Specifying the operational meaning of quantum reference frames},
  author = {Vanrietvelde, Augustin},
  year = {2026},
  eprint = {2607.03417},
  archivePrefix = {arXiv},
  primaryClass = {quant-ph}
}

@article{le2019strong,
  title = {Strong Quantum {D}arwinism and Strong Independence are Equivalent to Spectrum Broadcast Structure},
  author = {Le, Thao P. and Olaya-Castro, Alexandra},
  journal = {Phys. Rev. Lett.},
  volume = {122},
  number = {1},
  pages = {010403},
  year = {2019},
  doi = {10.1103/PhysRevLett.122.010403}
}

@article{zurek1998existential,
  title = {Decoherence, einselection and the existential interpretation (the rough guide)},
  author = {Zurek, Wojciech H.},
  journal = {Phil. Trans. R. Soc. Lond. A},
  volume = {356},
  pages = {1793--1820},
  year = {1998},
  doi = {10.1098/rsta.1998.0250},
  eprint = {quant-ph/9805065},
  archivePrefix = {arXiv}
}

@article{tegmark2015consciousness,
  title = {Consciousness as a state of matter},
  author = {Tegmark, Max},
  journal = {Chaos, Solitons \& Fractals},
  volume = {76},
  pages = {238--270},
  year = {2015},
  doi = {10.1016/j.chaos.2015.03.014},
  eprint = {1401.1219},
  archivePrefix = {arXiv}
}

@incollection{busch2009noinformation,
  title = {``{N}o Information Without Disturbance'': Quantum Limitations of Measurement},
  author = {Busch, Paul},
  booktitle = {Quantum Reality, Relativistic Causality, and Closing the Epistemic Circle: Essays in Honour of {A}bner {S}himony},
  editor = {Myrvold, Wayne C. and Christian, Joy},
  series = {The Western Ontario Series in Philosophy of Science},
  volume = {73},
  publisher = {Springer},
  address = {Dordrecht},
  pages = {229--256},
  year = {2009},
  eprint = {0706.3526},
  archivePrefix = {arXiv}
}

@article{muller2020law,
  title = {Law without law: from observer states to physics via algorithmic information theory},
  author = {M{\"u}ller, Markus P.},
  journal = {Quantum},
  volume = {4},
  pages = {301},
  year = {2020},
  doi = {10.22331/q-2020-07-20-301},
  eprint = {1712.01826},
  archivePrefix = {arXiv}
}

@article{taranto2023landauer,
  title = {Landauer Versus {N}ernst: What is the True Cost of Cooling a Quantum System?},
  author = {Taranto, Philip and Bakhshinezhad, Faraj and Bluhm, Andreas and Silva, Ralph and Friis, Nicolai and Lock, Maximilian P. E. and Vitagliano, Giuseppe and Binder, Felix C. and Debarba, Tiago and Schwarzhans, Emanuel and Clivaz, Fabien and Huber, Marcus},
  journal = {PRX Quantum},
  volume = {4},
  number = {1},
  pages = {010332},
  year = {2023},
  doi = {10.1103/PRXQuantum.4.010332}
}

@article{ozawa1984measuring,
  title = {Quantum measuring processes of continuous observables},
  author = {Ozawa, Masanao},
  journal = {J. Math. Phys.},
  volume = {25},
  number = {1},
  pages = {79--87},
  year = {1984},
  doi = {10.1063/1.526000}
}
